\documentclass[a4paper,11pt]{article}
\usepackage{geometry}
\usepackage{amsmath}
\usepackage{graphicx}
\usepackage{amsfonts}
\usepackage{amssymb}
\usepackage{subcaption}
\usepackage{xcolor}
\usepackage{subcaption}

\usepackage{jheppub}
\global\long\def\t{\tau}
\global\long\def\s{\sigma}
\global\long\def\mr{\mathrm}
\global\long\def\mc{\mathcal}
\global\long\def\nonq{\nonumber\\}
\global\long\def\l{\left}
\global\long\def\r{\right}
\global\long\def\tl{\tilde}

\def\be{\begin{equation}}
\def\ee{\end{equation}}

\usepackage{mathrsfs}

\global\long\def\a{\alpha}%
\global\long\def\g{\gamma}%

\global\long\def\mH{\mathcal{H}}%

\global\long\def\nn{\nonumber}
\global\long\def\b{\beta}%
\global\long\def\ra{\rightarrow}%

\global\long\def\app{\approx}%

\global\long\def\Z{\mathbb{Z}}%
\global\long\def\d{\delta}%
\global\long\def\e{\epsilon}%

\global\long\def\f#1#2{\frac{#1}{#2}}%
\global\long\def\arcsinh{\text{arcsinh}}%
\global\long\def\avg#1{\left\langle #1\right\rangle }%

\global\long\def\eff{\text{eff}}%
\global\long\def\mJ{\mathcal{J}}%
\global\long\def\J{\mathbb{J}}%

\global\long\def\del{\partial}%

\global\long\def\R{\mathbb{R}}%

\global\long\def\i{\text{i}}%

\global\long\def\ket#1{\left|#1\right\rangle }%

\title{Phase transitions from holography to spin glass via a spontaneous symmetry breaking in $d$-commuting SYK model}

\author[1]{Ping Gao,}
\author[1]{Han Lin,}
\author[1,2]{and Cheng Peng}
\affiliation[1]{School of Quantum and Kavli Institute for Theoretical Sciences (KITS)\\
University of Chinese Academy of Sciences, Beijing 100190, China}
\affiliation[2]{Peng Huanwu Center for Fundamental Theory, Hefei, Anhui 230026, China }

\emailAdd{gaoping@ucas.ac.cn,linhan241@mails.ucas.ac.cn, pengcheng@ucas.ac.cn}

\abstract{In this work we study detailed structures of different phases in the $d$-commuting SYK model (dcSYK), as predicted in our previous analysis~\cite{Gao:2024lve}, as well as the transition between them. Solving the saddle-point equations, we uncover rich phase structures: above a $d$-dependent critical temperature $\b_c$, the phase is described by a homogeneous saddle, which has a permutation $S_d$ symmetry and is holographic given the same thermodynamics, two-point functions and quantum chaos as the large-$p$ SYK model; going across $\b_c$ the system experiences a phase transition to a phase governed by an inhomogeneous saddle, where the $S_d$ symmetry is  spontaneously broken to $S_{d-1}$, and the model becomes non-holographic in the conventional sense. The critical temperature $\b_c$ for large $d$ scales as $\beta_{c}\sim \frac{27}{8}d$. Interestingly, this spontaneous symmetry breaking (SSB) phase is fast-scrambling as it still has a nontrivial Lyapunov exponent, which decays like $\sim e^{-\beta^{2}/12d}$ as we lower the temperature further. This phase transition is second-order at $d=2$ and first-order for $d\geq 3$, which is also indicated by a continuous and discontinuous change of Lyapunov exponent at $\b_c$ respectively. This SSB phase can be effectively described by a commuting SYK model, or a $p$-spin SK model, in the low temperature limit, and the corresponding dominant states are spin states with a preferred spin color due to the SSB. As the temperature  further decreases, the model enters a spin glass phase through an additional phase transition at $\b_{sg}\sim O(p)\gg \b_c$. This is confirmed by both numeric computations of the Parasi order parameter and analytic replica analysis. This work therefore confirms the integrable-chaos transition predicted in \cite{Gao:2024lve} and demonstrates a new mechanism to connect  holography to spin glass via SSB.
}

\begin{document}

\begin{flushright}
USTC-ICTS/PCFT-26-100
\end{flushright}

\maketitle

\section{Introduction}\label{sec:intro0}

Interplay between chaotic and integrable behaviors is a crucial question in understanding phases of matters and quantum effects of gravity. Examples of such a transition have been observed in disordered models~\cite{PhysRevLett.79.1837, PhysRevLett.81.5129, Peng:2017kro,Peng:2018zap,Ahn:2018sgn,Chang:2021fmd,Chang:2021wbx,Berkooz:2024evs,Berkooz:2024ofm,Gao:2024lve,Aguilar-Gutierrez:2026jjv} as well as conventional theories without disorder~\cite{McLoughlin:2020zew,Kristjansen:2008ABJM,Gaberdiel:2026jor,Gaberdiel:2026uaw}, see also~\cite{Berkooz:2021ehv,Zhang:2026jnf,Haehl:2026fhx} for recent examples of onsets of quantum chaos. Disordered models typically come with interaction that directly couples all possible subsets of fundamental fields which is an important origin of the strong chaotic behaviors in such models~\cite{Sachdev:1992fk,Kitaev:2015,Maldacena:2016hyu}. It is thus interesting to ask explicit how this all-to-all nature of the interactions determines the chaotic-integrable transition. One approach is to systematically reduce the all-to-all interactions towards integrable components that are similar to coupled spin-chain systems. This is one motivation for the $d$-commuting SYK (dcSYK) model studied in~\cite{Gao:2024lve}.~\footnote{Alternatively, reduction of  all-to-all connectivity can lead to sparse SYK models~\cite{Xu:2020shn,Garcia-Garcia:2020cdo,Orman:2024mpw}, although the resulting sparse models are not explicitly related to any local spin-chain model. }

In~\cite{Gao:2024lve}, the dcSYK model was introduced as a sum of $d$ copies of commuting SYK Hamiltonians, namely, the Hamiltonian $H=d^{-1/2}\sum_{a=1}^d H_a$ is a sum of integrable Hamiltonians acting on the same $2N$ Majorana fermions.
Each label $a$, called a color, specifies a pairing of the fermions into $N$ commuting bilinears with eigenvalues $\pm1$. These bilinears are the spins of that color. Each term in $H_a$ is a product of $p$ such spins with a random coupling, which is a random mean field version of the classical Ising $p$-spin Hamiltonian. It is known as the ``Sherrington-Kirkpatrick" (SK) model~\cite{Sherrington:1975} at $p=2$, the ``random-energy model" at large $p$~\cite{Sherrington:1975,Derrida:1981,Gross:1984da} and ``commuting SYK" model at generic $p$~\cite{Gao:2023gta}, see also~\cite{Anous:2021eqj,Winer:2022ciz}. Notice that the (specially selected) model used in an experimental quantum simulation \cite{Jafferis:2022crx} for traversable wormholes \cite{Gao:2016bin,Gao:2019nyj} is indeed an example of commuting Hamiltonian.\footnote{Since the commuting model is integrable, the interpretation of the results in~\cite{Jafferis:2022crx} is debatable~\cite{Kobrin:2023rzr,Jafferis:2023moh}. See also \cite{Byun:2026ewk} for a recent quantum simulation of traversable wormhole on IBM quantum platform with a non-commuting model.}
The upshot of the dcSYK model is that different colors pair the fermions differently, so the different $H^a$ do not commute and as $d$ increases the model more and more resemble the original SYK model.
In~\cite{Gao:2024lve} we analyze the model in a double-scaled limit in which $N,p\to\infty$ with $\lambda=4p^2/N$ fixed, which is the same limit used to define the double-scaled SYK (DSSYK) model~\cite{Berkooz:2018qkz,Berkooz:2018jqr}, see also~\cite{Garcia-Garcia:2018tfn,Saad:2018bqo,Jia:2019orl,Lin:2022rbf,Blommaert:2023qre}. We rewrite the disorder-averaged partition function as a path integral over $d$ coupled Liouville fields, which governs the dynamics of the model and leads more efficiently to the same result from summing ``chord diagrams"~\cite{Erdos:2014zgc,Cotler:2016fpe,Garcia-Garcia:2017pzl,Lin:2023trc,Berkooz:2024ifu}. 

It was shown in~\cite{Gao:2024lve} clearly that as $d>1$ the system starts to deviate from the integrable commuting SYK model and demonstrate chaotic behavior and as $d\to \infty$ the model reduces to the original SYK model. More interestingly, for fixed $d>1$ such integrablility-chaos transition also appears as temperature varies. A crucial observation in~\cite{Gao:2024lve} is the existence of different phases as the temperature varies. Numerical computations demonstrates the existence of a critical temperature going below which the system transits from an chaotic phase to an integrable phase. Analytical results are provided and matched with the numerical results above the critical temperature. However, the low temperature phase as well as the behavior of the model at the critical temperature are not analytically well studied in~\cite{Gao:2024lve}.

Another interesting connection is between SYK model and spin glass \cite{Sachdev:2024gas}. People have constructed some models with mixing features of holography (or SYK-like) and spin glass (e.g. \cite{Swingle:2023nvv,Erdos:2014zgc} and \cite{Anous:2021eqj})\footnote{See also \cite{Biggs:2023mfn} for a SUSY generalization of SYK model with a peculiar low temperature behavior not quite like a spin glass.} since the original SYK model was argued to not having a spin glass phase \cite{Gur-Ari:2018okm}. However, the SYK-like features and spin glass seem to be mutually exclusive because the free energy of the former is annealed but the later is quenched. The numerics in \cite{Swingle:2023nvv} shows that the spin glass phase might exist in $p$-quantum spin glass model for small $p$, and \cite{Anous:2021eqj} argues the existence of a conformal spin glass but in a replica symmetry explicitly broken ensemble rather than a spontaneous broken ensemble in the conventional setup. As far as we know, there is no model yet with a clean and simple mechanism connecting conventional holography and spin glass. Since the dcSYK model is constructed by combining $d$ copies $p$-spin SK models, it is natural to ask if our model permits a clear realization of spin glass phase.

In this work, we continue the study and reveal details about the low temperature phases of dcSYK model. We summarize each section as follows. In Section~\ref{sec2}, starting from the $G$-$\Sigma$ formalism applied to the annealed disorder average, we show that the fermionic path integral in double-scaled limit reduces, to a Liouville-like theory of $d$ coupled fields $J_{a}$. This puts the effective action previously written down from chord-diagram counting \cite{Gao:2024lve} on firm collective-field footing, modulo controlled $O(\lambda)$ corrections.

In Section~\ref{sec3}, we find different solutions to the saddle point equation of the correlators. In particular, below a branching temperature $\b_0$, in addition to the homogeneous saddle point reported in~\cite{Gao:2024lve}, we find inhomogeneous saddles where one color can differ from the others. As we cool down the system further, the inhomogeneous saddle tends to have one spin color with almost trivial and flat two-point function, while the other $d-1$ spin colors with a common concave shape two-point function. At a critical temperature $\b_c\geq \b_0$, the inhomogeneous saddle dominates over the homogeneous saddle, and the system undergoes a thermodynamic phase transition. This phase transition is clearly triggered by a spontaneous symmetry breaking (SSB) from the permutation group $S_d$ to $S_{d-1}$. The coset space $S_d/S_{d-1}$ has $d$ elements, there are $d$ SSB saddles by picking which spin color to have a trivial and flat two-point function.

\begin{figure}
    \centering
    \begin{subfigure}{.54\textwidth}
        \centering
        \includegraphics[width=\linewidth]{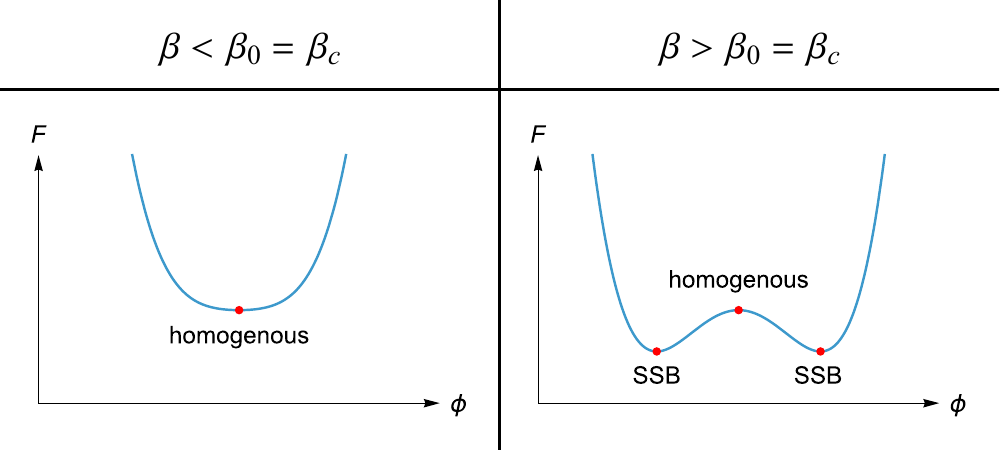}
        \caption{$d=2$}
    \end{subfigure}
    \hfill\\
    \begin{subfigure}{0.98\textwidth}
        \centering
        \includegraphics[width=\linewidth]{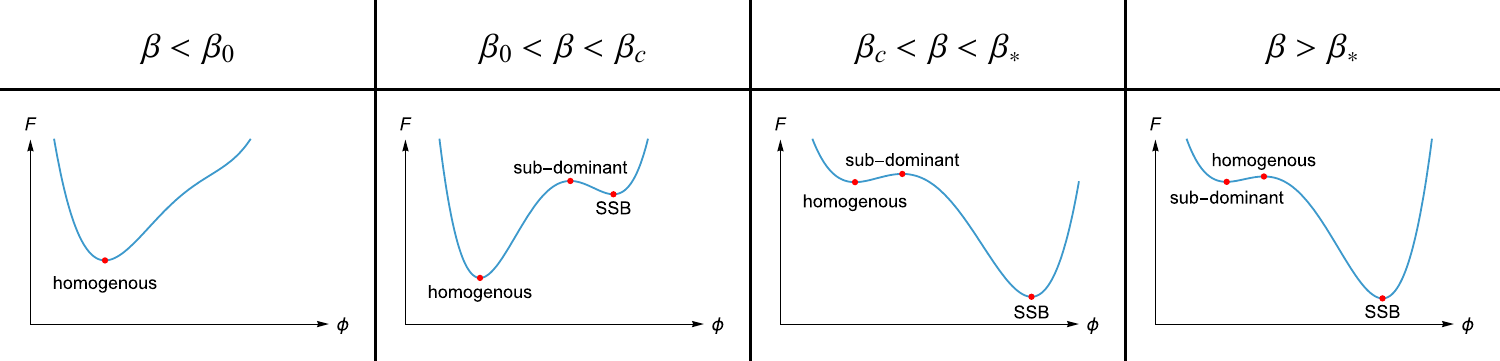}
        \caption{$3\leq d\leq 8$}
    \end{subfigure}
    \hfill\\
    \centering
    \begin{subfigure}{0.83\textwidth}
        \centering
        \includegraphics[width=\linewidth]{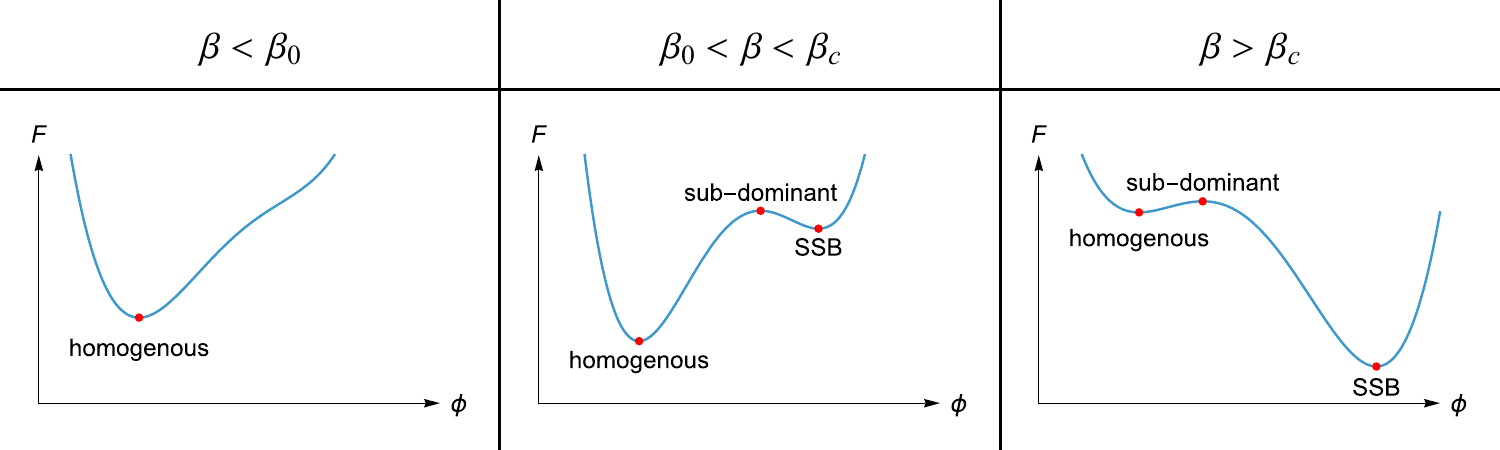}
            \caption{$d\geq 9$}
    \end{subfigure}

    \caption{The free energy $F$ as a function in configuration space $\phi$ for different temperatures. In $d=2$, the branching temperature $\b_0$, where a new saddle emerges, equals the critical temperature $\b_c$ and the phase transition is second-order by a spontaneous symmetry breaking. In $3\leq d\leq 8$, the sub-dominant and SSB saddles both emerge at $\b_0$, then the SSB saddle dominates over the homogeneous saddle at $\b_c$ with a first-order phase transition, then the homogeneous saddle becomes unstable and crosses with the sub-dominant saddle at $\b_*$. In $d\geq 9$, same process as $3\leq d\leq 8$ but without $\b_*$ and the homogeneous saddle is always locally stable. }
    \label{fig:F}
\end{figure}

The inhomogeneous saddles are confirmed from both numerical solutions and by an analytic approximation in $1/\beta$ expansion. Explicitly, our analytic and numerical computations reveal that the free energy has a continuous transition (second-order) at $\beta_c\mathcal J\simeq5.53$ for $d=2$, and a first-order transition for $d\geq3$ (see Figure~\ref{fig:phasediagram}). For example, the critical temperature is $\beta_c\mathcal J\simeq9.38$ for $d=3$, where the free energies of the homogeneous saddle and the SSB saddle cross. In large $d$, we find that the critical temperature has a simple linear scaling $\beta_c \mathcal J\sim27d/8$. 

Besides, for $d>2$ and below the branching temperature $\b_0$, we find an additional inhomogeneous saddle, which is always sub-dominant to the other two saddles (and we call it sub-dominant saddle). Though this sub-dominant saddle never has thermodynamic effect, it makes the homogeneous saddle unstable at a transition temperature $\b_*>\b_c$ for $3\leq d\leq 8$. This transition temperature does not exist for $d\geq 9$ and the homogeneous saddle is always locally stable (but not dominant below $1/\b_c$). The transition temperature $\b_*$ and its discontinuity at $d=9$ is exactly consistent with our previous 1-loop studies of the homogeneous saddle~\cite{Gao:2024lve}. We draw a cartoon of free energy in Figure \ref{fig:F} to illustrate how this phase transition occurs as we lower the temperature for different $d$.

Thermodynamically, the specific heat capacity of the SSB saddle is very different from the homogeneous saddle as we compare in Section \ref{ss:onshell}. In particular, the former does not have a linear in $T$ term like the latter, which is supposed to be dual to a near-extremal AdS$_2$ black hole \cite{Maldacena:2016upp}. Along with two-point functions similar to commuting SYK model \cite{Gao:2023gta}, it is natural to expect that the SSB phase is {\it non-holographic} in the conventional sense. 

However, the quantum chaotic behavior of the SSB phase is nontrivial. We compute the out-of-time-ordered correlator (OTOC) \cite{Shenker:2013yza,Roberts:2014isa} that measures the growth of a commutator between two operators separated in time in Section \ref{sec:Lyap}, and find that the OTOC in the SSB phase has an exponential growth. This means that the SSB phase is fast-scrambling \cite{Sekino:2008he} and has a nontrivial Lyapunov exponent despite it is non-holographic in the conventional sense. Scanning the Lyapunov exponent from high to low temperatures, we find that it is also a nice indicator for phase transition. 
\begin{itemize}
    \item For $\b<\b_c$, all colors are coupled in a homogeneous way and the OTOC grows exactly the same as the large $p$ SYK model, whose Lyapunov exponent $\lambda_L$ grows towards the chaos bound $2\pi/\beta$~\cite{Maldacena:2016hyu,Maldacena:2015waa} as temperature decreases, because it has a dominant $h=2$ mode similar to the Schwarzian mode  \cite{Maldacena:2016upp,Kitaev:2017awl}. This implies that the homogeneous phase is indeed a {\it holographic} phase, at least as holographic as large $p$ SYK model. 
    \item For $\b>\b_c$, one color dominates over other colors as temperature decreases, and hence the growth rate of OTOC drops as temperature decreases since the dominant one color is commuting and thus non-chaotic \cite{Gao:2023gta}. As $\b\ra+\infty$, the Lyapunov exponent quickly decays to zero. 
\end{itemize}
The overall picture is that the Lyapunov exponent increases until the phase transition at $\b_c$ and then decreases as temperature is lowered (see Figure \ref{fig:lambdaL}), which is confirmed by our analytical and numerical computation in Section~\ref{sec:Lyap}. More interestingly, we observe a qualitative difference between the $d=2$ model and  $d>2$ models, where the Lyapunov exponent is continuous (but non-smooth) across the transition in the former case while jumps finitely in the latter case. This is another evidence that the nature of the transition in $d=2$ and $d>2$ should be different: the transition in the $d=2$ model should be continuous while that in the $d>2$ model is of first-order.

As the temperature keeps decreasing, each SSB saddle is alike a commuting SYK model with a preferred spin color. This means that the SSB phase in low temperature limit is also close to a $p$-spin SK model. We notice that the temperature scale of SYK literature is often $O(p)$ higher than that of spin glass. This is exactly the same case in the dcSYK model that the scale of $\b$ in above considerations is $O(p)$ higher than the $p$-spin SK model, and this separation in the double-scaled limit is infinite so that we have enough room to separate a SSB phase and a spin glass phase. In Section \ref{ss:3.6} and \ref{sec:4.2}, we argue the SSB phase is 1-loop stable for $\b _c\ll \b\ll O(p)$, but the annealed free energy becomes unphysical when $\b\sim O(p)$, where a new phase transition to $p$-spin glass should occur.

The key observations of SSB from the large-$N$ saddle point analysis can be consistently traced back to microscopic origins from the spectrum of each realization of the random Hamiltonian. Identifying the initial Euclidean time slope of each color's spin correlator as an expectation value of a charge $D_a$ of each color, we explicitly carry out exact diagonalization at $d=3$, $p=2$ and $N=14,~16$ 
in Section \ref{sec:dd} to show that low energy states and high energy states in microcanonical ensemble, or low temperature and high temperature thermal states in canonical ensemble give different expectation values of the charges $D_a$ that are consistent with the large-$N$ saddle analysis. This confirms the microscopic origin of the observed large-$N$ phase transition.

\begin{figure}
    \centering
    \includegraphics[width=0.58\textwidth]{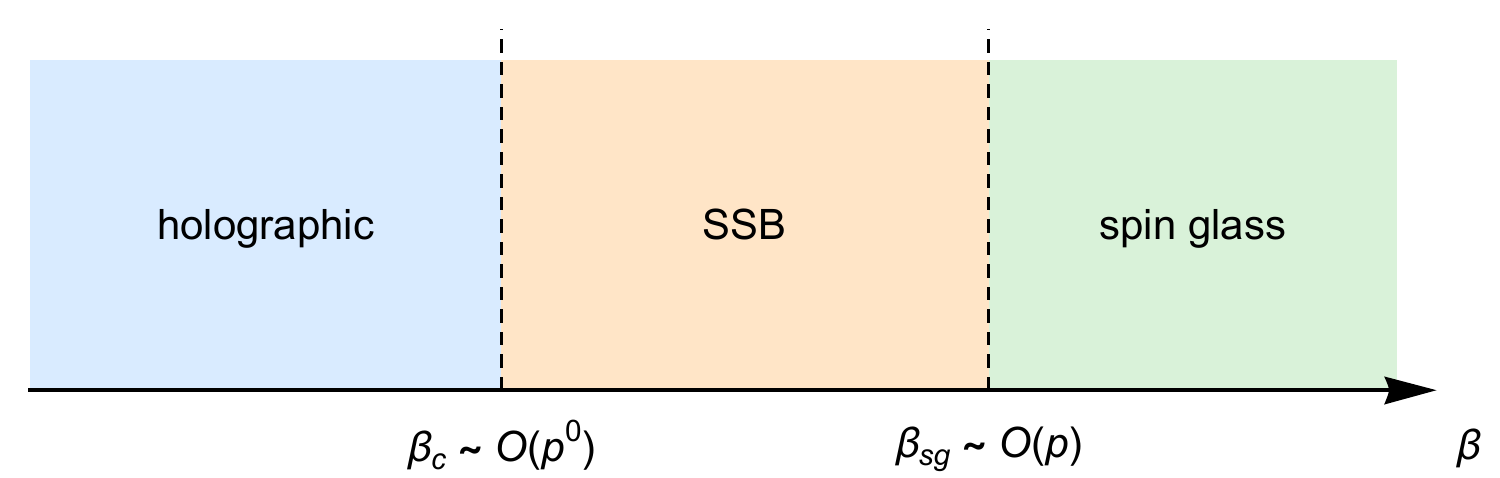}
    \caption{\label{fig:full-phase-diagram} The full phase diagram of dcSYK model.}
\end{figure}

In Section \ref{sec:RSB-numeric}, we numerically study two-site magnetization parameter $m^2$ and the corresponding Parisi parameter $\bar{Q}^2$ by exact diagonalization for $d=3,p=2$ and $N=14,16$, and confirm a spin glass phase in low temperatures with $\bar{Q}^2>0$ and $m^2\app 0$. In particular, we show that the spin glass phase transition can occur at each of the $d$ SSB saddles, and they are exactly the spin glass of the spin color preferred by the corresponding SSB saddle. Since we have arrived a $p$-spin SK model through SSB, the analytic derivation of replica symmetry breaking (RSB) is very similar to \cite{gardner1985spin,Gross:1984da}, which we show in Appendix \ref{app:G}. In summary, the dcSYK model exhibits a simple and clean mechanism of spontaneous symmetry breaking to connect a holographic phase with a spin glass phase. The phase diagram is illustrated in Figure \ref{fig:full-phase-diagram}.

Section \ref{sec:conclusion} summaries the main features of the low temperature phases and chaotic dynamics of the dcSYK model. Appendix \ref{app:A} includes a detailed analysis of the sub-dominant saddle near $\b_*$; Appendix \ref{app:smalld} includes a subleading correction of the SSB saddle; Appendix \ref{app:C} derives the effective Hamiltonian of the SSB phase in low temperature limit as a $p$-spin SK Hamiltonian; Appendix \ref{app:eigquad} is a technical supplementary for the 1-loop determinant of SSB saddle; Appendix \ref{sec:symmetry} covers a few discrete symmetries of dcSYK model, which affects numerics in a subtle way; Appendix \ref{app:G} shows analytically how the replicated partition function of dcSYK model reduces to $p$-spin SK model, so RSB follows exactly the same.

\paragraph*{Note added:} While we are writing up this paper, we notice the work~\cite{dai2026flavorsymmetrybreakingfate}, which studies a model that interpolates between our model and the model of~\cite{Berkooz:2024evs}. Since there is another component of DSSYK in \cite{dai2026flavorsymmetrybreakingfate}, the focus of that paper is consequences of changing the mixing between the DSSYK and the dcSYK, i.e. a change of the defining Hamiltonian. In our analysis, the phase transition is purely due to a change of temperature as in the standard thermodynamic setup.

\section{\texorpdfstring{$G$}{}-\texorpdfstring{$\Sigma$}{} description of the \texorpdfstring{$d$}{}-commuting SYK model}\label{sec2}

\subsection{The \texorpdfstring{$d$}{}-commuting SYK model}
The $d$-commuting SYK model \cite{Gao:2024lve} is defined using $2N$ Majorana fermions $\psi^{i}$ for $i=1,...,2N$ obeying $\{\psi^{i},\psi^{j}\}=2\delta^{ij}$. Its Hamiltonian is given by the sum over $d$ copies of commuting SYK models \cite{Gao:2023gta} labeled by $a=1,...,d$:
\begin{equation}
    H=\frac{1}{\sqrt{d}}\sum_{a=1}^{d}H_{a}=\frac{1}{\sqrt{d}}\sum_{a=1}^{d}\sum_{1\leq s_{1}<...<s_{p}\leq N}J^{a}_{s_{1},...,s_{p}}\chi^{a,s_{1}}...\chi^{a,s_{p}} \label{eq:2.1}
\end{equation}
The couplings $J^{a}_{s_{1},...,s_{p}}$ are independently random and obey a Gaussian distribution:
\begin{equation}\label{2.2}
    \mathbb{E}(J^{a}_{s_{1},...,s_{p}})=0, \quad\mathbb{E}[(J^{a}_{s_{1},...,s_{p}})^2]= J^{2}/\begin{pmatrix}
        N \\
        p
    \end{pmatrix}
\end{equation}
The objects $\chi^{a,s}$ are Hermitian fermion bilinears defined by
\begin{equation}\label{2.3}
    \chi^{a,s}=\mathrm{i}\psi^{L^{a}(s)}\psi^{R^{a}(s)}\equiv \frac{1}{2}\tilde{P}^{a,s}_{ij}\psi^{i}\psi^{j}
\end{equation}
which will be referred to as "spins" because they are hermitian, bosonic and have eigenvalues $\pm 1$ for each $a$ and $s$.
The coefficient matrices $\tilde{P}^{a,s}$ are a set of skew-symmetric matrices with entries of $\pm \mathrm{i}$ and $0$: 
\begin{equation}
    \tilde{P}^{a,s}_{ij}=\mathrm{i}\left[\delta^{L^{a}(s)}_{i}\delta^{R^{a}(s)}_{j}-\delta^{R^{a}(s)}_{i}\delta^{L^{a}(s)}_{j}\right]
\end{equation}
These matrices, through mappings $L^{a}(s)$ and $R^{a}(s)$ from the spin labels $\{s\}$ to fermion labels $\{i\}$, specify how the fermions combine into spins. 
A good choice is by \cite{Gao:2024lve}
\begin{equation}
    L^{a}(s)=2s-1,\quad R^{a}(s)=2+[(2s-4+2a)\mod 2N]    
\end{equation}
These spins $\chi^{a,s}$ with same $a$ commute with each other for all $s$, but $\chi^{a,s}$ with different $a$ do not commute for some $s$. Picking a fixed $a$, their spin eigenbases give a complete bases for the Hilbert space $\mH$, whose dimension is $\dim \mH=2^N$. Clearly, the eigenbases for different $a$ are not orthogonal.

In the main text, we consider only the annealed disorder. 
After ensemble averaging, the partition function is given by a Euclidean path integral
\begin{equation}\label{2.6}
    \mathbb{E}(Z)=\int \mc{D}\psi \, e^{-\frac{1}{4}\sum_{i}\int d\tau \psi^{i}\partial_{\tau}\psi^{i}}\exp\left[\frac{J^2}{2 d}\int d\tau_{1} d\tau_{2}\sum_{a} \left(\frac{1}{N}\sum_{s=1}^{N}\chi^{a,s}(\tau_{1})\chi^{a,s}(\tau_{2})\right)^{p}\right]
\end{equation}
Some subleading terms are omitted in the double-scaled limit.
The coefficient $\frac{1}{4}$ in the fermion kinetic term comes from the convention for the anti-commutation relation. The $\t$ integrals are performed over the thermal circle $(0,\beta)$. 

We deal with the path integral (\ref{2.6}) through the $G$-$\Sigma$ formalism \cite{Maldacena:2016hyu}.
Define the collective field
\begin{equation}\label{2.7}
    G^{a}(\t_{1},\t_{2})=\frac{1}{N}\sum_{s=1}^{N}\chi^{a,s}(\t_{1})\chi^{a,s}(\t_{2})
\end{equation}
In contrast to the similar field in regular SYK model, this bilocal field is symmetric under $(\t_{1}\leftrightarrow\t_{2})$.
By inserting a path integral over the symmetric bilocal Lagrange multiplier $\Sigma_{a}(\t_{1},\t_{2})$ into (\ref{2.6}):
\begin{equation}
    1=\int \mc{D}G\mc{D}\Sigma \exp\l[-\frac{1}{2}\sum_{a}\int d\t_{1} d\t_{2} \Sigma_{a}(\t_{1},\t_{2})\l(NG^{a}(\t_{1},\t_{2})-\sum_{s=1}^{N}\chi^{a,s}(\t_{1})\chi^{a,s}(\t_{2})\r)\r]
\end{equation}
The annealed partition function becomes 
\begin{equation}
    \mathbb{E}(Z)=\int \mc{D}G\mc{D}\Sigma \exp\l[\log Z_{\psi}[\Sigma]-\frac{N}{2}\sum_{a}\int d\t_{1} d\t_{2} \l(\Sigma_{a}G^{a}-\frac{J^2}{N d}(G^{a})^{p}\r)\r]
\end{equation}
$Z_{\psi}[\Sigma]$ is the fermion path integral with $\Sigma_{a}$ insertion
\begin{equation}\label{2.10}
    Z_{\psi}[\Sigma]=\int \mc{D}\psi\exp\l[-\frac{1}{4}\sum_{i}\int d\t \psi^i \partial_{\t}\psi^{i}+\frac{1}{2}\sum_{a,s}\int d\t_{1} d\t_{2} \Sigma_{a}(\t_{1},\t_{2})\chi^{a,s}(\t_{1})\chi^{a,s}(\t_{2})\r]
\end{equation}
This path integral cannot be evaluated exactly except for $d=1$. Nevertheless, we expect that $\log Z_{\psi}[\Sigma]$ is of order $O(N)$, and $\mathbb{E}(Z)$ can be evaluated by saddle approximation for large $N$. Variation of $\Sigma_a$ and $G^a$ leads to the following equations of motion
\begin{equation}\label{2.11}
    \Sigma_{a}(\t_{1},\t_{2})=\frac{pJ^2}{Nd}[G^{a}(\t_{1},\t_{2})]^{p-1},\quad G^{a}(\t_{1},\t_{2})=\frac{2}{N}\frac{\delta \log Z_{\psi}[\Sigma]}{\delta \Sigma_{a}(\t_{1},\t_{2})}
\end{equation}
\subsection{The Liouville-like theory in the double scaled limit}
Consider a special scaling limit known as the double scaled limit
\begin{equation}
    N\rightarrow \infty,\quad p\rightarrow \infty,\quad\lambda =\frac{4p^2}{N}=\mr{fixed}
\end{equation}
In this limit, SYK-like models admit an effective chord diagram description \cite{Berkooz:2018jqr}.
Using chord variables like chord numbers, \cite{Berkooz:2024ofm} develops a chord path integral that takes a similar form to the Liouville theory.
For our model \cite{Gao:2024lve}, the action for the Liouville-like theory takes the form of
\begin{equation}\label{2.13}
    \frac{1}{\lambda}\int^{\beta}_{0}d\t_{1}\int^{\t_{1}}_{0}d\t_{2}\l(\frac{1}{4}\sum_{a,b}J_{a}K_{ab}^{-1}\partial_{\t_{1}}\partial_{\t_{2}}J_{b}+\frac{\mc{J}^2}{d}\sum_{a}e^{J_{a}}\r),\quad K_{ab}=1-\delta_{ab}
\end{equation}
where the rescaled coupling $\mc{J}^2=\lambda J^2$. In this section we show that the same theory follows from a top-down collective field approach similar to \cite{Cotler:2016fpe}.~\footnote{Notice that an alternative mechanism for the emergence of a Liouville-type effective action from ensemble averaging over microscopic degrees of freedom was discussed
in~\cite{Peng:2020rno}.}

To see this, we notice that the equation of motion (\ref{2.11}) sets the scale of $\Sigma_{a}$ to be $O\l(\frac{pJ^2}{N}\r)\sim O\l(\frac{\mc{J}^2}{p}\r)$.
When the coupling $\mc{J}^2$ is of order $O(1)$, $\Sigma_{a}$ is of order $O\l(\frac{1}{p}\r)$.\footnote{More strictly speaking, it makes little sense to directly compare the scale of $\Sigma_{a}$ and $1$ because $\Sigma_{a}$ is dimensionful. The correct treatment is to consider the scale of dimensionless $\beta^{2}\Sigma_{a}$, which is $O\l(\frac{\beta^2 \mc{J}^2}{p}\r)$. This indicates that the Liouville-like theory could fail at sufficiently low temperatures $\beta\mc{J}\sim O(p)$. We will revisit this point in Section \ref{ss:3.6}.}
In the double scaled limit it suffices to evaluate the path integral to order $O\l(\frac{N}{p^2}\r)$ i.e. second order in $\Sigma_{a}$. Schematically, after integrating our $\psi^i$, we have
\begin{align}
        Z_{\psi}[\Sigma]=&Z_{\psi}[0]\exp\Bigg[\frac{N}{2}\sum_{a}\int d\t_{1} d\t_{2} {\Sigma}_{a}(\t_{1},\t_{2})\mathcal{A}^{a}(\t_{1},\t_{2})\nonq
    &+\frac{N}{8}\sum_{a,b}\int d\t_{1}...d\t_{4}{\Sigma}_{a}(\t_{1},\t_{2})\mathcal{K}^{ab}(\t_{1},\t_{2};\t_{3},\t_{4}){\Sigma}_{b}(\t_{3},\t_{4})\Bigg] \label{eq:2.14}
\end{align}

From the definition of $Z_{\psi}[\Sigma]$, we can identify $\Sigma_{a}$ as the source of $\mathcal{O}^{a}\equiv\frac{1}{N}\sum_{s}\chi^{a,s}(\t)\chi^{a,s}(\t')$, within a free theory of Majorana with a Lagrangian $\mathcal{L}=\frac{1}{4}\sum_{i}\psi^{i}\partial_{\t}\psi^{i}$.
Therefore the coefficients $\mathcal{A}^{a}(\t,\t')$ and $\mathcal{K}^{ab}(\t_{1},\t_{2};\t_{3},\t_{4})$ are connected correlators of $\mathcal{O}^{a}$ in the free theory:
\begin{align}
    \mathcal{A}^{a}(\t_{1},\t_{2})&=\langle \mathcal{O}^{a}(\t_{1},\t_{2})\rangle,\\
    \mathcal{K}^{ab}(\t_{1},\t_{2};\t_{3},\t_{4})&=N[\langle \mathcal{O}^{a}(\t_{1},\t_{2}) \mathcal{O}^{b}(\t_{3},\t_{4})\rangle- \langle \mathcal{O}^{a}(\t_{1},\t_{2})\rangle \langle \mathcal{O}^{b}(\t_{3},\t_{4})\rangle] \label{eq:2.16}
\end{align}
where the expectation values are defined by
\begin{equation}
    \langle \dots \rangle=\frac{\int \mathcal{D}\psi\,(\dots)\exp\left[-\frac{1}{4}\sum_{i}\int d\t \psi^{i}\partial_{\t}\psi^{i}\right]}{\int \mathcal{D}\psi\exp\left[-\frac{1}{4}\sum_{i}\int d\t \psi^{i}\partial_{\t}\psi^{i}\right]} \label{eq:2.17}
\end{equation}
where the normalization follows from the standard algorithm of removing vacuum diagrams for the effective action in quantum field theory.

Instead of computing them directly in the Lagrangian formalism, we will take a trick to simplify the computation by using the Hamiltonian formalism. The Lagrangian $\mathcal{L}=\frac{1}{4}\psi^{i}\partial_{\t}\psi^{i}$ leads to an anti-commutation relation for $\psi$ and specifies the Hamiltonian of the free theory as 
\begin{equation}
    \{\psi^{i},\psi^{j}\}=2\delta^{ij},\quad H=0
\end{equation}
And the expectation value is given by
\begin{equation}\label{2.18}
    \langle \dots \rangle= {\mathrm{Tr}\left[\mathcal{T}\{\dots\}\right]}
\end{equation}
where $\mathrm{Tr}$ is the trace over fermion Hilbert space and $\mathcal{T}$ is time ordering. The normalization is chosen to satisfy $\mathrm{Tr}\,\mathbb{I}=1$ by the definition in \eqref{eq:2.17}.

Since the Hamiltonian is trivial, the spins do not evolve with time in this theory, all time dependence comes from the time ordering. It immediately follows that
\begin{equation}
    \mathcal{A}^{a}(\tau,\tau')=\frac{1}{N}\sum_{s}\mathrm{Tr}[\mathcal{T}\{\chi^{a,s}(\tau)\chi^{a,s}(\tau')\}]=\frac{1}{N}\sum_{s}\mathrm{Tr}(\chi^{a,s})^{2}=1 \label{eq:2.20}
\end{equation}
The coefficients $ \mathcal{K}^{ab}$ involves ordering of four time variables. We can use the symmetry $\Sigma_{a}(\t_{1},\t_{2})=\Sigma_{a}(\t_{2},\t_{1})$ to constrain $\t_{1}>\t_{2}$ and $\t_{3}>\t_{4}$:
\begin{align}
    &\frac{N}{8}\sum_{a,b}\int d\t_{1}...d\t_{4}\mathcal{K}^{ab}\Sigma_{a}(\t_{1},\t_{2})\Sigma_{b}(\t_{3},\t_{4})\nonq
    =&\frac{N}{2}\sum_{a,b}\int d\t_{1}...d\t_{4}\Theta(\t_{1}>\t_{2})\Theta(\t_{3}>\t_{4})\mathcal{K}^{ab}\Sigma_{a}(\t_{1},\t_{2})\Sigma_{b}(\t_{3},\t_{4})
\end{align}
where $\Theta(x)=1$ if $x$ is true and $\Theta(x)=0$ otherwise. Due to \eqref{eq:2.20}, it follows from \eqref{eq:2.16} that
\begin{align}
    \frac{1}{N}\mathcal{K}^{ab}=&\frac{1}{N^{2}}\sum_{s,s'}\mathrm{Tr}\left[\mathcal{T}\{\chi^{a,s}(\t_{1})\chi^{a,s}(\t_{2})\chi^{b,s'}(\t_{3})\chi^{b,s'}(\t_{4})\}\right]-1
\end{align}
This expression can be non-zero only when the spins with different colors appear in a crossed order i.e. $\mathrm{Tr}(\chi^{a,s}\chi^{b,s'}\chi^{a,s}\chi^{b,s'})$, which corresponds to time ordering $\t_{1}>\t_{3}>\t_{2}>\t_{4}$ and  $\t_{3}>\t_{1}>\t_{4}>\t_{2}$.
Otherwise, we would obtain
\begin{equation}
    \sum_{s,s'}\mathrm{Tr}[(\chi^{a,s})^{2}(\chi^{b,s'})^{2}]-N^{2}=0
\end{equation}
Therefore, $\mathcal{K}^{ab}$ can be written as
\begin{align}
\Theta(\t_{1}>\t_{2})\Theta(\t_{3}>\t_{4})\mathcal{K}^{ab}=&N[\Theta(\t_{1}>\t_{3}>\t_{2}>\t_{4})+\Theta(\t_{3}>\t_{1}>\t_{4}>\t_{2})]\nonq 
    &\times\left[\frac{1}{N^{2}}\sum_{s,s'}\mathrm{Tr}(\chi^{a,s}\chi^{b,s'}\chi^{a,s}\chi^{b,s'})-1\right]
\end{align}

To proceed, we rewrite the sum over spin labels into a sum over fermion indices using
\begin{equation}
    P^{a}_{ij}=\delta_{i,\pi^{a}(j)}=\sum_{s}[\delta_{i,L^{a}(s)}\delta_{j,R^{a}(s)}+\delta_{i,R^{a}(s)}\delta_{j,L^{a}(s)}]
\end{equation}
We have:
\begin{equation}
   \sum_{s,s'}\chi^{a,s}\chi^{b,s'}\chi^{a,s}\chi^{b,s'}
    =\frac{1}{4}\sum_{i,j,k,l}P^{a}_{ij}P^{b}_{kl}\psi^{i}\psi^{j}\psi^{k}\psi^{l}\psi^{i}\psi^{j}\psi^{k}\psi^{l}
\end{equation}
The next step is to evaluate $\mathrm{Tr}(\psi^{i}\psi^{j}\psi^{k}\psi^{l}\psi^{i}\psi^{j}\psi^{k}\psi^{l})$. This computation is by exchanging the order of $\psi$'s to annihilate the pair with the same index by $\psi^i \psi^i=1$. 
This commutative relation can be rewritten as
\begin{equation}
    \psi^{i}\psi^{j}=(2\delta^{ij}-1)\psi^{j}\psi^{i}
\end{equation}
which leads to
\begin{equation}
    \mathrm{Tr}(\psi^{i}\psi^{j}\psi^{k}\psi^{l}\psi^{i}\psi^{j}\psi^{k}\psi^{l})=(2\delta^{ij}-1)(2\delta^{ik}-1)(2\delta^{il}-1)(2\delta^{jk}-1)(2\delta^{jl}-1)(2\delta^{kl}-1)
\end{equation}
Since each spin pairs two different Majorana fermions, the pairing tensor $P^{a}_{ii}=0$, and thus $ P^{a}_{ij}\delta^{ij}=0$, where $i$ and $j$ are not summed. Through some algebra, we would arrive at
\begin{align}
    \frac{1}{4N^{2}}\sum_{i,j,k,l}P^{a}_{ij}P^{b}_{kl}\mathrm{Tr}(\psi^{i}\psi^{j}\psi^{k}\psi^{l}\psi^{i}\psi^{j}\psi^{k}\psi^{l})=1-\frac{4}{N}K^{ab},\quad K^{ab}= 1-\delta^{ab}
\end{align}   
This leads to the chord-like result of $\mathcal{K}^{ab}$:
\begin{align}
\Theta(\t_{1}>\t_{2})\Theta(\t_{3}>\t_{4})\mathcal{K}^{ab}=-4[\Theta(\t_{1}>\t_{3}>\t_{2}>\t_{4})+\Theta(\t_{3}>\t_{1}>\t_{4}>\t_{2})]K^{ab}
\end{align}

This formula can be identified as the Green's function for the kinetic term of a specific Liouville theory \cite{Lin:2023trc} defined on the triangular domain $\t_1>\t_2$ with Dirichlet boundary condition. More precisely, we write
\begin{equation}
    \mc{K}^{ab}=-4K^{ab}(\partial_{\t_{1}}\partial_{\t_{2}})^{-1}
\end{equation}
and the $G\Sigma$ theory boils down to
\begin{align}
    \mathbb{E}(Z)=&Z_{\psi}[0]\int \mc{D}G\mc{D}\Sigma\exp\Bigg[-\frac{N}{2}\sum_{a,b}\int d\t_{1}...d\t_{4}\Sigma_{a}(\t_{1},\t_{2})K^{ab}\l(\frac{1}{4}\partial_{\t_{1}}\partial_{\t_{2}}\r)^{-1}\Sigma_{b}(\t_{3},\t_{4})\nonq
   & -\frac{N}{2 }\sum_{a}\int d\t_{1}d\t_{2}\Bigg(\Sigma_{a}(G^{a}-1)-\frac{\mc{J}^2}{\lambda Nd}(G^{a})^{p}\Bigg)\Bigg]\qquad
\end{align}
Setting the large $p$ ansatz for $G^{a}$ as
\begin{equation}
    G^{a}(\t_{1},\t_{2})=1+\frac{J_{a}(\t_{1},\t_{2})}{p}
\end{equation}
and integrating out $\Sigma_{a}$, we arrive at the Liouville-like effective theory\footnote{Since $K$ has one positive and $d-1$ negative eigenvalues, the Gaussian $\Sigma$ integral does not converge on real axis. The shown determinant is only schematic: the correct treatment requires analytically continued steepest-descent contours, with the associated determinant phase and normalization left implicit. For examples illustrating the importance of the choice
of integration contours in determining the contributing saddles in SYK-like models, see~\cite{Peng:2022pfa}.}
\begin{equation}\label{2.33}
    \mathbb{E}(Z)=\frac{Z_{\psi}[0]}{\det^{\frac{1}{2}}\l[K(\partial_{\t_{1}}\partial_{\t_{2}})^{-1}\r]}\int \mc{D}J_a\exp\l[\frac{1}{2\lambda}\int d\t_{1}d\t_{2}\l(\frac{1}{4}\sum_{a,b}J_{a}K_{ab}^{-1}\partial_{\t_{1}}\partial_{\t_{2}}J_{b}+\frac{\mc{J}^2}{d}\sum_{a}e^{J_{a}}\r)\r]
\end{equation}
which is exactly the same as  (\ref{2.13}), up to a restriction of integration region to $\t_{1}>\t_{2}$ using $J_{a}(\t_{1},\t_{2})=J_{a}(\t_{2},\t_{1})$.

\section{Spontaneous symmetry breaking and a phase transition}\label{sec3}

From now on we focus on the semiclassical $\lambda\rightarrow 0$ limit to discuss the phase transition of the $d$-commuting SYK model, predicted in \cite{Gao:2024lve}. This limit is also known as the large $p$ limit $1\ll p^2\ll N$ in SYK literature \cite{Maldacena:2016hyu,Cotler:2016fpe}.
In this limit, the path integral is controlled by semiclassical saddles since the action is proportional to $1/\lambda$.

The saddle equation is given by the variation of \eqref{2.33} with respect to $J_{a}$:
\begin{equation}\label{eq:saddlepre}
    \sum_{b}K_{ab}^{-1}\partial_{\t_{1}}\partial_{\t_{2}}J_{b}=-\frac{2\mc{J}^2}{d}e^{J_{a}}
\end{equation}
Assuming time translation symmetry such that the saddle point solutions only depend on $\t_{1}-\t_{2}$.
We can use a rescaled coordinate $z\equiv\frac{\t_{1}-\t_{2}}{\beta}\in (0,1)$ to rewrite \eqref{eq:saddlepre} as
\begin{equation}
    \partial_{z}^{2}J_{a}(z)=\frac{2\beta^{2}\mc{J}^2}{d}\sum_{b\neq a}e^{J_{b}(z)} \label{eq:3.2}
\end{equation}
The boundary conditions are
\begin{equation}
    J_{a}(0)=J_{a}(1)=0
\end{equation}
Due to the KMS condition obeyed by thermal two-point functions, the fields should also satisfy
\begin{equation}
    J_{a}(z)=J_{a}(1-z)
\end{equation}
One can therefore solve the equations of motion on the interval $z\in (1/2,1)$ with an alternative boundary condition 
\begin{equation}
    J_{a}'\l(1/2\r)=0,\quad J_a(1)=0
\end{equation}

Setting $\mc{J}=1$ for convenience, which amounts to measuring the temperature in units of $\mc{\b}$. We have solved the equations of motion \eqref{eq:3.2} in \cite{Gao:2024lve} with the homogeneous ansatz
\be
J_1=J_2=\cdots =J_d\equiv J_h
\ee 
which leads to
\begin{equation}
    \partial_{z}^{2}J_{h}=\frac{2(d-1)\beta^{2}}{d}e^{J_{h}}
\end{equation}
This equation is the same for the large $p$ SYK model, and the solution is in the same form \cite{Maldacena:2016hyu}:
\begin{equation}\label{eq:Jh}
    e^{J_{h}}=\frac{\cos^{2}\frac{\pi v}{2}}{\cos^{2}\left[\frac{\pi v}{2}\l(1-2z\r)\right]},\,\,\frac{\pi v}{\cos \frac{\pi v}{2}}=\sqrt{\frac{(d-1)\beta^{2}}{d}}
\end{equation}
However, this homogeneous saddle will be unstable for low enough temperature $\b>\b_*$ if the 1-loop corrections are included (at least for $d<9$), as analyzed in \cite{Gao:2024lve}. This naturally calls for a thermodynamic phase transition at a critical temperature $\b_c$.

To solve the new phase, we must break the homogeneous ansatz. Clearly, the homogeneous ansatz has $S_d$ permutation symmetry. A natural and simple spontaneous symmetry breaking (SSB) pattern is $S_d\ra S_{d-1}$, which implies the following ansatz
\be 
J_{1}\neq J_{2}=...=J_{d-1}=J_{d}
\ee 
and the equations of motion  \eqref{eq:3.2} splits into two equations
\begin{equation}\label{eq:saddleJ}
    \partial_{z}^{2}J_{1}=\frac{2(d-1)\beta^{2}}{d}e^{J_{d}},\quad\partial_{z}^{2}J_{d}=\frac{2\beta^{2}}{d}\l[e^{J_{1}}+(d-2)e^{J_{d}}\r]
\end{equation}
This set of equations is similar to the model of \cite{Berkooz:2024evs, Berkooz:2024ofm}. Indeed, we will see that the two models share a similar phase structure, so the analysis in this paper can be applied to that model as well. We call the inhomogeneous solution to \eqref{eq:saddleJ} as SSB saddle. When there are more than one inhomogeneous solutions, SSB saddle refers to the dominant one and others are labeled as sub-dominant saddles.

\subsection{A summary of the numeric solutions}

Given the nonlinear equations \eqref{eq:saddleJ}, it is not obvious how to get an analytic solution or a good  approximation. On the other hand, the studies in \cite{Gao:2024lve} indicates a critical temperature (at least for $d<9$), where the homogeneous ansatz fails. Therefore, we can first numerically search for solutions below that temperature before an analytic study of them. 

\begin{figure}
    \centering
    \includegraphics[width=0.48\textwidth]{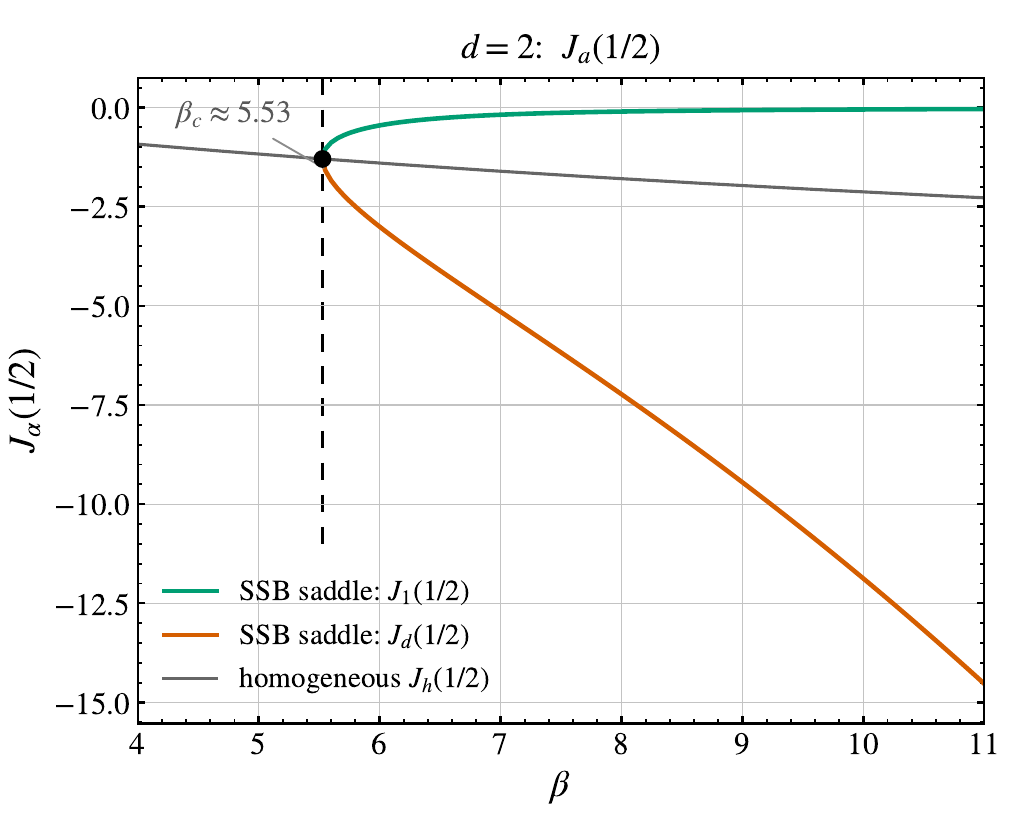}
    \caption{\label{fig:d2}The saddle structure at $d=2$: the pair $\l(J_{1}(1/2),J_{d}(1/2)\r)$ of the SSB saddle (numerical solution of \eqref{eq:d2saddle}) bifurcates continuously from the homogeneous value $J_{h}(1/2)$ (\eqref{eq:Jh} in gray) at $\beta_0=\b_*=\beta_{c}=5.53$ (dashed line). The $\mathbb{Z}_{2}$ partner of the branch is obtained by exchanging $J_{1}\leftrightarrow J_{d}$. At larger $\beta$ the branch approaches the quasi-integrable form \eqref{3.25} and \eqref{3.26}.}
\end{figure}

\begin{figure}
    \centering
    \includegraphics[width=\textwidth]{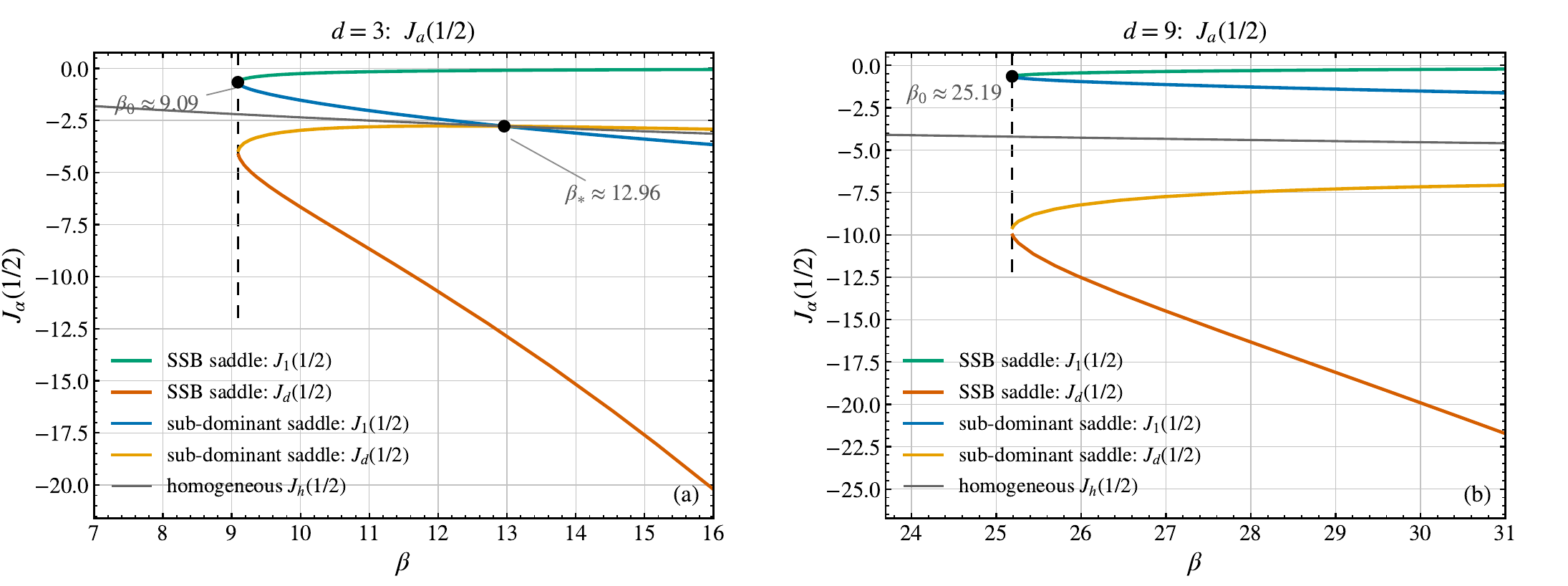}
    \caption{Various $J_{a}(1/2)$ plotted against $\beta$: left panel $d=3$ ($7<\beta<16$), right panel $d=9$ ($23.7<\beta<31$). The blue and yellow curves are $J_{1}(1/2)$ and $J_{d}(1/2)$ of one inhomogeneous solution, referred to as the ``sub-dominant saddle", while the green and red lines are for the "SSB saddle". The gray curve is the homogeneous saddle, for which the analytical expression and the numerics agree well. Black dashed lines mark $\beta_{0}$ at which both inhomogeneous pairs emerge (black dots). Left panel ($d=3$): at $\beta_{*}\approx12.96$ the sub-dominant branch merges into the homogeneous saddle (black dot). Right panel ($d=9$): the sub-dominant branch approaches the homogeneous curve from above and below without merging, so no $\beta_{*}$ exists. \label{fig1}}
\end{figure}

Note that the second-order derivatives of the fields are all positive by \eqref{eq:saddleJ}, the solutions $J_1$ and $J_d$ must be concave functions. By KMS symmetry, they should also be symmetric about $z=\frac{1}{2}$. We draw the solution in the range of $z\in[1/2,1]$ in Figure \ref{fig2} as an example for $d=3$ and $\b=12$, which is greater than the critical value $\b_*\app 9.09$ in \cite{Gao:2024lve}.\footnote{In \cite{Gao:2024lve} we used a different notation $\b_c$ for ``the $\b_*$ here".} From the figure, we see that all solutions are qualitatively similar but with different depths at $z=1/2$. Therefore, we will use the minimal value of $J_{a}$ at $z=\frac{1}{2}$ to characterize different solutions. We plot them against the inverse temperature $\beta$ for a presentation of solutions in Figure \ref{fig:d2} ($d=2$) and Figure \ref{fig1} ($d=3$ and $d=9$). From these figures, we find that the minimal values $J_a(1/2)$ behave quite differently for different choices of $d$. It turns out that there are three cases: $d=2$, $3\leq d\leq 8$ and $d\geq 9$, which will be discussed separately.

\paragraph*{Case $d=2$:}
For $d=2$, the saddle equations (\ref{eq:saddleJ}) becomes 
\be 
J_{1}''=\beta^2 e^{J_d},\quad J_{d}''=\beta^2 e^{J_1}
\ee
which is $\mathbb{Z}_2$-symmetric under $J_1\leftrightarrow J_{d}$. Restricting to the $J_{1}>J_{d}$ branch, we find one additional inhomogeneous solution that is continuously related to the homogeneous solution. The values $J_{a}(1/2)$ are plotted in Figure \ref{fig:d2}. As we can see in the figure, an SSB saddle with $J_1\neq J_d$ emerges at $\b=\b_0\app 5.53$, which is the critical temperature $\b_*$ computed in \cite{Gao:2024lve}. The critical temperature $\b_*$ in \cite{Gao:2024lve} reflects the singularity of the 1-loop determinant around the homogeneous saddle. Physically, this means that zero modes or null directions emerge at $\b_*$, where the homogeneous saddle becomes unstable. It is not always the thermodynamic critical temperature because $\b_*$ does not exist for $d\geq 9$. However, for $d=2$ the SSB saddle is the only new saddle additional to the homogeneous one, and thus we should expect a second order phase transition at $\b=\b_0=\b_*$, which is the true thermodynamical critical temperature $\b_c$.

As we lower the temperature, the SSB saddle has larger difference between the two solutions $J_1$ and $J_d$. In Figure \ref{fig:d2}, $J_d\ra -\infty$ implies that the two-point function $G^d(z)=e^{J_d(z)/p}$ is largely suppressed. On the other hand, $J_1\ra 0$ implies that the two-point function $G^1(z)=e^{J_1(z)/p}$ is almost a constant. We will show analytically in later subsections that the SSB saddle is in a similar form as the quasi-integral saddle in \cite{Berkooz:2024ofm} in low temperatures. The low temperature limit leads to the correlation function of the integrable $p$-spin SK model \cite{Sherrington:1975,Gross:1984da} or the commuting SYK model \cite{Gao:2023gta}. This gives a complete phase diagram (see Figure \ref{fig:phasediagram}) between the holographic phase (homogeneous) to integrable phase (low $T$ inhomogeneous) of the $d$-commuting SYK model through the mechanism of spontaneous symmetry breaking. 

In Figure \ref{fig:d2}, we restricted to the $J_{1}>J_{d}$ branch. By permutation symmetry $1\leftrightarrow 2$, we will have the other branch with $J_d>J_1$. By the general picture of SSB, the system will randomly pick either saddle of suppressing the two-point function of $J_1$ or $J_d$. Indeed, this is true for generic $d$ SSB phase. Since the SSB saddles can switch to each other by the coset $S_d/S_{d-1}$ that has $d$ elements, we will focus on the scenario with $J_1>J_d$ throughout this paper unless otherwise specified.

\paragraph*{Case $3\leq d\leq 8$:}

The left panel of Figure \ref{fig1} plots $J_{a}(1/2)$ of various solutions for $d=3$ and other $d$'s are qualitatively similar. In this case, we discover numerically two additional sets of inhomogeneous solutions besides the homogeneous one. They emerge at the same branching temperature $\beta_0\app 9.09$. The solution given in green and red curves has larger difference between $J_1$ and $J_d$ and are the SSB saddle, whose low temperature limit is similar to the quasi-integrable solution of \cite{Berkooz:2024ofm} and connects to the $p$-spin SK model. As we will show in Section \ref{ss:onshell}, the blue and yellow curves also have spontaneous symmetry breaking but correspond to a sub-dominant saddle with higher free energy than the SSB saddle. Note that the blue and yellow curves from the sub-dominant saddle merge to the homogeneous saddle at a temperature $\b_*$, which is exactly the critical temperature computed in \cite{Gao:2024lve} reflecting the instability of the homogeneous saddle. Therefore, we can easily infer: for $\b_0<\b<\b_*$, the sub-dominant saddle is locally unstable (local maximum in free energy) and the homogeneous saddle is locally stable; for $\b_*<\b$, the sub-dominant saddle is locally stable (local minimum in free energy) and the homogeneous saddle is locally unstable. This transition is illustrated in Figure \ref{fig:F}.

However, this transition is not the thermodynamical phase transition because the SSB saddle may have a free energy lower than the homogeneous saddle at a temperature $\b_c\in(\b_0,\b_*)$. In Section \ref{ss:onshell}, we explicitly show this is the case by comparing the free energies. This means that the phase transition for $3\leq d\leq 8$ through SSB is a first-order phase transition.

\paragraph*{Case $d\geq 9$:}

The right panel of Figure \ref{fig1} plots $J_{a}(1/2)$ of various solutions for $d=9$ and other $d>9$ cases are qualitatively similar. Similar to the case  $3\leq d\leq 8$, there are two inhomogeneous saddles emerge at a branching temperature $\b_0\app 25.19$. The red and green solutions with larger $|J_1-J_d|$ are SSB saddles with lower free energy, while the blue and yellow solutions are sub-dominant saddles with higher free energy. However, the difference is that the blue and yellow solutions never coincide with the homogeneous saddle. In other words, the sub-dominant saddle is always locally unstable, and the homogeneous saddle is always locally stable. This is consistent with the analysis in \cite{Gao:2024lve} that there is no 1-loop instability for the homogeneous saddle with $d\geq 9$ as we lower the temperature. Nevertheless, we show in Section \ref{ss:onshell} that there exists a thermodynamic critical temperature $\b_*>\b_0$, below which the SSB saddle will have lower free energy than the homogeneous saddle. Therefore, the phase transition is again first-order and is illustrated in Figure \ref{fig:phasediagram}.

The rest of this section is devoted to finding an analytic understanding of the SSB saddle in low temperatures. In particular, we find the analytic approximation works well even in the intermediate temperatures. Moreover, using a double-scaled large $d$ analysis in Section \ref{sec:3.4}, we solve the temperature $\b_0$, at which the inhomogeneous saddles emerge, as a simple linear function \eqref{eq:beta0nlo} of $d$ with tiny error for all $d\geq 4$. Some analysis for the sub-dominant saddle will be briefly discussed and more details are collected in Appendix \ref{app:A}. For the technical convenience, we will start with the case of $3\leq d\leq 8$, and discuss the other two cases afterwards.

\subsection{Case \texorpdfstring{$3\leq d\leq 8$}{}}\label{ss:quasiint}

We will first perturbatively study the SSB saddle. In the large $\beta$ limit, we can see that $J_{1}\rightarrow 0$ and $J_{d}$ is very negative, namely $e^{J_{1}}\sim 1$ and $e^{J_{d}}\sim 0$. Under this limit, we have
\begin{equation}
    \partial_{z}^{2}J_{1}=0,\,\,\partial_{z}^{2}J_{d}=\frac{2\beta^{2}}{d}\Rightarrow J_{1}=0,\,\, J_{d}=-\frac{\beta^{2}}{d}z(1-z) \label{eq:3.12}
\end{equation}
In \cite{Berkooz:2024ofm}, they plug this leading order solution into the equation of motion, integrate twice to get the next order, and iterate. 
Here we adopt another approach that exploits hints from the numerical results and shows some interesting underlying structure in return. 

\begin{figure}
    \centering
    \begin{subfigure}{0.78\textwidth}
    \centering
     \includegraphics[width=\linewidth]{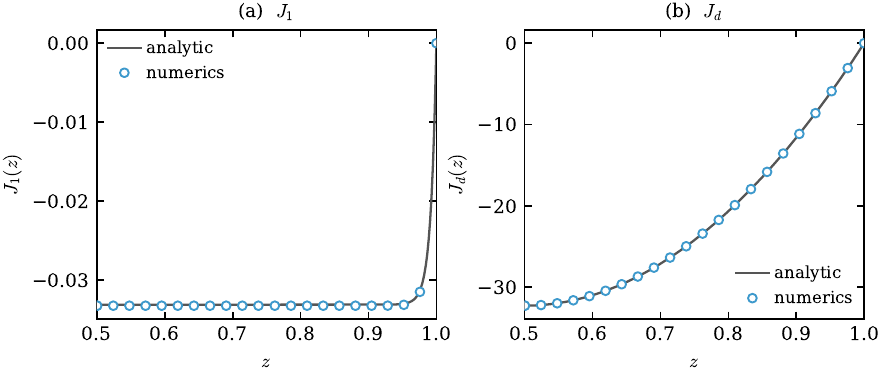}   
     \label{fig:3a}
    \end{subfigure}
    \begin{subfigure}{0.78\textwidth}
    \centering
    \includegraphics[width=\linewidth]{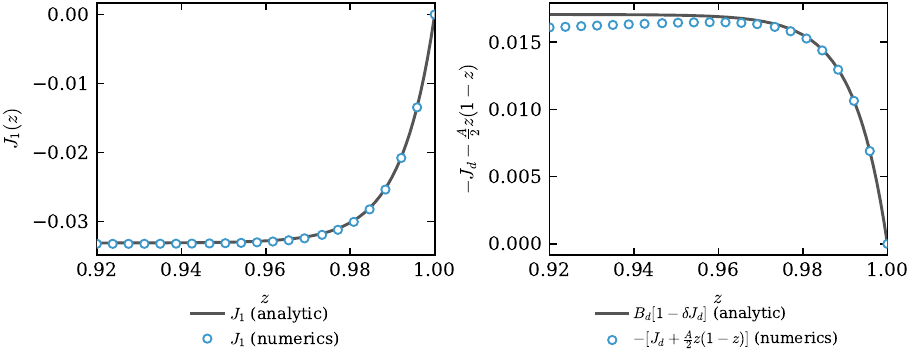}
    \label{fig8}
    \end{subfigure}

    \caption{(Top) The open circles are numerical solution for the SSB saddle at $\beta=20$ and $d=3$, and the black curve is the analytic approximation with ansatz \eqref{3.25} and \eqref{3.26}. The left panel is $J_1(z)$ and the right panel is $J_d(z)$. The maximal relative deviation over the plotted range is $0.6\%$ for $J_{1}$ and $0.01\%$ for $J_{d}$; the accuracy as a function of $\beta$ is shown in Figure~\ref{fig:smallderr}. (Bottom) The  SSB saddle near the boundary with $z\in[0.92,1]$. Note that for the right panel we have subtract the leading parabola term to visualize the subleading errors. The deviation between numerics and analytics grows monotonically into the interior, reaching $\sim6\%$ at $z=0.92$, the expected size of the neglected $O(1/\beta)$ terms.}
    \label{fig4}
\end{figure}

The hints come from the shape of the curve, as shown in Figure \ref{fig4}. Notice that $J_{1}$ is not only small, but also very flat, except when near the boundary $z=0,1$. This is understandable since the derivative $J'_{z}$ satisfies $J'_{1}(1/2)=0$ and $J''_{1}(z)=\frac{2(d-1)\beta^2}{d}e^{J_{d}(z)}$, which leads to
\begin{equation}
    J'_{1}(z)=\frac{2(d-1)\beta^2}{d}\int^{z}_{\frac{1}{2}}e^{J_{d}(s)}ds \label{eq:3.13}
\end{equation} 
For most of $s<1$ the integrand $e^{J_{d}(s)}\ll 1$, thus $J'_{1}\sim 0$ and $J_{1}\sim (\mr{const})$. This argument does not change until $z\sim 0$ or $1$ because it must obey the boundary condition $J_1(1)=J_d(1)=0$. Then the integral \eqref{eq:3.13} can receive contributions from the near-boundary region where $e^{J_{d}}\sim O(1)$. 
These contributions enable $J_{1}$ to quickly interpolate between $J_{1}(1/2)$ and $0$ given $\b$ is relatively large. 

With this observation, we may have an ansatz for $J_{1}$
\begin{equation}\label{3.25}
    J_{1}(z)=-B_{1}[1-\delta J_{1}(z)]
\end{equation}
where  $B_{1}$ is a constant, $\delta J_{1}(z)$ is $0$ for most of $z$ but quickly evolves to $1$ when near the boundary. 
In addition, since $J_{1}$ is mostly constant (except for near the boundary), $J_{d}$ should be mostly parabolic (except when near the boundary) following from \eqref{eq:3.12}. The ansatz goes as
\begin{equation}\label{3.26}
    J_{d}(z)=-\frac{1}{2}Az(1-z)-B_{d}[1-\delta J_{d}(z)]
\end{equation}
where $\delta J_{d}$ is defined similarly as $\delta J_{1}$. The large coefficient $A\sim O(\beta^{2}/d)$ ensures that $e^{J_{d}}$ can be ignored for most of $z$.

The equations of motion for $\d J_1$ and $\d J_d$ are
\begin{equation}
    B_{1}\partial_{z}^{2}\delta J_{1}=\frac{2(d-1)\beta^{2}}{d}e^{-\frac{1}{2}Az(1-z)-B_{d}(1-\delta J_{d})}
\end{equation}
\begin{equation}
    A+B_{d}\partial_{z}^{2}\delta J_{d}=\frac{2\beta^{2}}{d}\l(e^{-B_{1}(1-\delta J_{1})}+(d-2)e^{-\frac{1}{2}Az(1-z)-B_{d}(1-\delta J_{d})}\r)
\end{equation}
When $z$ is not near the edge, ignoring exponentially suppressed $e^{-O(A)}$ terms we have
\begin{equation}\label{3.29}
    A=\frac{2\beta^{2}}{d}e^{-B_{1}}
\end{equation}
This equation sets the scale of $A\sim \b^2/d\gg 1$ given $e^{-B_1}\sim O(1)$ as we will see shortly.

When $z$ is near the edge, say $z\sim 1$, we zoom in by defining 
\begin{equation}
    z=1-\frac{x}{A} \label{eq:3.19}
\end{equation}
In terms of $x$, the equations of motion are
\begin{align}
    \partial_{x}^{2}\delta J_{1}&=\frac{2(d-1)\beta^{2}}{d A^{2}B_{1}}e^{-\frac{1}{2}x(1-x/A)-B_{d}(1-\delta J_{d})}\label{3.32}\\
    \partial_{x}^{2}\delta J_{d}&=\frac{2\beta^{2}}{dA^{2}B_{d}}\l(e^{-B_{1}(1-\delta J_{1})}-e^{-B_{1}}+(d-2)e^{-\frac{1}{2}x(1-x/A)-B_{d}(1-\delta J_{d})}\r)\label{3.33}
\end{align}
with boundary conditions
\begin{equation}
    \delta J_{a}|_{x=0}=1,\quad \delta J_{a}|_{x\rightarrow +\infty}=0,\quad \partial_{x}\delta J_{a}|_{x\rightarrow +\infty}=0 \label{eq:3.22}
\end{equation}
The conditions at infinity fix the form of $\delta J_{a}$, then the condition at $x=0$ fixes the value of parameters.

Since $d\sim O(1)$, we may consider $d\ll \beta$. Near the edge, the LHS of \eqref{3.32} and \eqref{3.33} are both $O(1)$, which implies that the coefficients on the RHS should be the same order, which yields $B_{a}\sim O\l(\frac{d^2}{\beta^2}\r)\ll 1$. Given this scaling, we can only keep the leading terms in the exponentials of the equations of motion at the edge:
\begin{equation}
    \partial_{x}^{2}\delta J_{1}\approx \frac{2(d-1)\beta^{2}}{dA^{2}B_{1}}e^{-\frac{x}{2}},\qquad \partial_{x}^{2}\delta J_{d}\approx \frac{2(d-2)\beta^{2}}{dA^{2}B_{d}}e^{-\frac{x}{2}}
\end{equation}
Since $d\geq 3$, incorporating the boundary conditions we have
\begin{equation}\label{3.37}
    \delta J_{1}=\delta J_{d}=e^{-\frac{x}{2}},\qquad B_{1}=\frac{d-1}{d-2}B_{d}=\frac{8(d-1) \beta^{2}}{dA^{2}}=\frac{2d(d-1)}{\beta^{2}}e^{2B_{1}}
\end{equation}
Together with (\ref{3.29}) the last relation resums an infinite series of $1/\beta$ in terms of the Lambert-$W$ function\footnote{$W_0(x)$ is defined as the principal value of $W_0e^{W_0}=x$. }
\begin{equation}
\begin{aligned}
    B_{1}&=-\frac{1}{2}W_{0}\l(-\frac{4d(d-1)}{\beta^{2}}\r),~ B_{d}=-\frac{1}{2}\frac{d-2}{d-1}W_{0}\l(-\frac{4d(d-1)}{\beta^{2}}\r)\\
    A&=\frac{2\beta^{2}}{d}e^{\frac{1}{2}W_{0}\l(-4d(d-1)/\beta^{2}\r)}
\end{aligned}
\end{equation}
The numerical solution of the saddle-point equations selects the principal branch $W_0(x)$ because $B_{1}\sim 2d(d-1)/\beta^{2}\ll1$; the second real branch $W_{-1}$, available on $[-e^{-1},0)$, is not realized for this saddle. We note that (\ref{3.29}) also fixes the branch of $A$.

We can feed these results back into the equations to improve the results. Expanding the exponentials to the next order in $1/\beta^{2}$ with $\delta J_{1}=\delta J_{d}=e^{-x/2}$, integrating twice with the boundary conditions, and finally imposing $\delta J_{a}|_{x=0}=1$ gives the next order in closed form. 
The algebra is straightforward and is collected in Appendix~\ref{app:smalld}.

There are two features of the higher order solution are worth recording here. First, at this order the two profiles are equal,
\begin{equation}\label{3.38}
    \delta J_{1}=\delta J_{d}= e^{-\frac{x}{2}}\l[1+\frac{d}{4\beta^{2}}x(x+8)-\frac{d(d-2)}{2\beta^2}(1-e^{-\frac{x}{2}})\r]+O\l(\frac{1}{\beta^{4}}\r),
\end{equation}
even though the two fields obey different equations and are normalized by different coefficients $B_{a}$. Second, the coefficients themselves are corrected to
\begin{equation}\label{38}
\begin{aligned}
    B_{1}&=\frac{8(d-1)\beta^{2}}{dA^{2}}\l(1+\frac{3d(6-d)}{2\beta^{2}}\r),\\
    B_{d}&=\frac{8(d-2)\beta^2}{dA^{2}}\l[1+\frac{1}{\beta^{2}}\l(\frac{3d(6-d)}{2}+\frac{2d(d-1)}{d-2}\r)\r],
\end{aligned}
\end{equation}
which combined with (\ref{3.29}) gives the Lambert-$W$ forms
\begin{equation}
\begin{aligned}\label{3.41}
B_{1}&=-\frac{1}{2}W_{0}\left[-\frac{4d(d-1)}{\beta^{2}}\l(1+\frac{3d(6-d)}{2\beta^{2}}\r)\right],\quad A=\frac{2\beta^{2}}{d}e^{\frac{1}{2}W_{0}\left[-\frac{4d(d-1)}{\beta^{2}}\l(1+\frac{3d(6-d)}{2\beta^{2}}\r)\right]}\\
    B_{d}&=-\frac{1}{2}\l(\frac{d-2}{d-1}\r)\l[1+\frac{2d(d-1)}{(d-2)\beta^{2}}\r]W_{0}\left[-\frac{4d(d-1)}{\beta^{2}}\l(1+\frac{3d(6-d)}{2\beta^{2}}\r)\right]
\end{aligned}
\end{equation}
Substituting the corrected profiles back into the exact equations of motion leaves a residual of order $O\l(\frac{1}{\beta^{4}}\r)$ only, as expected at this order. We have also compared the corrected profiles and coefficients with a numerical solution of the exact saddle-point equations: the relative deviations are at the sub-percent level and decrease with $\beta$ for $d=3$ and $\beta>\b_*$, the thermodynamic phase transition temperature (see Section \ref{ss:onshell}), as illustrated in Figure~\ref{fig:smallderr} of Appendix~\ref{app:smalld}. For the full range of $z$, we show the comparison between our analytic approximation and the numeric result for $d=3$ in Figure \ref{fig4}. The comparison shows a very nice match with tiny errors. 

For the sub-dominant saddle, as we see from the left panel of Figure \ref{fig1} that the sub-dominant saddle has solutions of $J_1$ and $J_d$ relatively close to the homogeneous saddle, it is not easy to find a good small parameter or function to do a perturbative expansion. It turns out that we are only able to do a perturbative expansion in $\b$ around $\b_*$, the transition point where the homogeneous saddle coincides with the sub-dominant saddle. This is essentially the same analysis in \cite{Gao:2024lve}, in which we find a null direction $\xi$ in the space of solutions around the homogeneous saddle at $\b_*$. At leading order, the sub-dominant saddle must deviate from the homogeneous saddle along this null direction
\be 
J_1-J_d = \e C \xi,\quad \e\equiv (\b^2-\b_*^2)/\b_*^2 \label{eq:3.29}
\ee
because the variation of the action is trivial along $\xi$. To determine the coefficient $C$, we need to go to the second order of $\e$ and compute it via a numeric integral. We include this computation in Appendix \ref{ss:subdom}.

\subsection{Case \texorpdfstring{$d=2$}{}}\label{ss:d2}
At $d=2$, the inhomogeneous equations of motion \eqref{eq:saddleJ}  reduce to a symmetric pair:
\begin{equation}\label{eq:d2saddle}
    \partial_{z}^{2}J_{1}=\beta^{2}e^{J_{d}},\qquad \partial_{z}^{2}J_{d}=\beta^{2}e^{J_{1}},
\end{equation}
which enjoys the $\mathbb{Z}_{2}$ symmetry $J_{1}\leftrightarrow J_{d}$. As we mentioned before, we will consider the case with $J_{1}>J_{d}$, and the $\Z_2$ symmetry implies the other solution with $J_d>J_1$ by a swap. As shown in Figure \ref{fig:d2}), the SSB saddle emerges from the homogeneous saddle at $\b_0=\b_*=\beta_{c}$ and grows at large $\beta$ into the SSB saddle in low temperature limit.

\begin{figure}
    \centering
    \centering
    \begin{subfigure}{0.78\textwidth}
    \centering
     \includegraphics[width=\linewidth]{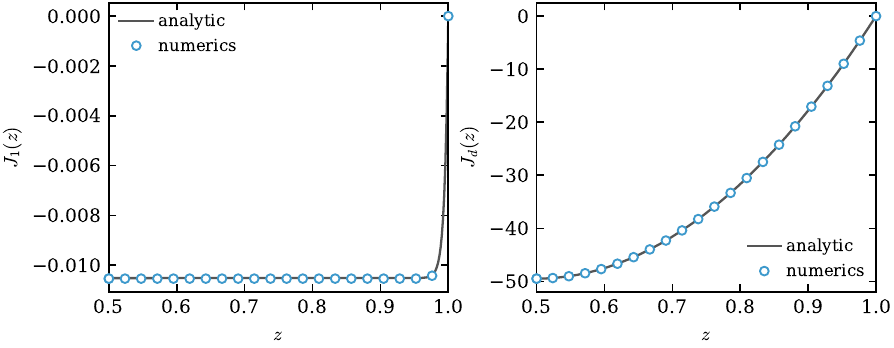}  
     \label{fig:4a}
    \end{subfigure}
    \begin{subfigure}{0.78\textwidth}
    \centering
    \includegraphics[width=\linewidth]{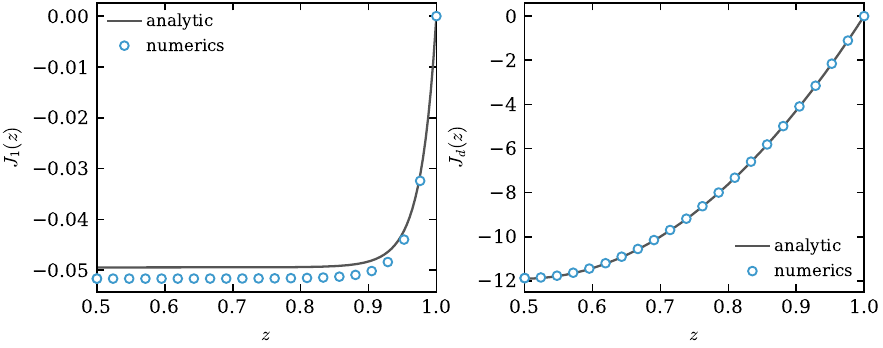}
    \label{fig:4b}
    \end{subfigure}
    \caption{(Top) The SSB saddle at $\beta=20$, $d=2$. The open circles are numerical data and the solid curve is the analytic approximation. The maximal relative deviation over the plotted range is $0.4\%$ for $J_{1}$ and $0.002\%$ for $J_{d}$, while the coefficients $B_{1}$ and $A$ of \eqref{3.41} in the $d\rightarrow2$ limit are reproduced with error $0.19\%$ and $0.002\%$. The accuracy improves with larger $\beta$. (Bottom)  The SSB saddle at $\beta=10$, $d=2$. The errors of $J_1$ and $J_d$ are $4.4\%$ and $0.21\%$ respectively. }
    \label{fig:d2full}
\end{figure}

When $\b$ is much greater than $\beta_c$, the analysis in the last subsection directly applies. Taking the ansatz (\ref{3.25}) and  (\ref{3.26}) with coefficients being (\ref{3.41}) in the $d\rightarrow 2$ limit, we have
\begin{equation}
\begin{aligned}
    B_{1}&=-\frac{1}{2}W_{0}\left[-\frac{8}{\beta^{2}}\l(1+\frac{12}{\beta^{2}}\r)\right],\quad A=\beta^2 \exp\l(\frac{1}{2}W_{0}\left[-\frac{8}{\beta^{2}}\l(1+\frac{12}{\beta^{2}}\r)\right]\r) \\
    B_{d}&=-\frac{2}{\beta^2}W_{0}\left[-\frac{8}{\beta^{2}}\l(1+\frac{12}{\beta^{2}}\r)\right]
\end{aligned}
\end{equation}
and $\delta J_{a}$ given by (\ref{3.38}) evaluated at $d=2$:
\begin{align}
    \delta J_{1}=\delta J_{d}=e^{-\frac{x}{2}}\l[1+\frac{x(x+8)}{2\beta^2}\r]
\end{align}
We compare the numerical solution versus the approximation at $\beta=20$ in Figure~\ref{fig:d2full} and see a nice match with very tiny errors. Interestingly, even though our approximation is derived for $\b\gg d$, we see the formula works not bad for higher temperatures, e.g. $\b=10$ with $\b/d=5\sim O(1)$ in the bottom row of Figure \ref{fig:d2full}. Partially, this is because our approximation has resummed a family of infinite order contributions of $d/\b$ into the Lambert W function.

When $\beta$ is close to $\beta_{*}$, the above approximation does not apply and we need to do expansion in terms of $\e$ in \eqref{3.29}. However, the treatment for the sub-dominant saddle in Appendix \ref{ss:subdom} for $3\leq d\leq 8$ does not completely apply. Indeed, the SSB solution starts to be inhomogeneous along the null direction $\xi$ as \eqref{3.29}, but the amplitude $C$ requires the expansion in $\e$ to the third order, while the second order is enough for $3\leq d\leq 8$. We include the derivation in Appendix \ref{ss:subdom-d2}.

\subsection{Case \texorpdfstring{$d\geq 9$}{}} \label{sec:3.4}

To gain analytic control over this regime, we consider a large-$d$ approximation. The main tool is the flat and parabolic approximation in Section \ref{ss:quasiint}, which still applies when $d$ is large, but the large-$\beta$ treatment of the previous section near the edge can fail here when $d$ and $\b$ are comparable. Supposing $d/\b\sim O(1)$ in \eqref{3.32} and \eqref{3.33}, the LHS being $O(1)$ implies the same order for the RHS. Using \eqref{3.29}, we have
\begin{equation}
   \frac{\b^2}{A^2 B_a}\sim O(1)\implies  B_{a}\sim \frac{\beta^2}{A^{2}}\sim \l(\frac{d}{\beta}\r)^2\sim O(1)
\end{equation}

To deal with this scaling, we will take a double-scaling limit with large $d$ but $d/\b$ fixed. For later convenience, let us define the following two double-scaled $O(1)$ variables
\begin{equation}
    \alpha=\frac{2\beta}{d},\,\,u=\frac{4\beta}{A}
\end{equation}
Define the following $O(1)$ functions
\begin{align}
    Y_{1}=-B_{1}(1-\delta J_{1}),\quad Y_{d}=-\frac{x}{2}-B_d (1-\delta J_d)
\end{align}
The leading order $1/d$ expansion of the equations of motion \eqref{3.32} and \eqref{3.33} near the edge becomes
\begin{equation}\label{3.42}
    \partial_{x}^2 Y_{1}\approx\partial_{x}^2 Y_{d}\approx \f{1}{8} u^2 e^{Y_d}
\end{equation}
Given the first equality, integrating twice and using the boundary condition \eqref{eq:3.22} at $x\ra +\infty$ yields $Y_d=Y_1-\frac{x}{2}-(B_d-B_1)$.
Since at $x=0$, both $Y_{a}=0$, we have a leading order in $1/d$ result
\begin{equation}
    B_{d}=B_{1}\equiv B^{(0)},\,\,Y_d=Y_1-\frac{x}{2}\equiv y
\end{equation}

This result greatly simplifies the differential equations, since the second equality immediately turns into a Liouville equation of $y$:
\begin{equation}
    \partial_{x}^2 y=\f{1}{8} u^2e^y
\end{equation}
whose general solution is
\be 
e^y= \f{4 c_1^2}{u^2\sinh^2\f{c_1 x+c_2}{2}}
\ee
with two constants $c_{1,2}$ to be determined by the boundary conditions, which follows from \eqref{eq:3.22}
\be 
e^{y}|_{x\ra+\infty}\ra e^{-x/2-B^{(0)}},\quad e^{y}|_{x\ra 0}\ra 1
\ee
Solving the boundary conditions is straightforward and leads to
\be 
c_1=\f{1}{2},\quad c_2=2\arcsinh\f 1 u,\quad B^{(0)}=c_2+2\log\f{u}{2} =2\log\f{1+\sqrt{1+u^2}}{2}
\ee
In terms of $u$, $y$ can be expressed as 
\begin{equation}
    y=-2\log \l[u\sinh\l(\frac{x}{4}+\mr{arcsinh}\,\frac{1}{u}\r)\r]
\end{equation}

\begin{figure} 
    \centering
    \includegraphics[width=0.50\textwidth]{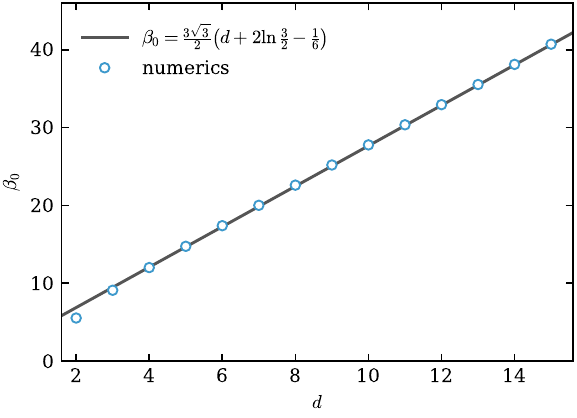}
    \caption{The numerically located $\beta_{0}(d)$ (circles) against the next-to-leading-order prediction (gray) in \eqref{eq:beta0nlo}, for $d=2,3,\dots,15$. The deviation is $+0.5\%$ at $d=9$ and falls below $0.08\%$ for $d\geq20$. Even for the small $d$ regime $3\leq d\leq 8$, the approximation is acceptable: deviation is $-19.53\%$ at $d=2$ and $-3.95\%$ at $d=3$, falling below $1\%$ ever since.}
    \label{fig:r-beta0}
\end{figure}

It follows that the relation \eqref{3.29} becomes an algebraic relation for $\alpha$ and $u$
\begin{equation}\label{3.52}
    \alpha=\frac{\l(\sqrt{1+u^2}+1\r)^2}{u}
\end{equation}
The right-hand side, as a function of $u$, has its minimum $3\sqrt{3}$ at $u=\sqrt{3}$, so there is no positive solution for $\alpha<\alpha_0=3\sqrt{3}$.
In other words, the inhomogeneous saddles exist only for $\beta>\beta_{0}$, with
\begin{align}\label{eq:beta0edge}
    \beta_{0}=\frac{3\sqrt{3}}{2}d\approx 2.598 d
\end{align}
A next-to-leading order in $1/d$ analysis (see Appendix \ref{ss:larged} for details) improves this result to
\begin{align}
    \beta_{0}=\frac{3\sqrt{3}}{2}\l(d+2\log\frac{3}{2}-\frac{1}{6}\r)\approx 2.598 d+1.674
\label{eq:beta0nlo}
\end{align}
Figure \ref{fig:r-beta0} shows the comparison with the numerics. Surprisingly, we find the approximation works very well all the way to $d=2$ even though the derivation is based on a double-scaled large $d$ limit.

\begin{figure} 
    \centering
    \begin{subfigure}{0.48\textwidth}
        \centering
        \includegraphics[width=\linewidth]{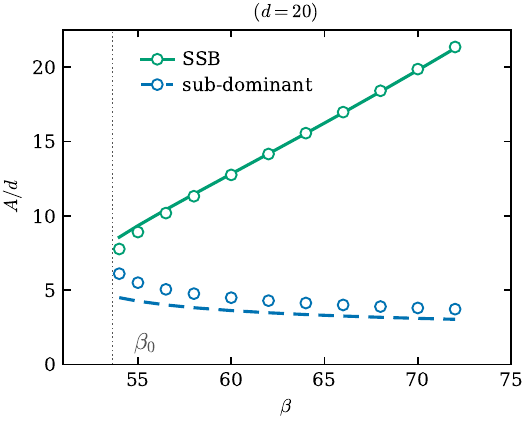}
    \end{subfigure}
    \begin{subfigure}{0.48\textwidth}
        \centering
        \includegraphics[width=\linewidth]{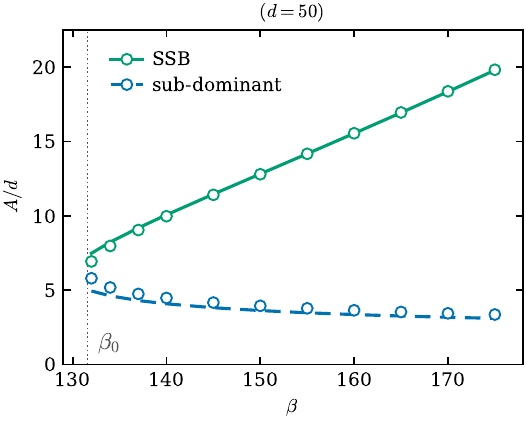}
    \end{subfigure}
    \caption{The prediction for the coefficient $A$ against the numerical $J_{d}^{\prime\prime}(1/2)$ at $d=20$ (left) and $d=50$ (right). The analytic prediction $A=4\beta/u_{k}$ of \eqref{eq:uquad} is shown in green solid line for the SSB root $u_{2}$ and blue dashed line for the sub-dominant root $u_{1}$; the open markers are the numeric result for  $J_{d}^{\prime\prime}(1/2)$. The vertical dotted line marks the branching temperature $\beta_{0}$.}
    \label{fig:r-branch}
\end{figure}

\begin{figure}
    \centering
    \begin{subfigure}{0.48\textwidth}
        \centering
        \includegraphics[width=\linewidth]{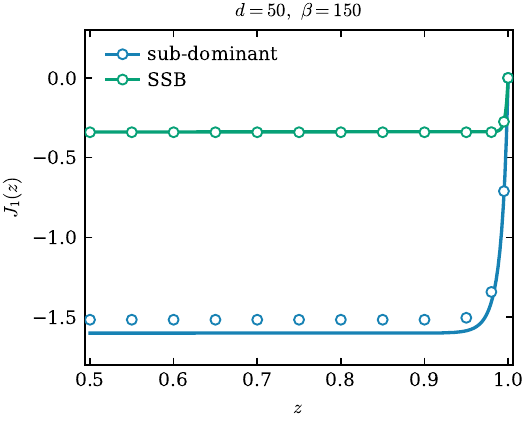}
    \end{subfigure}
    \begin{subfigure}{0.48\textwidth}
        \centering
        \includegraphics[width=\linewidth]{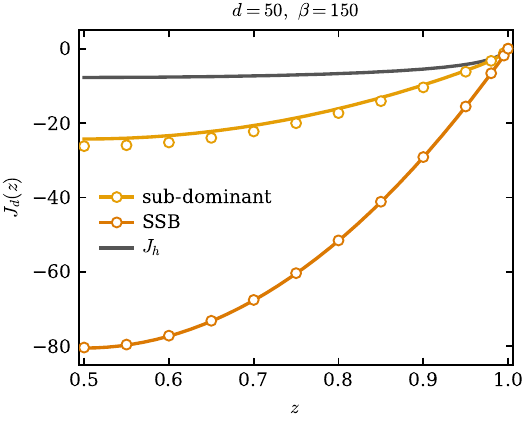}
    \end{subfigure}
    \caption{The SSB and sub-dominant saddles for $J_1$ (left) and $J_d$ (right) at $d=50$, $\beta=150$. Open circles are from the numerical solution of the exact saddle-point equations. Solid lines are analytic results.}
    \label{fig:d=50}
\end{figure}

To solve for $A$ from (\ref{3.52}), we rewrite it into a cubic equation
\begin{align}
    u^3-2\alpha u^2 +\alpha^2 u-4\alpha=0
\end{align}
All three roots of the cubic admit the compact trigonometric form
\begin{equation}
    u_{k}=\frac{4\alpha}{3}\cos^{2}\!\left[\frac{1}{6}\arccos\!\left(\frac{54}{\alpha^{2}}-1\right)-\frac{k\pi}{3}\right],\qquad k=0,1,2.
\label{eq:uquad}
\end{equation}
For the SSB saddle, when $\alpha \gg 1$ i.e. $\beta\gg d$, we should recover $B_{1}\rightarrow 0$, i.e. $u=\frac{4\beta}{A}\sim \frac{4}{\alpha}$, which singles out the $k=2$ root. The three roots are ordered by their large-$\alpha$ behaviors as 
\be 
u_{2}\to 4/\alpha,~~\text{(SSB)},\quad u_{1}\to\alpha-2,~~ \text{(sub-dominant)}
\ee
and the solution $u_{0}\to\alpha+2$ is redundant.\footnote{This solution is for the other branch of \eqref{3.52} with $\alpha=(\sqrt{1+u^{2}}-1)^{2}/u$, and  does not correspond to any physical saddle.} We compare this analytic approximation of $A$ with the numeric result for different $\b>\b_0$ in Figure \ref{fig:r-branch}. For large $d$ the formula \eqref{eq:uquad} works well for both the SSB saddle and the sub-dominant saddle, but for smaller $d$ its error for the sub-dominant saddle becomes visible while its validity still holds for the SSB saddle. We show the comparison of $J_1$ and $J_d$ in Figure \ref{fig:d=50} for both the SSB saddle and the sub-dominant saddle.

\subsection{A thermodynamic phase transition by spontaneous symmetry breaking}\label{ss:onshell}

In the previous sections, we have claimed that the saddle with larger difference between $J_1$ and $J_d$ is the  dominant SSB saddle. In this subsection, we will justify this claim by comparing the one-shell free energy.

\begin{figure}
    \centering
    \includegraphics[width=0.62\textwidth]{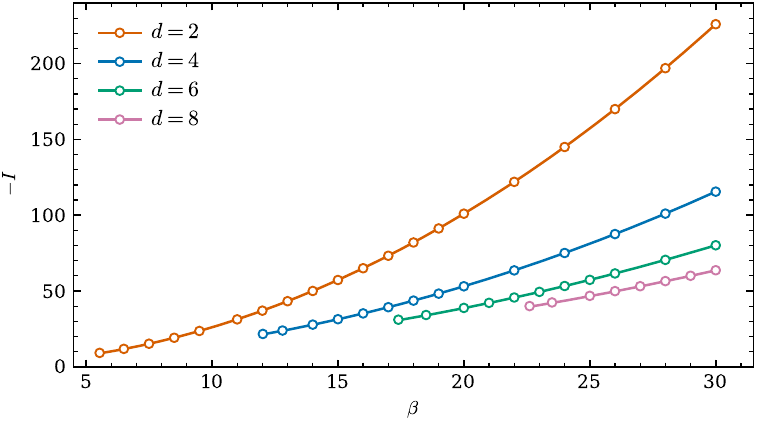}
    \caption{The on-shell action $-I$ of the SSB saddle as a function of $\beta$ for $d=2,4,6,8$: the small-$d$ result \eqref{47} (solid lines) against the numerical solution of the exact saddle-point equations (open circles). Each curve spans from the birth of the branch at $\beta_{0}$.}
    \label{fig:onshell}
\end{figure}

Using the equations of motion \eqref{eq:saddleJ}, the on-shell action $I=-\lambda \log Z$ is obtained by
\begin{align}
   - I=&\frac{\beta^{2}}{d}\int^{1}_{\frac{1}{2}}dz \Bigg[e^{J_{1}}\l(1-\frac{1}{2}J_{1}\r)+(d-1)e^{J_{d}}\l(1-\frac{1}{2}J_{d}\r)\Bigg]
\end{align}
We plug in the solutions for various saddles. 
For the homogeneous saddle, the on-shell action is
\begin{align}\label{45}
    -I_{h}=&\beta^{2}\l(\frac{\sin \pi v}{\pi v}-\frac{1}{2}\cos^{2}\frac{\pi v}{2}\r)\nonq
         \approx& \frac{2\beta}{\sqrt{1-1/d}}-\frac{\pi^2}{2(1-1/d)}+\frac{\pi^2}{(1-1/d)^{\frac{3}{2}}\beta}-\frac{2\pi^2}{(1-1/d)^2 \beta^2}+O\l(\frac{1}{\beta^{3}}\r)
\end{align}
For the SSB saddle at both $d=2$ and $3\leq d\leq 8$ cases, it turns out we need to evaluate everything to $O\l(\frac{1}{\beta^{4}}\r)$ for the on-shell action to be accurate at $O\l(\frac{1}{\beta^{2}}\r)$. 
This is the next order to what we have presented in Section \ref{ss:quasiint}, and the calculation is outlined in Appendix~\ref{app:smalld}. The final result for the action is
\begin{equation}\label{47}
    -I_{\mr{SSB}}^{(\mr{small}\,d)}=\frac{\beta^{2}}{2d}+(d-1)+\frac{d(d-1)(d+4)}{2\beta^{2}}+O\l(\frac{1}{\beta^{4}}\r)
\end{equation}
This applies for both $d=2$ and $3\leq d\leq 8$, collectively referred to as "small $d$" in the superscript (see Figure \ref{fig:onshell} as a comparison with the numeric result). For the sub-dominant saddle there is no closed-form expression, so they will only be evaluated numerically.

\begin{figure}
    \centering
    \begin{subfigure}{0.49\textwidth}
        \centering
        \includegraphics[width=\linewidth]{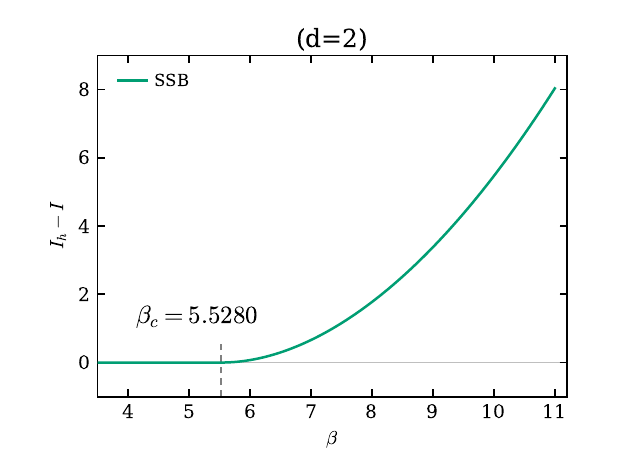}
    \end{subfigure}\hfill\\
    \begin{subfigure}{0.49\textwidth}
        \centering
        \includegraphics[width=\linewidth]{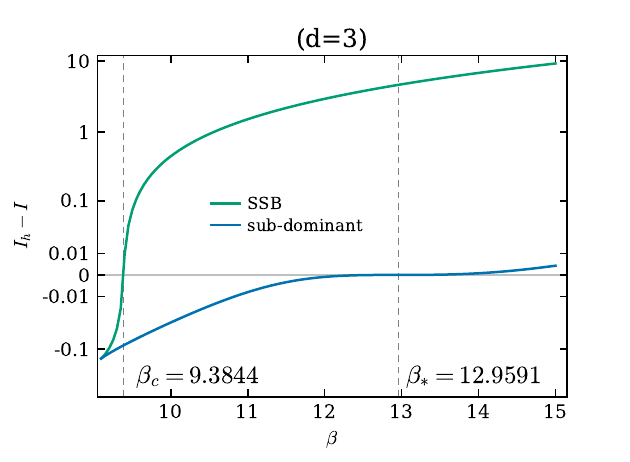}
    \end{subfigure}\hfill
    \centering
    \begin{subfigure}{0.49\textwidth}
        \centering
        \includegraphics[width=\linewidth]{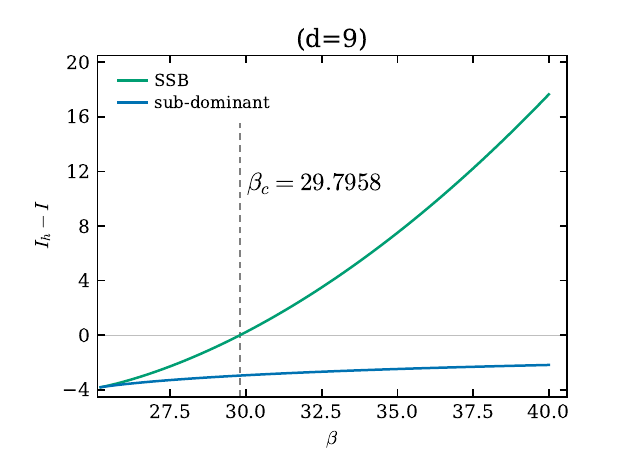}
    \end{subfigure}
    \caption{The difference $I_h-I$ between the on-shell action of the inhomogeneous saddles and that of the homogeneous saddle; the light gray horizontal line marks $I=I_{h}$, the homogeneous saddle level; the green curve is for the SSB saddle and the blue curve is for the sub-dominant saddle. (Top) For $d=2$, only SSB saddle exists at $\b_*=\b_c=5.53$. The derivative of $I_h-I$ at $\b_c$ is zero, which signals a continuous (second order) phase transition. (Bottom-Left) For $d=3$, both inhomogeneous saddles appear at the branch temperature $\beta_{0}=9.0945$. The SSB saddle overtakes the homogeneous action at $\beta_{c}=9.3844$ (left dashed line), while the sub-dominant saddle only reaches $I=I_{h}$ at $\beta_{*}=12.9591$ (right dashed line) and lies above it beyond, though it is never the dominant saddle. The vertical axis is drawn logarithmically for a better resolution. (Bottom-Right) For $d=9$, the SSB saddle crosses the homogeneous saddle at $\beta_{c}=29.7958$, while the sub-dominant saddle stays below it throughout. The crossovers of the SSB saddle of the two plots in the second row have linear slope, which indicates a first-order phase transition. }
    \label{fig14}
\end{figure}

By comparing values of the on-shell action, we can determine the phase structure for different $\beta$ and $d$. It turns out that the on-shell action for sub-dominant saddle is always, as the name suggests, sub-dominant, as shown in the second row of Figure \ref{fig14}. The homogeneous saddle dominates at high temperature and the SSB saddle dominates at low temperatures. The phase transition is of first order when $3\leq d \leq 8$ because SSB on-shell action crosses that of the homogeneous saddle at $\beta_{*}$ with a nonzero slope. In contrast, the derivative of $I_h-I_{SSB}$ is trivial at $\b_*=\b_c$ for $d=2$, and $I_h-I_{SSB}>0$ for $\b>\b_c$, which implies a second-order phase transition.

\begin{figure} 
    \centering
    \includegraphics[width=0.65\textwidth]{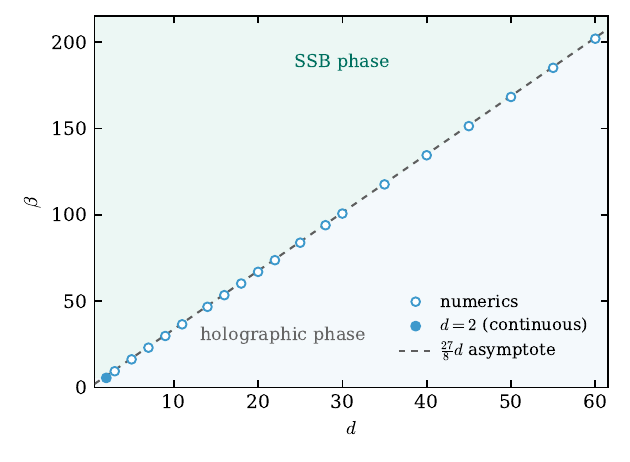}
    \caption{The phase transition temperature $\beta_{c}$ as a function of $d$. Open circles come from numerical integration of the exact saddle-point equations; the filled circle at $d=2$ marks the continuous transition at $\beta_{c}=5.5280$. The dashed line is the large-$d$ asymptote $\beta_{c}=\frac{27}{8}d$. The maximal deviation is $7.3\%$ at $d=3$, falling to $0.28\%$ at $d=60$.}
    \label{fig:phasediagram}
\end{figure}

Matching the two expressions (\ref{45}) and (\ref{47}), we can predict the phase transition temperature from homogeneous saddle to the SSB saddle as a function of $d$. 
The result for general $3\leq d\leq 8$ is shown in Figure \ref{fig:phasediagram}. The large $d$ evaluation reveals more information of the linear in $d$ behavior of $\beta_{c}$. At leading order in $1/d$:
\begin{align}
   - I_{\mr{SSB}}^{(\mr{large}\,d)}=& \frac{A}{4}+\frac{AB_{d}}{8}+\int^{\infty}_{0}dx\bigg[\frac{1}{4}AB_{d}^{2}(1-\delta J_{d})\partial_{x}^{2}\delta J_{d}+\frac{AB_{d}}{2}\l(1+\frac{x}{4}\r)\partial_{x}^{2}\delta J_{d}\Bigg]+O\l(\frac{1}{d}\r)
\end{align}
The integral can be explicitly evaluated. The result is
\begin{align}
    -I_{\mr{SSB}}^{(\mr{large}\,d)}
                        =&\frac{A}{4}+\frac{AB_{d}}{8}+\frac{4\beta^2}{Au^2}\l[\frac{2u^2}{\sqrt{\alpha u}}-\log \l(1+\frac{u^2}{\sqrt{2\alpha u}}\r)\r]\nonq
                        =&\frac{\beta}{u}(2\sqrt{1+u^2}-1)
\end{align}
where in the second line we used \eqref{3.52} to simplify the expression. Equating the result with $-I_{h}= 2\beta+O\l(\frac{1}{d}\r)$ leads to
\begin{equation}
    2\sqrt{1+u^2}-1=2u\implies u=\frac{3}{4}
\end{equation}
Therefore, the asymptotic transition temperature in large $d$ is given by
\begin{equation}
    \beta_{c}=\frac{d}{2}\frac{(\sqrt{1+u^2}+1)^2}{u}=\frac{27}{8}d
\end{equation}
which has a nice match with the numeric result as shown in Figure \ref{fig:phasediagram}.

From the low temperature expansion of the on-shell actions \eqref{45} and \eqref{47}, we see that the SSB saddle has a very different behavior from the homogeneous saddle. As we show in \cite{Gao:2024lve}, the homogeneous saddle is identical to the low temperature limit of DSSYK model with the same free energy and two-point functions. In particular, the first term in  \eqref{45} shows a ground state energy $E_0=-2/\sqrt{1-1/d}$, and the third term shows a linear relation with temperature $T$, exhibiting a feature of near-extremal black hole \cite{Maldacena:2016upp}. In Section \ref{sec:Lyap}, we will further show that the Lyapunov exponent of the homogeneous saddle matches with the DSSYK model in the large $p$ limit. All these evidences support that the homogeneous saddle should be holographic. 

On the other hand, the SSB saddles does not have a linear in $\b$ term but a leading quadratic term, which after an inverse Laplace transformation leads to a Gaussian distribution of the spectrum
\be 
\rho(E)\sim e^{-d E^2/2}
\ee
which is unbounded from below. This is the same as the spectral density of the $p$-spin glass \cite{Gross:1984da}. Furthermore, it does not have a linear in $T$ term but a quadratic term. This implies that the SSB phase is non-holographic  in the conventional sense because its specific heat capacity scales as
\be 
C=\f{1}{dT^2}+3d(d-1)(d+4)T^2
\ee
for small $T$. Therefore, this is a phase transition between a holographic phase and a non-conventional-holographic phase via a spontaneous symmetry breaking. 

In Section \ref{sec:dd}, we will zoom into the SSB phase and present a microscopic description. Here we will give an effective description based on the on-shell solutions of $J_1$ and $J_d$. It is clear that as we lower the temperature, $J_1$ is vanishing and becomes more and more flat, and $J_d$ tends to a simple parabola form as \eqref{eq:3.12}. This quasi-integrable \cite{Berkooz:2024ofm} two-point function is actually the same as the commuting SYK model \cite{Gao:2023gta}. More precisely, we have
\be 
\avg{\f{1}{N}\sum_{s=1}^N \chi^{1,s}(\tau)\chi^{1,s}(0)}_{SSB}\app 1,\quad \avg{\f{1}{N}\sum_{s=1}^N \chi^{d,s}(\tau)\chi^{d,s}(0)}_{SSB}\app e^{-\tau(\b-\tau)/pd} \label{eq:3.58}
\ee
The first equation indicates that the evolution of $\chi^{1,s}$ is almost trivial, and the second equation indicates that the evolution of all other $a=2,\cdots,d$ are the same as the two-point function of a Majorana fermion in the commuting SYK model
\be 
\avg{\f{1}{2N}\sum_{i=1}^{2N} \psi^i(\tau)\psi^i(0)}_{\text{commuting SYK}}\app e^{-\#\tau(\b-\tau)}
\ee
Since the commutation relation between $\psi^i$ and $\chi^{1,s}$ is similar to that between $\chi^{d,s}$ and $\chi^{1,s}$, we may naturally expect that the effective Hamiltonian $H_\eff$ for the SSB phase in low $T$ limit takes the commuting SYK form\footnote{Here we just stress that $H_\eff^0$ has the same form as $H_1$, which does not mean it has exact the same random coupling $J^1_{s_1,\cdots,s_p}$ in $H_1$r. We expect the coupling $J^\eff_{s_1,\cdots,s_p}$ in $H_\eff^0$ is still Gaussian random with the same variation \eqref{2.2}.  }
\be 
H^0_\eff= \kappa_0 H_1 \label{eq:3.60}
\ee
Taking $H^0_\eff$ proportional to $H_1$ automatically guarantees the first equation of \eqref{eq:3.58}. For the second equation, following the derivation in Appendix \ref{app:C}
\be \label{eq:3.62a}
\avg{\f{1}{N}\sum_{s=1}^N \chi^{d,s}(\tau)\chi^{d,s}(0)}_{\eff}\app e^{- \kappa_0^2 \tau(\b-\tau)/p}
\ee
Matching with the second equation of \eqref{eq:3.58} determines 
\be 
\kappa_0=\frac{1}{\sqrt{d}} \label{eq:3.62}
\ee
which is the same as the coefficient in the full Hamiltonian \eqref{eq:2.1}.

For finite temperatures $T<1/\b_c$, there are corrections to \eqref{eq:3.58} and the SSB phase can be regarded as a deformation away from the effective commuting SYK model with
\be 
H_\eff=\kappa_T H_1+ \nu_T (H_2+\cdots+H_d)+\d H,\quad \kappa_T=\kappa_0+O(T),\quad \nu_T,\d H=O(T)
\ee
where $\d H$ may have more nontrivial forms. In principle, one can work out the effective Hamiltonian order by order by matching various correlation functions. In summary, the SSB phase is similar to a deformed commuting SYK model and the deformation diminishes as we go to the low temperature limit. 

\subsection{From the SSB phase towards \texorpdfstring{$p$}{}-spin glass}\label{ss:3.6}
The phase transition from the holographic phase to the SSB phase cannot be the end of the story. Starting from the small $d$ cases, the on-shell action \eqref{47} with a leading $\beta^2$ term, identical to the $p$-spin glass model \cite{Gross:1984da}, for which the annealed entropy is known to break down at low temperatures. 

To see this, we restore the $2^{N}$ normalization from $Z_\psi[0]$ in \eqref{eq:2.14}, the free energy is given by:
\begin{align}
    F^{(\mr{small}\, d)}=-\frac{1}{\beta}\log Z=-\frac{N\log 2}{\beta}-\frac{N}{4p^2} \frac{\beta}{2d}
\end{align}
where only the leading term in $\beta$ is kept.
Entropy is extracted from $F$ by $S=\beta^2 \frac{\partial F}{\partial \beta}$. We have
\begin{align}
    S^{(\mr{small}\, d)}=N\log 2-\frac{N}{4p^2}\frac{\beta^2}{2d}
\end{align}
Remarkably, the entropy becomes negative when
\be 
\beta>\b_{sg}=2p\sqrt{2d\log 2} \label{eq:3.67}
\ee
and the annealed result cannot be trusted. The $\b_{sg}$ is exactly the spin glass phase transition temperature in \cite{Gross:1984da} if we take the notation of the effective spin glass Hamiltonian \eqref{eq:3.60}.\footnote{The original result in \cite{Gross:1984da} is 
\begin{equation}
    \beta_{GM}=2\sqrt{\log 2}/J_{GM}
\end{equation}
where $J_{GM}$ is defined through the variance of random couplings, $\sigma_{GM}^2=\frac{p!}{2N^{p-1}}J_{GM}^2$. For our model here, after taking account of the $\kappa_0=1/\sqrt{d}$ normalization, the variance is $\sigma^2=\frac{p!}{N^{p-1}}\frac{1}{4p^2 d}$ (see \eqref{2.2}). Matching these two quantities leads to the identification
\begin{equation}\label{eq:3.68}
    J^{2}_{GM}\leftrightarrow \frac{1}{2p^2 d}
\end{equation}
With this match, we can see that $\beta_{GM}\leftrightarrow \beta_{sg}$.}

The large $d$ case is similar: the free energy is
\begin{equation}\label{6.1}
    F^{(\mr{large}\, d)}=-\frac{1}{\beta}\log Z=-\frac{N\log 2}{\beta}-\frac{N}{4p^2}\frac{2\sqrt{1+u^2}-1}{u}
\end{equation}
Since $u$ depends on $\beta$ through $\frac{2\beta}{d}=\frac{(\sqrt{1+u^2}+1)^2}{u}$, we have the chain rule
\begin{equation}
    \frac{\partial F(u)}{\partial \beta}=\frac{2}{d}\frac{\partial_{u}F(u)}{\partial_{u}\l[\frac{(\sqrt{1+u^2}+1)^2}{u}\r]}
\end{equation}
In terms of $u$, the entropy is given by
\begin{equation}
    S^{(\mr{large}\, d)}=N\log 2-\frac{N d}{8p^2 }\frac{(1+\sqrt{1+u^2})^2}{u^2} 
\end{equation}
which becomes negative when 
\begin{equation}
    u=\sqrt{\l(\frac{8p^2 \log 2/d+1}{8p^2 \log 2/d-1}\r)^2-1}
\end{equation}
In the double scaled limit $p^2\gg d$ and $u\approx\frac{1}{\sqrt{2p^2 \log 2/d}}$, which corresponds to the same temperature for the small $d$
\begin{equation}
    \beta\approx\frac{d}{2}\cdot\frac{4}{u}=2p\sqrt{2d\log 2} =\b_{sg}
\end{equation}

As we have argued by the end of Section \ref{ss:onshell}, the effective Hamiltonian in the low temperature limit is a commuting SYK model \eqref{eq:3.60}, which has the same form as the $p$-spin glass SK model \cite{Gross:1984da}. We will further argue in Section \ref{sec:4.1} that the SSB saddle is 1-loop stable for $\b\ra+\infty$. Hence, an obvious puzzle is: how does this phase connect to the spin glass phase? 

Indeed, the secret hides behind a scaling set by $p$. In our notation \eqref{eq:2.1} and \eqref{2.2}, the inverse temperature $\b$ is $O(p^0)$, but the spin glass phase transition inverse temperature $\b_{sg}$, where the annealed free energy fails, is $O(p)$ given by \eqref{eq:3.67}. In the double scaled limit, $p\ra+\infty$ before the temperature, and thus the $\b\ra+\infty$ limit discussed in previous sections is indeed much higher than the spin glass transition temperature $\b_{sg}$. In the language of spin glass, the $\b\ra +\infty$ SSB phase is the paramagnetic phase \cite{Gross:1984da}. 

To justify the existence of the spin glass phase in low temperatures, let us briefly forecast some numeric results in Section \ref{sec:dd} and \ref{sec:RSB-numeric}. In Section \ref{sec:dd}, we numerically show for $d=3$ that the low energy eigenstates are populated along three directions, corresponding to the three SSB saddles. For the energy eigenstates around saddle $a$ (namely $J^a\neq J^{a'}$ for $a'\neq a$ and all $J^{a'}$ are identical), it is quite close to a spin eigenstate of $\chi^{a,s}$ superposed with its $\Z_2$ image by flipping all $\chi^{a,s}$ spins. This means that the states around the SSB saddle can be effectively regarded as classical spin states,\footnote{Any state in the Hilbert space can be spanned by the spin states of $\chi^{a,s}$ for each $a$ and all $s$. The question of being classical spin means only two spanning coefficients for the $\Z_2$-related spin basis are much larger than other coefficients, i.e. a configuration where each site has a definite spin direction modulo the possibility of being its all-spin-flipped sibling with equal probability, as all-spin-flip is a symmetry of the Hamiltonian.} just like those in the $p$-spin SK model.\footnote{The $p$-spin SYK model also has a global symmetry of flipping all spins.} Then in Section \ref{sec:RSB-numeric}, we numerically compute the two-site version of Parisi order parameters \cite{Parisi:1983dx} $\bar{Q}^2_a$ ($a=1,2,3$) for $p=2$, $d=3$, and $N=14,16$ and show that they become nonzero as the temperature decreases. In particular, for states around each saddle $a$, only $\bar Q^2_a$ has significant deviation from zero comparing to other $\bar Q^2_{a'}$ with $a'\neq a$. This means that the spin glass phase transition occurs at each of the $d$ SSB saddles, and they are exactly the spin glass of the spin color preferred by the corresponding SSB saddle. With this numerical evidence, we give an analytic derivation in Appendix \ref{app:G}, for the replica version $G$-$\Sigma$ action and show that, with suitable ansatz from the SSB saddle for a color $a$, it exactly reduces back to the replica partition function of $p$-spin SYK model \cite{gardner1985spin,Gross:1984da} for the color $a$ with a Hamiltonian \eqref{eq:3.60} with \eqref{eq:3.62}. In other words, the effective Hamiltonian \eqref{eq:3.60} with \eqref{eq:3.62} holds all the way to $\b\sim O(p)$ and each SSB saddle effectively becomes a $p$-spin SK model, which has a spin glass phase transition at $\b_{sg}$ in \eqref{eq:3.67}.

Therefore, the complete phase diagram is clear: as we cool down the $d$-commuting SYK model, it undergoes a first or second-order phase transition at $\b=\b_c$ to the SSB phase, and then reduces to an effective commuting SYK model when $p\gg \b\gg \b_c$, then finally undergoes a spin glass phase transition with replica symmetry breaking at $\b=\b_{sg}\sim O(p)$, as illustrated in Figure \ref{fig:full-phase-diagram}.

\section{Quantum chaos in the SSB phase} \label{sec:Lyap}

As explained before, the SSB phase is non-holographic in the conventional sense by checking the thermodynamics and two-point functions. Since its low temperature behavior is quasi-integrable and similar to the commuting SYK model, which has no quantum chaotic behavior \cite{Gao:2023gta}, it is natural to expect the SSB phase may have similar features. Surprisingly, we will show in this section that the quantum chaotic behavior of the SSB phase is actually nontrivial with a nonzero Lyapunov exponent by checking the out-of-time-ordered correlator (OTOC) \cite{Shenker:2013yza,Roberts:2014isa}. This exhibits a concrete example that fast-scrambling quantum chaos is a much broader phenomenon.~\footnote{Another interesting example of the persistence of quantum
chaos is provided by the gauged complex SYK model, where maximal chaos survives even at nonzero charge density despite its breaking of the low-energy conformal
symmetry~\cite{Zhang:2025kty}.} In addition, we find the Lyapunov exponent decreases as the temperature is lowered, which is consistent with the chaotic bahavior observed from spectral form factors in~\cite{Gao:2024lve}.

\subsection{Quadratic expansion around the SSB saddle} \label{sec:4.1}

Beyond the classical limit, we need to study the quadratic perturbation around the SSB saddle. Given the saddle solution $J_{1}\neq J_{2}=...=J_{d}$, the fluctuation of the action around such configurations is given by:
\begin{align}
    \delta^{2}I=\int^{\beta}_{0}\frac{d\t_{1}d\t_{2}}{2}\Bigg[\frac{1}{4}\J_{a}(\t_{1},\t_{2})K_{ab}^{-1}\partial_{\t_{1}}\partial_{\t_{2}}\J_{b}(\t_{1},\t_{2}) +\frac{1}{2d}\sum_{a}e^{J_{a}(\t_{12})}\J_{a}(\t_{1},\t_{2})^2\Bigg] \label{eq:4.1}
\end{align}
where $\J_a(\tau_1,\tau_2)=\J_a(\tau_2,\tau_1)$ is the fluctuation around $J_a(\tau_1,\tau_2)$. This quadratic form is hard to diagonalize since $K_{ab}^{-1}\partial_{\t_{1}}\partial_{\t_{2}}$ and $\mr{diag}(e^{J_{1}},e^{J_{d}},...,e^{J_{d}})$ do not commute. 

Let us prioritize diagonalizing $K_{ab}=1-\delta_{ab}$. It has two eigenvalues: $-1$ with multiplicity $d-1$, and $d-1$ with multiplicity one. Suppose the eigenvectors of $K$ are given by $\xi_{\mu},\,\,\mu=1,...,d$, with
\begin{equation}
    K\cdot\xi_{1}=(d-1)\xi_{1},\quad K\cdot\xi_{i}=-\xi_{i},i=2,...,d
\end{equation}
These vectors are orthonormal and complete but the choice of $\xi_i$ for $i=2,\cdots,d$ is not unique. Denote $V=[\xi_1,\cdots,\xi_d]$ as the orthonormal matrix and define  $\tilde{\J}=V^{T}\cdot \J$. The kinetic term can be written as
\begin{align}\label{4.5}
    &\frac{1}{4}\J^{T}\cdot K^{-1}\cdot \partial_{\t_{1}}\partial_{\t_{2}}\J=\frac{1}{4(d-1)}\tilde{\J}_{1}\partial_{\t_{1}}\partial_{\t_{2}}\tilde{\J}_{1}-\frac{1}{4}\sum_{i=2}^{d} \tilde{\J}_{i}\partial_{\t_{1}}\partial_{\t_{2}}\tilde{\J}_{i}
\end{align}
As for the potential term, we have 
\begin{align}
   \frac{1}{2d}\sum_{a}\J_{a}e^{J_{a}}\J_{a}=\frac{1}{2d}\tilde{\J}^{T}\cdot \Big(e^{J_{d}}\mathbb{I}+(e^{J_{1}}-e^{J_{d}})[V^{T}\cdot \mr{diag}(1,0,\cdots,0)\cdot V]\Big) \cdot\tilde{\J}
\end{align}
We can pick a good basis such that $V^{T}\cdot \mr{diag}(1,0,\cdots,0)\cdot V$ is as simple as possible. This requires $V$ to have trivial entries in the first row as many as possible. A nice choice is as follows
\be 
\xi_{1}=\frac{1}{\sqrt{d}}\sum_{i=1}^{d}\hat{e}_{i},\quad \xi_{i}=\sqrt{\frac{i}{i-1}}\l(\hat{e}_{d-i+1}-\frac{1}{i}\sum_{j=d-i+1}^{d}\hat{e}_{j}\r),\quad i=2,\cdots,d
\ee
where $\hat e_i$ is the unit vector along $i$-th direction. It follows that the potential term becomes
\begin{align}\label{4.10}
    &\frac{1}{2d}\tilde{\J}^{T}\cdot \Big(e^{J_{d}}\mathbb{I}+(e^{J_{1}}-e^{J_{d}})[(V^{T}\cdot \hat{e}_{1})(\hat{e}_{1}^{T} \cdot V)]\Big) \cdot\tilde{\J}\nonq
    =&\frac{d-1}{2d^{2}}\left[(\f{e^{J_{1}}}{d-1}+e^{J_{d}})\tilde{\J}_{1}^{2}+\f{2(e^{J_{1}}-e^{J_{d}})}{\sqrt{d-1}}\tilde{\J}_{1}\tilde{\J}_{d}+(e^{J_{1}}+\f{e^{J_{d}}}{d-1})\tilde{\J}_{d}^{2}\right]+\frac{e^{J_{d}}}{2d}\sum_{i=2}^{d-1}\tilde{\J}_{i}^{2}
\end{align}
The quadratic action is given by the sum of the kinetic term (\ref{4.5}) and the potential term (\ref{4.10}). We can see that $\tilde{\J}_{2},...,\tilde{\J}_{d-1}$ are decoupled, while $\tilde{\J}_{1}$ and $\tilde{\J}_{d}$ are coupled.

\subsection{The 1-loop determinant for the SSB phase} \label{sec:4.2}
The one-loop determinant is given by the product of all eigenvalues.
For the decoupled modes $\tilde{\J}_{i},~ i=2,...,d-1$, the corresponding eigenvalue equation is given by a single ODE:
\begin{equation}
    \l(-\frac{1}{4}\partial_{\t_{1}}\partial_{\t_{2}}+\frac{1}{2d}e^{J_{d}}\r)\tilde{\J}_{i}=\frac{\eta}{\beta^{2}} \tilde{\J}_{i}
\end{equation}
The $\beta^{2}$ factor on the right-handed side is a convenient convention. In contrast, eigenvalue problem of $\tilde{\J}_{1}$ and $\tilde{\J}_{d}$ are coupled:
\begin{equation}
\begin{aligned}
    \frac{1}{4(d-1)}\partial_{\t_{1}}\partial_{\t_{2}}\tilde{\J}_{1}+\frac{1}{2d^{2}}\l([e^{J_{1}}+(d-1)e^{J_{d}}]\tilde{\J}_{1}+\sqrt{d-1}(e^{J_{1}}-e^{J_{d}})\tilde{\J}_{d}\r)=\frac{\tl{\eta}}{\beta^{2}} \tilde{\J}_{1}\\
    -\frac{1}{4}\partial_{\t_{1}}\partial_{\t_{2}}\tilde{\J}_{d}+\frac{1}{2d^{2}}\l(\sqrt{d-1}(e^{J_{1}}-e^{J_{d}})\tilde{\J}_{1}+[(d-1)e^{J_{1}}+e^{J_{d}}]\tilde{\J}_{d}\r)=\frac{\tl{\eta}}{\beta^{2}} \tilde{\J}_{d}
\end{aligned}
\end{equation}
which seems hard to solve in general. The boundary conditions of $\tilde{\J}_a(\tau_1,\tau_2)$ follow from the UV condition and KMS condition
\be
\tilde \J_a(\tau,\tau)=0,\quad \tilde \J_a(\tau,0)=\tilde \J_a(\b,\tau) \label{eq:4.9}
\ee

Luckily for the SSB saddle, things can be simplified. Recall the SSB solution \eqref{3.25} and \eqref{3.26} where $\delta J_1(z)$ and $\d J_d(z)$ only lives in the boundary region $z\sim 1$ of thickness $\sim 1/A\sim O(d/\b^2)\ll 1$ by \eqref{eq:3.19}, their contributions to the eigenvalue is $1/A$ suppressed. Furthermore, $e^{J_d}\app e^{-\frac{1}{2}Az(1-z)}$ is exponentially suppressed when $z$ is not near the edge. Hence, as a leading order approximation we can simply write
\begin{equation}
    e^{J_{1}}=e^{-B_{1}}=Ad/(2\b^2),\,\,e^{J_{d}}=0
\end{equation}
These are constants and commute with the differential operator $\partial_{\t_{1}}\partial_{\t_{2}}$, and the eigenproblem can be solved. Then we add back $e^{J_{d}}$ as a perturbation and compute its correction to eigenvalues.

\paragraph{$\tilde\J_i$ modes} 
First look at the $\tilde{\J}_{i}$ modes. With coordinates $\t\equiv \frac{\t_{1}+\t_{2}}{2}$ and $z\equiv \frac{\t_{12}}{\beta}$, the leading order eigenvalue problem with $e^{J_d}\ra0$ is 
\begin{equation}
    -\frac{1}{4}\l(\frac{1}{4}\partial_{\t}^{2}-\frac{1}{\beta^{2}}\partial_{z}^{2}\r)f(\tau,z)=\frac{\eta}{\beta^{2}} f(\tau,z)
\end{equation}
The eigenvalues and corresponding eigenfunctions are
\begin{equation}
    \eta_{k,m}=\frac{\pi^{2}}{4}(k^{2}-m^{2}),\,\,f_{k,m}(\t,z)=\frac{\sqrt{2}}{\beta}e^{2\pi \mr{i}k\t/\beta}\sin\l({m\pi z}\r)
\end{equation}
The boundary conditions \eqref{eq:4.9} are rewritten as
\be 
f(\tau,0)=0,\quad f(\tau,z)=f(\tau+\b/2,1-z)
\ee
which restricts $m\in \mathbb{Z}_{\mp}^{>0}$ and $k\in \mathbb{Z}_{\pm}$ for even/odd modes under $z\rightarrow 1-z$, where $\mathbb{Z}_{\pm}$ means even/odd integers.

Adding back the $e^{J_{d}}$ term, the perturbation in eigenvalue is:
\begin{equation}
    \frac{\delta \eta}{\beta^{2}}=\int d\t_{1}d\t_{2} \frac{1}{2d}e^{-\frac{A}{2}\frac{\t_{12}}{\beta}\l(1-\frac{\t_{12}}{\beta}\r)}|f_{k,m}|^{2}=\frac{1}{d}\int^{1}_{0}dz e^{-\frac{A}{2}z(1-z)}\sin^{2}(m\pi z)
\end{equation}
This integral can be evaluated exactly in terms of Dawson function with complex variables:
\begin{align}
    \delta \eta_{m}&=\frac{\beta^{2}}{d\sqrt{\frac{A}{2}}}\left[F\l(\sqrt{\frac{A}{8}}\r)-\frac{1}{2}F\l(\sqrt{\frac{A}{8}}+\frac{\mr{i}m\pi}{\sqrt{\frac{A}{2}}}\r)-\frac{1}{2}F\l(\sqrt{\frac{A}{8}}-\frac{\mr{i}m\pi}{\sqrt{\frac{A}{2}}}\r)\right]\nonq
    &\approx\frac{2\beta^{2}}{dA}\frac{\pi^{2}m^{2}}{\pi^{2}m^{2}+\frac{A^2}{16}}
\end{align}
The "$\approx$" used $F(z)\sim \frac{1}{2z}$ when $|z|$ is large, i.e. large $A$ limit. With the perturbation $\delta\eta_{m}$, the product of eigenvalues are
\begin{equation}
    \prod_{k,m}\frac{\eta_{k,m}+\delta \eta_{m}}{\eta_{k,m}}= \exp\left[\sum_{k,m}\l(\frac{\delta \eta_{m}}{\eta_{k,m}}-\frac{1}{2}\frac{\delta \eta_{m}^{2}}{\eta_{k,m}^{2}}\r)+O(\delta \eta^3)\right] \label{eq:4.16}
\end{equation}
where we regularize it by the unperturbed eigenvalues due to the overall denominator $\det^{1/2}[K(\del_{\tau_1}\del_{\tau_2})^{-1}]$ in \eqref{2.33}. The full 1-loop determinant is \eqref{eq:4.16} with power $-(d-2)/2$ due to the $d-2$ bosonic Gaussian fluctuations $\tilde \J_i$. The sums can be evaluated exactly as in  ~(\ref{B.6}) and (\ref{B.7})
\begin{equation}
     \prod_{k,m}\frac{\eta_{k,m}+\delta \eta_{m}}{\eta_{k,m}}\approx\exp\l[-\frac{1}{A}\l(\frac{2\beta^{2}}{dA}\r)^{2}\r]
\end{equation}
They provide regular subleading contributions $O(\lambda^0)$ to the SSB on-shell action, and are not very interesting.

\paragraph{$\tilde \J_1$ and $\tilde \J_d$ modes} Next we turn to the coupled $\tilde{\J}_{1}$ and $\tilde{\J}_{d}$ modes, for which we should look at the eigenvalue problem of
\begin{align}
    \begin{bmatrix}
        \frac{\beta^{2}}{4(d-1)}\partial_{\t_{1}}\partial_{\t_{2}}+\frac{A}{4d}&\frac{A\sqrt{d-1}}{4d}\\
        \frac{A\sqrt{d-1}}{4d}&-\frac{\beta^{2}}{4}\partial_{\t_{1}}\partial_{\t_{2}}+\frac{(d-1)A}{4d}
    \end{bmatrix}+\frac{\beta^{2}}{2d^{2}}e^{J_{d}}\begin{bmatrix}
        d-1&-\sqrt{d-1}\\
        -\sqrt{d-1}&1
    \end{bmatrix}\equiv M_{0}+\frac{\beta^{2}}{2d}e^{J_{d}}\delta M
\end{align}
Note that the unperturbed matrix $M_{0}$ contains the same differential operator $\del_{\tau_1}\del_{\tau_2}$ as in $\tilde{\J}_{i}$ case. 
The eigenvectors should be proportional to $f_{k,m}$: $(\tilde{\J}_{1},\tilde{\J}_{d})=(v_{1},v_{d})f_{k,m}$, then:
\begin{equation}
    \begin{bmatrix}
        -\frac{1}{d-1}\eta_{k,m}+\frac{A}{4d}&\frac{A\sqrt{d-1}}{4d}\\
        \frac{A\sqrt{d-1}}{4d}&\eta_{k,m}+\frac{(d-1)A}{4d}
    \end{bmatrix}
    \begin{bmatrix}
        v_{1}\\
        v_{d}
    \end{bmatrix}=\tl{\eta}\begin{bmatrix}
        v_{1}\\
        v_{d}
    \end{bmatrix}
\end{equation}
The eigenvalues are
\begin{equation}
    \tl{\eta}^{\pm}_{k,m}=\frac{[(d-2)\eta_{k,m}+\frac{(d-1)A}{4}]\pm \sqrt{[(d-2)\eta_{k,m}+\frac{(d-1)A}{4}]^{2}+4(d-1)\eta^{2}_{k,m}}}{2(d-1)}
\end{equation}
and the corresponding eigenvectors are
\begin{equation}
    v^{\pm}_{k,m}=\begin{pmatrix}
        \frac{1}{\sqrt{2}}\sqrt{1\mp \frac{d\eta_{k,m}+(d-1)(d-2)\frac{A}{4d}}{\sqrt{[d\eta_{k,m}+(d-1)(d-2)\frac{A}{4d}]^{2}+\frac{(d-1)^{3}A^{2}}{4d^{2}}}}}\\
        \frac{\pm 1}{\sqrt{2}}\sqrt{1\pm \frac{d\eta_{k,m}+(d-1)(d-2)\frac{A}{4d}}{\sqrt{[d\eta_{k,m}+(d-1)(d-2)\frac{A}{4d}]^{2}+\frac{(d-1)^{3}A^{2}}{4d^{2}}}}}
    \end{pmatrix}
\end{equation}

Although the eigenvalues are deformed, we do not get any corrections to the 1-loop determinant from terms proportional to $\frac{A}{4d}$ in $M_0$ at this order because
\begin{equation}
    \tl{\eta}^{+}_{k,m}\tl{\eta}^{-}_{k,m}=-\frac{1}{d-1}{\eta}^{2}_{k,m}
\end{equation}
To get something non-trivial we have to look at the $e^{J_{d}}$ corrections
\begin{align}
     \delta \tl{\eta}^{\pm}_{k,m}=&\frac{\beta^{2}}{2d}\int d\t_{1}d\t_{2}e^{J_{d}}|f_{k,m}|^{2}\l[\l(v_{k,m}^{\pm}\r)^{T}\cdot \delta M\cdot v_{k,m}^{\pm}\r]\nonq
    =&\mp\frac{(d-1)\delta \eta_{m}\tl{\eta}_{k,m}^{\mp}}{\sqrt{[(d-2)\eta_{k,m}+\frac{(d-1)A}{4}]^{2}+4(d-1)\eta^{2}_{k,m}}}
\end{align}
whose the contribution to the product of eigenvalues is
\begin{equation}
    \prod_{k,m}\frac{(\tl{\eta}^{+}_{k,m}+\delta\tl{\eta}^{+}_{k,m})(\tl{\eta}^{-}_{k,m}+\delta\tl{\eta}^{-}_{k,m})}{-\frac{1}{d-1}\eta_{k,m}^{2}}= \prod_{k,m}\l(1+\frac{\delta\tl{\eta}^{+}_{k,m}}{\tl{\eta}^{+}_{k,m}}\r)\l(1+\frac{ \delta\tl{\eta}^{-}_{k,m}}{\tl{\eta}^{-}_{k,m}}\r)
\end{equation}
Since both $\frac{\delta \tl{\eta}^{\pm}_{k,m}}{\tl{\eta}^{\pm}_{k,m}}\ll 1$ (see Appendix~\ref{app:eigquad} for the order estimate), when evaluating the 1-loop determinant we can expand in $\delta \eta_{m}$. The leading order is given by

\begin{align}
    &\prod_{k,m}\frac{(\tl{\eta}^{+}_{k,m}+\delta\tl{\eta}^{+}_{k,m})(\tl{\eta}^{-}_{k,m}+\delta\tl{\eta}^{-}_{k,m})}{-\frac{1}{d-1}\eta_{k,m}^{2}}=\exp\left[\sum_{k,m}\left(-\frac{\delta \eta_{m}[(d-2)\eta_{k,m}+\frac{(d-1)A}{4}]}{\eta_{k,m}^{2}}\right)\right]
\end{align}
The two terms in the sum can be summed exactly as in  \eqref{B.8}, and the result is
\begin{equation}
    \prod_{k,m}\frac{(\tl{\eta}^{+}_{k,m}+\delta\tl{\eta}^{+}_{k,m})(\tl{\eta}^{-}_{k,m}+\delta\tl{\eta}^{-}_{k,m})}{-\frac{1}{d-1}\eta_{k,m}^{2}}=\exp\l[\frac{2\beta^{2}}{dA}\left(-(d-1)+\frac{4(d-1)}{A}\right)\r] \label{eq:4.26}
\end{equation}
The full contribution to the 1-loop determinant is \eqref{eq:4.26} with power $-1/2$. This is still a regular sub-leading correction to the on-shell action. 

In conclusion, the 1-loop determinant around the SSB saddle does not lead to a significant modification to the structure of the partition function. In particular, we show there is no zero eigenvalues in low temperatures by the leading perturbative analysis. Hence, we believe that the SSB saddle is locally stable all the way towards $\b\ra+\infty$. To give a  proof for this, we need a complete analysis of the hessian, which includes higher order corrections of $e^{J_d}$ and will be left for a future work.

\subsection{Lyapunov exponents}
Out-of-time-ordered correlators are also obtained by considering quadratic perturbation around classical solutions \cite{Maldacena:2016hyu, Choi:2019bmd}. Recall that
\begin{equation}
    \frac{1}{N}\sum_{s}\chi^{a,s}(\t)\chi^{a,s}(\t')=1+\frac{J_{a}(\t,\t')}{p}
\end{equation}
Therefore the 4-pt function of spins is given by
\begin{align}
    &\frac{1}{N^{2}}\sum_{s,s'}\langle \chi^{a}_{s}(\tau_{1})\chi^{a}_{s}(\tau_{2})\chi^{b}_{s'}(\tau_{3})\chi^{b}_{s'}(\tau_{4})\rangle=\Bigg\langle \left(1+\frac{J_{a}(\tau_{1},\tau_{2})}{p}\right)\left(1+\frac{J_{b}(\tau_{3},\tau_{4})}{p}\right)\Bigg\rangle\nonq
    =&\left(1+\frac{\langle J_{a}(\t_{1},\t_{2})\rangle}{p}\right)\left(1+\frac{\langle J_{b}(\t_{3},\t_{4})\rangle}{p}\right)+\frac{4}{N}\frac{1}{\lambda} \langle \J_{a}(\t_{1},\t_{2}) \J_{b}(\t_{3},\t_{4})
\end{align}
where we write the field $J_a=\avg{J_a}+\J_a$ and $\avg{J_a}$ is the on-shell solution. We can identify the second term as the connected 4-pt function, up to a factor of $\frac{4}{N}$:
\begin{align}
    \mc{F}^{ab}(\t_{1},\t_{2},\t_{3},\t_{4})\equiv \frac{1}{\lambda} \langle \J_{a}(\t_{1},\t_{2}) \J_{b}(\t_{3},\t_{4})\rangle
\end{align}

Given the quadratic action \eqref{eq:4.1}, we find that the 4-pt function obeys a Green's equation
\begin{align}
    \l(\frac{1}{2}K^{-1}_{ab}\partial_{\t_{1}}\partial_{\t_{2}}+\frac{1}{d}e^{J_{a}}\delta_{ab}\r)\mc{F}^{bc}(\t_{1},\t_{2},\t_{3},\t_{4})=-\delta^{c}_{a}\delta(\tau_{1}-\tau_{3})\delta(\tau_{2}-\tau_{4}) \label{eq:4.30}
\end{align}
where $J_a$ takes its on-shell value and $\avg{\cdots}$ is omitted for simplicity. The full 4-pt function requires solving this equation exactly like \cite{Choi:2019bmd}. However, this is not feasible for the SSB saddle. Nevertheless, to extract the Lyapunov exponent, we just need to solve a Lorentzian version in large $t$, which is equivalent to solving the ground state of a Schrodinger equation \cite{Choi:2020tdj}. 

To be precise, we can consider four spins evenly distributed on the thermal circle \cite{Maldacena:2015waa}
\begin{equation}
    \mr{Tr}[y\chi^{a,s}(t_{1})y\chi^{b,s'}(0)y\chi^{a,s}(t_{2})y\chi^{b,s'}(0)],\,\,y\equiv\rho(\beta)^{\frac{1}{4}}
\end{equation}
which can be obtained by continuing the thermal 4-pt function to real time according to
\begin{equation}
    \t_{1}=\mr{i}t_{1}+\frac{3\beta}{4},\,\,\t_{3}=\frac{\beta}{2},\,\,\t_{2}={\mr{i}t_{2}}+\frac{\beta}{4},\,\,\t_{4}=0
\end{equation}
Since the time configuration is out-of-time-ordered, $\t_{1}\neq \t_{3}$ and $\t_{2}\neq \t_{4}$, we can set the delta functions in \eqref{eq:4.30} to zero, and it becomes a Schrodinger equation.

The above derivations are only schematic. For a specific saddle of interest, it's more convenient to first diagonalize the quadratic action according to the structure of $J_a$, then express the general $\mc{F}^{ab}$ in terms of the eigen modes.

\subsubsection{The homogeneous phase}
For the homogeneous saddle, we have the field expectation value given by the same function 
\be
e^{J_{a}}=e^{J_{h}}=\frac{\cos^{2}\frac{\pi v}{2}}{\cos^{2}\l[\frac{\pi v}{2}\left(1-\frac{2\tau_{12}}{\beta}\right)\r]},\quad \frac{\pi v}{\cos\frac{\pi v}{2}}=\sqrt{1-\frac{1}{d}}\beta \label{eq:4.33}
\ee
In this case we can simultaneously diagonalize the kinetic term and the potential:
\begin{align}
    \delta^{2}I=&\int_{\t_{1}>\t_{2}} d\tau_{1}d\tau_{2}\Bigg[\J_1 \left(\frac{1}{4(d-1)}\partial_{\tau_{1}}\partial_{\tau_{2}}+\frac{1}{2(d-1)}\frac{\left({\pi v}/{\beta}\right)^{2}}{\cos^{2}\Big[\frac{\pi v}{2}\left(1-\frac{2|\tau_{12}|}{\beta}\right) \Big]}\right)\J_1\nonumber\\
               & \qquad\qquad\quad\quad+\sum_{i=2}^{d}\J_{i} \left(-\frac{1}{4}\partial_{\tau_{1}}\partial_{\tau_{2}}+\frac{1}{2(d-1)}\frac{\left({\pi v}/{\beta}\right)^{2}}{\cos^{2}\Big[\frac{\pi v}{2}\left(1-\frac{2|\tau_{12}|}{\beta}\right)\Big] }\right)\J_{i}\Bigg]
\end{align} 

The kernels for $\J_1$ and $\J_{i}$ are similar. They both take the form of the differential operator
\begin{equation}
    \mathcal{D}^{(h)}\equiv -\partial_{\tau_{1}}\partial_{\tau_{2}}-\frac{h(h-1)\left({\pi v}/{\beta}\right)^{2}}{\cos^{2}\Big[\frac{\pi v}{2}\left(1-\frac{2|\tau_{12}|}{\beta}\right) \Big]}
\end{equation}
For $\J_1$, the parameter $h$ is
\begin{equation}
    h(h-1)=2,\, h=2
\end{equation}
For $\J_{i}$, the parameter $h$ is
\begin{equation}
    h(h-1)=-\frac{2}{d-1}, \, h=\frac{1}{2}\left(1\pm\sqrt{\frac{d-9}{d-1}}\right)\equiv h_{d}
\end{equation}
Denote the inverse of $\mathcal{D}^{(h)}$ by $\mathcal{G}^{(h)}(\tau_{1},\tau_{2};\tau_{3},\tau_{4})$, which satisfies
\begin{equation}\label{127}
    \mathcal{D}^{(h)}\mathcal{G}^{(h)}=-\left[\partial_{\tau_{1}}\partial_{\tau_{2}}+\frac{h(h-1)\left({\pi v}/{\beta}\right)^{2}}{\cos^{2}\Big[\frac{\pi v}{2}\left(1-\frac{2|\tau_{12}|}{\beta}\right) \Big]}\right]\mathcal{G}^{(h)}(\tau_{1},\tau_{2};\tau_{3},\tau_{4})=\delta(\tau_{1}-\tau_{3})\delta(\tau_{2}-\tau_{4})
\end{equation}

To obtain the Lyapunov exponent, we continue to real time and define two new variables $t$ and $\zeta$ via
\be
\frac{\t_{1}+\t_{2}}{2}=\frac{\beta}{2}+\mr{i}t,\quad \t_{12}=\frac{\beta}{2}-\frac{\mr{i}\beta}{\pi v}\zeta
\ee 
It follows that the differential operators are 
\be 
\partial_{\t_{1}}=\frac{1}{2\mr{i}}\partial_{t}-\frac{\pi v}{\mr{i}\beta}\partial_{\zeta},\quad \partial_{\t_{2}}=\frac{1}{2\mr{i}}\partial_{t}+\frac{\pi v}{\mr{i}\beta}\partial_{\zeta}
\ee
Setting the delta function to zero, \eqref{127} becomes 
\begin{equation}
    \l[\frac{1}{4}\partial_{t}^{2}-\frac{\pi^{2}v^{2}}{\beta^{2}}\partial_{\zeta}^{2}-\frac{\pi^{2}v^{2}}{\beta^{2}}\frac{h(h-1)}{\cosh^{2}\zeta}\r]\mc{G}^{(h)}=0
\end{equation}
Taking the ansatz of exponential growth $\mc{G}^{(h)}\propto e^{\lambda_{L}^{(h)} t}$ leads to a Schr\"odinger problem
\begin{equation}
    \l(-\frac{1}{2}\partial_{\zeta}^{2}-\frac{h(h-1)}{2\cosh^{2}\zeta}\r)\mc{G}^{(h)}=-\frac{1}{2}\l(\frac{\lambda_{L}^{(h)}\beta}{2\pi v}\r)^{2}\mc{G}^{(h)}
\end{equation}
The physical solution for $\mc{G}^{(h)}$ must be normalizable for $\xi\in\R$. The LHS contains a potential term, whose sign depends on $h(h-1)$. If this potential is negative, it is possible to allow a bound state with negative eigenvalue on the RHS, which leads to a nonzero Lyapunov exponent. If this potential is positive, there is no way to get a bound state, and Lyapunov exponent does not exist. Therefore, we just need to solve the ground state for this Schrodinger equation.

It is easy to see that only $\J_1$ leads to a bound state because of $h=2$. The solution $\mc{G}^{(h)}\sim \frac{1}{\cosh^{h-1}\zeta}$ and the ground state energy eigenvalue is $-\frac{1}{2}(h-1)^2$, which yields
\begin{equation}
    \lambda^{(h)}_{L}=\frac{2\pi v}{\beta}(h-1) \label{eq:4.43}
\end{equation}
For other modes $\J_i$, since $h_d<1$, the solution $\frac{1}{\cosh^{h_d-1}\zeta}$ is non-normalizable and the bound state does not exist. Setting $h=2$ in \eqref{eq:4.43} leads to  $\lambda_L=2\pi v/\beta$, which is exactly the same as the original SYK model~\cite{Stanford:2017thb}.

\subsubsection{The SSB phase}
For the SSB saddle, using results from Section \ref{sec:4.1}, we have
\begin{align}
    &\langle \tilde{\J}_{a}\tilde{\J}_{b}\rangle\sim \bigoplus_{i=2}^{d-1}\l(-\frac{1}{2}\partial_{\t_{1}}\partial_{\t_{2}}+\frac{1}{d}e^{J_{d}}\r)^{-1}\nonq
    &\oplus\begin{bmatrix}
        \frac{1}{2(d-1)}\partial_{\t_{1}}\partial_{\t_{2}}+\frac{1}{d^{2}}[e^{J_{1}}+(d-1)e^{J_{d}}]&\frac{\sqrt{d-1}}{d^{2}}(e^{J_{1}}-e^{J_{d}})\\
        \frac{\sqrt{d-1}}{d^{2}}(e^{J_{1}}-e^{J_{d}})&-\frac{1}{2}\partial_{\t_{1}}\partial_{\t_{2}}+\frac{1}{d^{2}}[(d-1)e^{J_{1}}+e^{J_{d}}]
    \end{bmatrix}^{-1}
\end{align}
The Lyapunov exponent is extracted by assuming exponential growth of OTOC in real and from eigenvalues of the mixing matrix as in~\cite{Peng:2017kro,Peng:2017spg,Peng:2020euz}. Performing analytic continuation 
\be 
\frac{\t_{1}+\t_{2}}{2}=\frac{\beta}{2}+\mr{i}t,\quad \t_{12}=\frac{\beta}{2}+\mr{i}\beta\xi
\ee
and taking the ansatz of $\mc{F}\propto e^{\lambda_{L}t}$, the two ingredients of the kernel are
\begin{equation}
    \partial_{\t_{1}}\partial_{\t_{2}}=-\frac{1}{4}\partial_{t}^{2}+\frac{1}{\beta^{2}}\partial_{\xi}^{2}=\frac{1}{\beta^{2}}\partial_{\xi}^{2}-\frac{\lambda_{L}^{2}}{4},\quad e^{J_{d}}=e^{-\frac{A}{8}-\frac{A\xi^{2}}{2}-B_{d}}
\end{equation}

For the $\tl{\J}_{i}$ mode, we have
\begin{equation}
    \l(-\frac{1}{2}\partial_{\xi}^{2}+\frac{\beta^{2}}{d}e^{-B_{d}-\frac{A}{8}-\frac{A\xi^{2}}{2}}\r)\tl{\mc{F}}=-\frac{\lambda_{L}^{2}\beta^{2}}{8}\tl{\mc{F}}
\end{equation}
This is a Schr\"odinger problem in a repulsive Gaussian potential. For this system there exist no negative-energy bound states, only scattering states with positive energies. Therefore, the Lyapunov exponent for these modes does not exist.

Next we turn to the coupled $\tilde{\J}_{1}, \tl{\J}_{d}$ modes. The two column vectors $u_1=(\langle \tl{\J}_{1}\tl{\J}_{1}\rangle,\langle \tl{\J}_{1}\tl{\J}_{d}\rangle)^{T}$ and $u_2=(\langle \tl{\J}_{d}\tl{\J}_{1}\rangle,\langle \tl{\J}_{d}\tl{\J}_{d}\rangle)^{T}$ both satisfy
\begin{align}\label{4.48}
    \begin{bmatrix}
        \frac{1}{2(d-1)}\partial_{\xi}^{2}-\frac{\lambda_{L}^{2}\beta^{2}}{8(d-1)}+\frac{A}{2d}+\frac{(d-1)\beta^{2}}{d^{2}}e^{J_{d}}&\frac{A\sqrt{d-1}}{2d}-\frac{\sqrt{d-1}\beta^{2}}{d^{2}}e^{J_{d}}\\
        \frac{A\sqrt{d-1}}{2d}-\frac{\sqrt{d-1}\beta^{2}}{d^{2}}e^{J_{d}}&-\frac{1}{2}\partial_{\xi}^{2}+\frac{\lambda_{L}^{2}\beta^{2}}{8}+\frac{A(d-1)}{2d}+\frac{\beta^{2}}{d^{2}}e^{J_{d}}
    \end{bmatrix}\cdot u_{1,2}=0
\end{align}
To solve this equation, we write out the components $u_{1,2}=(u_{1,2}^{\uparrow},u_{1,2}^{\downarrow})^{T}$.
Defining $u_{+}=u^{\uparrow}+\sqrt{d-1}u^{\downarrow}$ and $u_{-}=\sqrt{d-1}u^{\uparrow}-u^{\downarrow}$ for both $u_{1,2}$, after some linear superpositions, \eqref{4.48} turns into the following equation for both $u_{1,2}$
\begin{equation}
    \begin{aligned}
        &-\frac{1}{2}\partial_{\xi}^{2}u_{+}-\frac{\sqrt{d-1}\beta^{2}}{d}e^{J_{d}}u_{-}=-\frac{\lambda_{L}^{2}\beta^{2}}{8}u_{+}\\
        &-\frac{1}{2}\partial_{\xi}^{2}u_{-}-\frac{(d-2)\beta^{2}}{d}e^{J_{d}}u_{-}-2d\frac{A\sqrt{d-1}}{4d}u_{+}
        =-\frac{\lambda_{L}^{2}\beta^{2}}{8}u_{-}
    \end{aligned}
\end{equation}
This is a 2-component Schr\"odinger problem with a non-Hermitian matrix potential. Since $A\gg1$, the Gaussian form $e^{-\frac{A}{8}-\frac{A\xi^{2}}{2}}$ has width $A^{-1/2}$ and may be approximated by a delta function
\begin{equation}
    e^{J_{d}}\approx\delta(\xi)\int_{-\infty}^{\infty}d\xi e^{-B_{d}-\frac{A}{8}-\frac{A\xi^{2}}{2}}=\sqrt{\frac{2\pi}{A}}e^{-B_{d}-\frac{A}{8}}\delta(\xi)
\end{equation}

When $\xi\neq 0$ and with above approximation, we have
\begin{equation}
    u_{+}''=\l(\frac{\lambda_{L}\beta}{2}\r)^{2}u_{+}\Rightarrow u_{+}(\xi)=u_{+}(0)e^{-\frac{\lambda_{L}\beta}{2}|\xi|}
\end{equation}
\begin{equation}
    u_{-}''+A\sqrt{d-1} u_{+}=\l(\frac{\lambda_{L}\beta}{2}\r)^{2}u_{- }\Rightarrow u_{-}(\xi)=\l(u_{-}(0)+\frac{A\sqrt{d-1}u_{+}(0)}{\lambda_{L}\beta}|\xi|\r)e^{-\frac{\lambda_{L}\beta}{2}|\xi|}
\end{equation}
These solutions are obtained under conditions including continuity of $u_{\pm}$ at $\xi=0$, $u_{\pm}\rightarrow 0$ for $\xi \rightarrow \infty$ and the symmetry under $\xi\rightarrow -\xi$. On the other hand, integrating the equations over a small interval across $\xi=0$ gains contributions from $e^{J_d}$ and leads to
\begin{equation}\label{525}
    -\lambda_{L} \beta u_{+}(0)=-\frac{2\beta^{2}}{d}\sqrt{\frac{2\pi(d-1)}{A}}e^{-B_{d}-\frac{A}{8}}u_{-}(0)
\end{equation}
\begin{equation}\label{526}
   -\lambda_{L}\beta u_{-}(0)+\frac{2A\sqrt{d-1}}{\lambda_{L}\beta}u_{+}(0)=-\frac{2\beta^{2}(d-2)}{d}\sqrt{\frac{2\pi}{A}}e^{-B_{d}-\frac{A}{8}}u_{-}(0)
\end{equation}
If solution to the homogeneous equations exists, $\lambda_{L}\beta$ must satisfy the equation
\begin{align}
    0=&\det\begin{bmatrix}
                \lambda_{L}\beta &-\frac{2\beta^{2}}{d}\sqrt{\frac{2\pi(d-1)}{A}}e^{-B_{d}-\frac{A}{8}}\\
                -\frac{2A\sqrt{d-1}}{\lambda_{L}\beta}\qquad &\lambda_{L}\beta-\frac{2\beta^{2}(d-2)}{d}\sqrt{\frac{2\pi}{A}}e^{-B_{d}-\frac{A}{8}}
            \end{bmatrix} \nn\\
    =&(\lambda_{L}\beta)^{2}-\frac{2\beta^{2}(d-2)}{d}\sqrt{\frac{2\pi}{A}}e^{-B_{d}-\frac{A}{8}}(\lambda_{L}\beta)-\frac{4\beta^2 (d-1)\sqrt {2\pi A}}{d(\lambda_L \b)}e^{-B_{d}-\frac{A}{8}}
\end{align}
It is clear that the second term is much smaller than the last term by a $1/A$ suppression (given $\lambda_L\b$ is $O(1)$ by the chaos bound \cite{Maldacena:2015waa}), and we can drop it and obtain
\begin{equation}\label{119}
    \lambda_{L}\approx\frac{1}{\beta}\l( 4\beta^2 (1-1/d)\sqrt {2\pi A}e^{-B_{d}-\frac{A}{8}}\r)^{\frac{1}{3}}=2^{\frac{4}{3}}\l(\frac{(d-1)^2 \pi A}{8d^{2}\beta^{2}}\r)^{\frac{1}{6}}e^{-\frac{B_{d}}{3}-\frac{A}{24}}\propto e^{-\frac{\beta^{2}}{12d}}
\end{equation}

\begin{figure}
 \begin{subfigure}{0.49\textwidth}
        \centering
        \includegraphics[width=\linewidth]{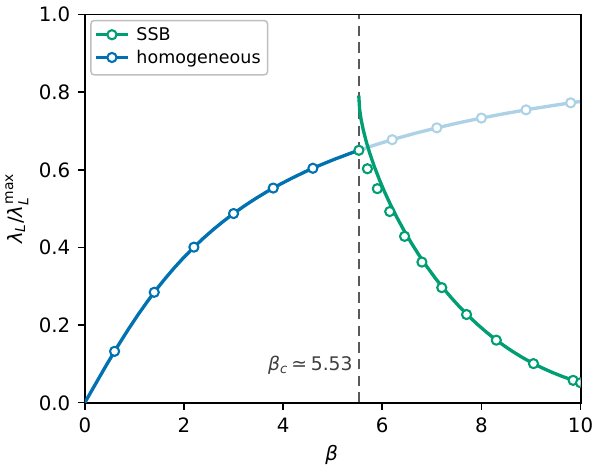}
        \caption{$d=2$}
    \end{subfigure}
    \begin{subfigure}{0.49\textwidth}
        \centering
        \includegraphics[width=\linewidth]{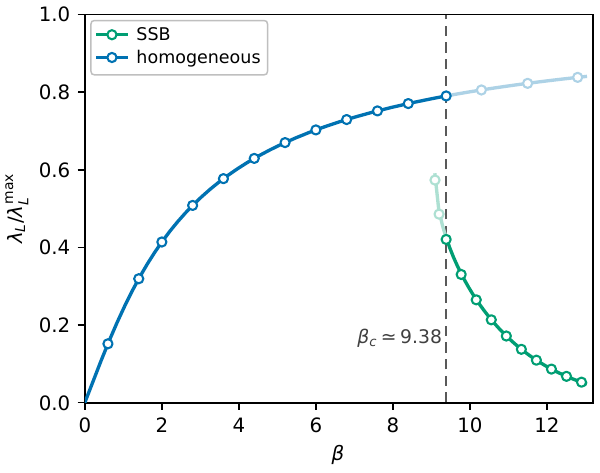}
        \caption{$d=3$}
    \end{subfigure}\hfill
    \caption{The normalized Lyapunov exponent $\lambda_{L}/\lambda_{L}^{\mr{max}}$ with $\lambda_{L}^{\mr{max}}=\frac{2\pi}{\beta}$ for $d=2$ and $d=3$, plotted as a function of temperature. The green solid curve is the analytic Lyapunov exponent \eqref{119} of the SSB saddle, with $A$ and $B_{d}$ evaluated on the exact numerical saddle-point solution. The blue solid curve is the homogeneous saddle $\lambda_{L}/\lambda_{L}^{\mr{max}}=v$ with $v$ in \eqref{eq:4.33}. The open circles are the exact numerical eigenvalues, in which blue and green are for the homogeneous saddle and the SSB saddle respectively. The dashed line marks the critical temperature $\beta_c$. The paler curves are the extensions for comparison purpose only and are unphysical. }
    \label{fig:lambdaL}
\end{figure}

This Lyapunov exponent is real and positive, which implies that there is nontrivial fast scrambling quantum chaotic dynamics in the SSB phase even though it is non-holographic in the conventional sense. Due to the Gaussian decay, the Lyapunov exponent quickly vanishes as we cool down the system, but it may have visible effect right below the critical temperature $\b_c$. In Figure \ref{fig:lambdaL}, we plot the Lyapunov exponent as a function of temperature for $d=2$ and $d=3$,  and find good match between \eqref{119} and the exact numerics. 

At $d=2$, the phase transition is second order, and we see a continuous but not smooth change of Lyapunov exponent; At $d=3$, the phase transition is first order, and the Lyapunov exponent has a jump at $\b=\b_c$. Since Lyapunov exponent is derived from the quadratic perturbation around a saddle, which is closely related to the Hessian analysis for a phase transition, it is natural to propose that the Lyapunov exponent, besides a characteristic for quantum chaos, plays a role as an order parameter or indicator for a thermodynamic phase transition.\footnote{In the ordinary sense, order parameter is an expectation value of some operator in a state. However, Lyapunov exponent is a characteristic for dynamics though time evolution of a thermal state can be understood as an analytic continuation of the state $U(t)=\rho^{\i t/\b}$. To justify the Lyapunov exponent as an order parameter, we need to slightly generalize the definition.}

The fact that the Lyapunov exponent decreases as the temperature decreases makes sense because as temperature is lowered, the model is more and more dominated by a single saddle point whose effective description is a commuting SYK model. Therefore it is natural that the Lyapunov exponent decreases consequently.

\section{Numerical analysis: microscopic description of the SSB saddle}
\label{sec:dd}

Given the phase transition through the spontaneous symmetry breaking, we would like to ask what this SSB phase look like in the microscopic sense. As we cool down the system in a canonical ensemble, some energy eigenstates associated to the temperature scale will dominate the partition function. A phase transition means the dominance moves from one group of states to another group of states. On the other hand, the saddle analysis shows different behaviors for spin two-point functions in the homogeneous phase and the SSB phase,
which reflect the collective or average behavior of the dominant energy eigenstates. In this section, we would like to ask a stronger question, namely if the contribution from each of the dominant energy eigenstate equals to the average of them or not. Differently put, if the dominant energy eigenstates are typical states of the effective action describing physics around the saddle-point. 

This question is important for the understanding of the SSB phase and how it connects to the spin glass phase. If it is the later case that each dominant state for the SSB saddle in low $T$ can be well described by the SSB saddle, they are indeed the eigen state of the effective Hamiltonian \eqref{eq:3.60}. In other words, these dominant states in low $T$ can be regarded as a classical $p$-spin glass system with Hamiltonian \eqref{eq:3.60}, and its connection to the spin glass phase at $\b_{sg}$ \eqref{eq:3.67} is naturally justified. However, if it is the former case that the SSB saddle comes from some nontrivial average among the dominant states, then we should not regard these states as the eigen states of the effective Hamiltonian \eqref{eq:3.60} even though it reproduces required two-point functions.

\subsection{Matching the microstates with the saddle}\label{sec:saddle}

To answer this question, we need to have an order parameter that consists of spins $\chi^{a,s}$ in a simple form and its expectation value characterizes the spontaneous symmetry breaking. In Figure \ref{fig:d2} and \ref{fig1}, we use $J_a(1/2)$ to visualize SSB. It is a many-body object involving an Euclidean evolution and is not suitable for an order parameter. Indeed, picking any $z$ on the two-point function suffices to show SSB, and we will take the simplest choice of the derivative at $z=0$. By Heisenberg equation, let us define
\begin{equation}\label{eq:ddop}
 D_a(H)=\sum_{s=1}^{N}[H,\chi^{a,s}]\chi^{a,s}
     =NH-\sum_{s=1}^{N}\chi^{a,s}H\chi^{a,s}\ .
\end{equation}
which is a $p$-local hermitian operator and can be easily measured in any state. 

\label{sec:ddobs}
We consider the model~\eqref{eq:2.1} with \(p=2\), $d=3$, \(J=1\), and
\(\mathcal J=\sqrt{16/N}\,J\). For any density matrix \(\rho\), we focus on the observable
\begin{equation}
 \widetilde D_a[\rho]
 =\frac{\operatorname{Tr}(\rho D_a(H))}{N\mathcal J},
 \qquad \rho\geq0,\qquad \operatorname{Tr}\rho=1,
 \qquad a=1,2,3.
 \label{eq:ddobs}
\end{equation}
In the following, we sometimes drop the $(H)$ argument of $D_a$, the $(\rho)$ argument of $\tilde D_a$ and simply refer tilde to the expectation value.  

\subsubsection{The coordinates system that demonstrate saddle structure}
\label{sec:ddcoord}

\begin{figure}
 \centering
 \includegraphics[width=0.66\textwidth]{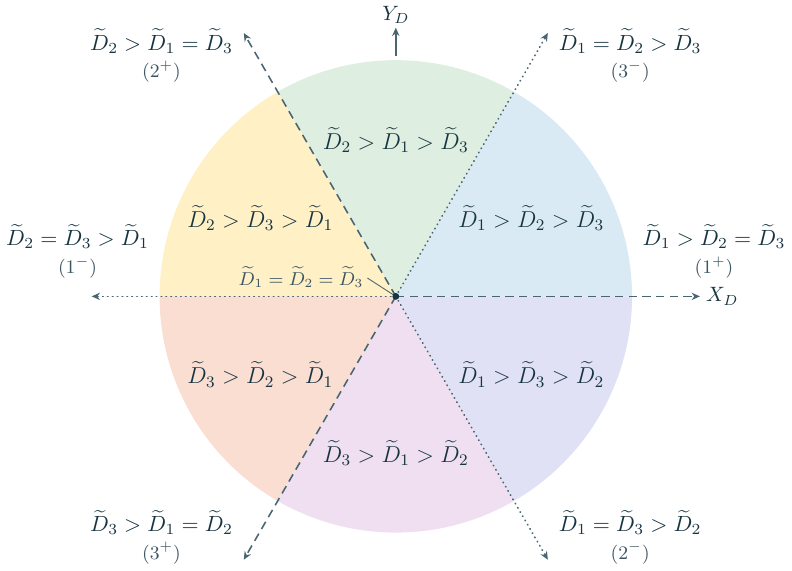}
 \caption{Ordering regions of points
 \((\widetilde D_1,\widetilde D_2,\widetilde D_3)\) 
on the \((X_D,Y_D)\) plane from \eqref{eq:ddcoord}.
 Each open sector has angular width \(\pi/3\) and the three boundary lines \(Y_D=0\), \(Y_D=\sqrt3X_D\),
 and \(Y_D=-\sqrt3X_D\) correspond respectively to
 \(\widetilde D_2=\widetilde D_3\), \(\widetilde D_1=\widetilde D_2\), and \(\widetilde D_1=\widetilde D_3\).
 A dashed ray \(a^+\) has the distinguished component
 greater than the equal pair, $\widetilde D_a>\widetilde D_b=\widetilde D_c$; its dotted opposite \(a^-\)
 has that component smaller.  The origin represents
 \(\widetilde D_1=\widetilde D_2=\widetilde D_3\).}
 \label{fig:ddorder}
\end{figure}

As the phase transitions we observe from the saddle point equation breaks the permutation symmetry among the 3 colors, we separate the 3 $D_a$ observable directions into a common component \(C_D\) and two difference components \((X_D,Y_D)\)
\begin{align}
 C_D&=\frac{\widetilde D_1+\widetilde D_2+\widetilde D_3}{3},
 &X_D&=\frac{2\widetilde D_1-\widetilde D_2-\widetilde D_3}{\sqrt6},
 &Y_D&=\frac{\widetilde D_2-\widetilde D_3}{\sqrt2}.
 \label{eq:ddcoord}
\end{align}
We use the orthonormal vectors
\begin{equation}
 \mathbf e_0=\frac{(1,1,1)}{\sqrt3},\qquad
 \mathbf e_X=\frac{(2,-1,-1)}{\sqrt6},\qquad
 \mathbf e_Y=\frac{(0,1,-1)}{\sqrt2}\,,
 \label{eq:ddbasis}
\end{equation}
to visualize the above observables. 
Writing \(\widetilde{\mathbf D}
=(\widetilde D_1,\widetilde D_2,\widetilde D_3)\), its three
orthonormal components are \((\sqrt3 C_D,X_D,Y_D)\).  Therefore $\widetilde{\mathbf D}
 =\sqrt3 C_D\mathbf e_0+X_D\mathbf e_X+Y_D\mathbf e_Y$ and
\begin{align}
 \widetilde D_1&=C_D+\sqrt{\frac23}X_D\,,\quad 
 \widetilde D_2=C_D-\frac{X_D}{\sqrt6}+\frac{Y_D}{\sqrt2}\,,\quad 
 \widetilde D_3=C_D-\frac{X_D}{\sqrt6}-\frac{Y_D}{\sqrt2}\ .
 \label{eq:ddinv}
\end{align}
The radius in the $(X_D,Y_D)$ plane measures the total difference among different colors
\begin{align}
 R_D^2&=X_D^2+Y_D^2
      =\sum_a(\widetilde D_a-C_D)^2=\sum_a\widetilde D_a^2
        -\frac{(\sum_a\widetilde D_a)^2}{3}
       =\frac13\sum_{a<b}(\widetilde D_a-\widetilde D_b)^2.
 \label{eq:ddradius}
\end{align}
Notice that \(\sum_a\widetilde D_a^2=3C_D^2+R_D^2\) and \(R_{\widetilde{\mathbf D}_u}=0\) for all points \(\widetilde{\mathbf D}_u=(u,u,u)\) at arbitrary \( u\).  
For \(R_D>0\), define the angle of a point $(X_D,Y_D)$
 \begin{equation}
\theta=\operatorname{Arg}(X_D+iY_D),
\qquad
\cos\theta=\frac{X_D}{R_D},\quad
\sin\theta=\frac{Y_D}{R_D}\ .\label{eq:ddangle}
\end{equation}
For any state, its expectation values $\widetilde{\mathbf D}$ correspond to a point on the $(X_D,Y_D)$ plane. Figure~\ref{fig:ddorder} displays the different regions on the plane for different orderings of $(\widetilde D_1,\widetilde D_2,\widetilde D_3)$.

\begin{figure}
 \centering
 \includegraphics[width=\textwidth]{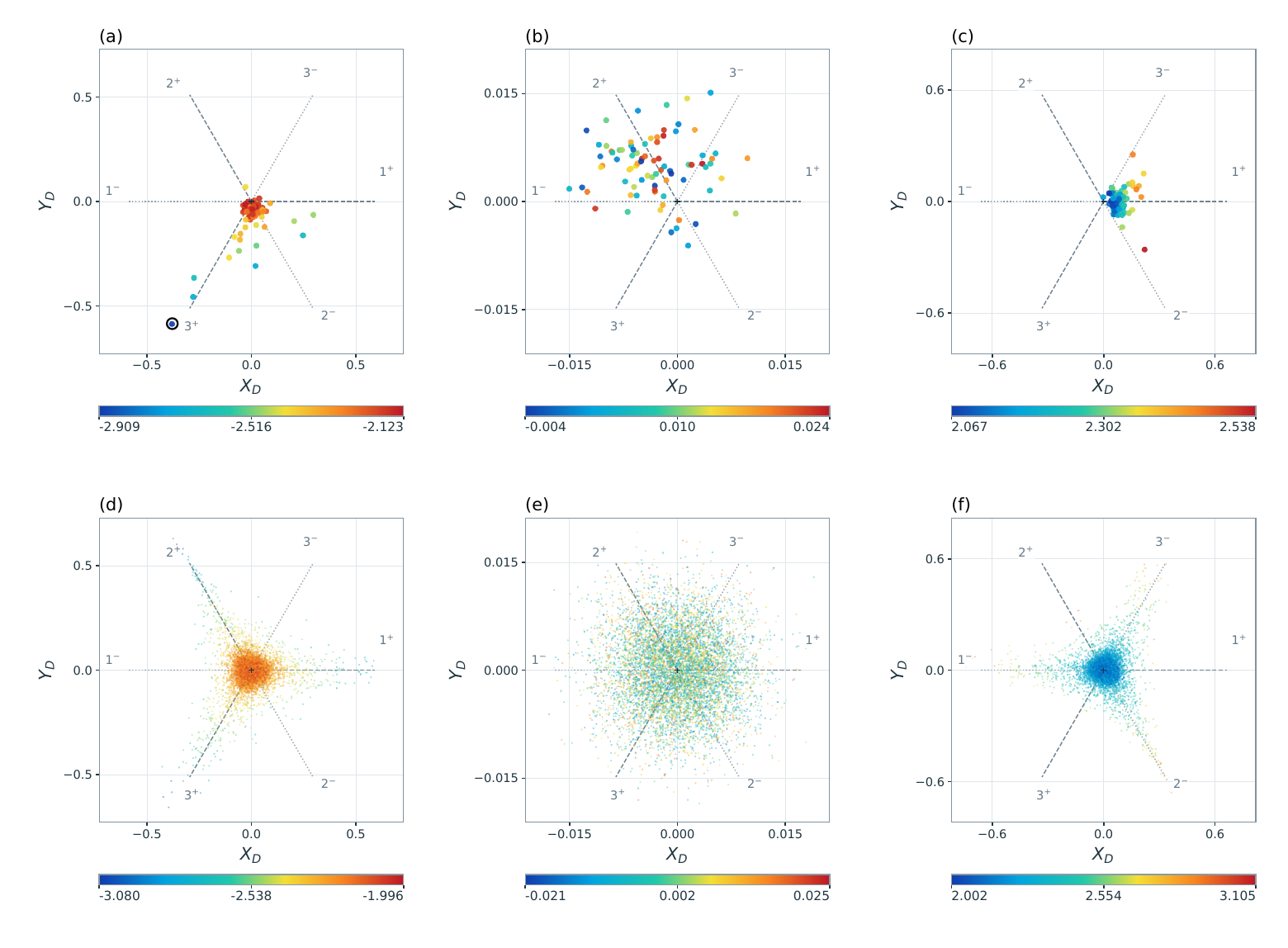}
 \caption{Eigenstates distribution in the microcanonical energy window at \(N=14\), $d=3$, $p=2$, $J=1$. Each point is for an energy eigenstate, whose coordinate is $(X_D,Y_D)$ and its energy $E/J$ is represented by the color, according to the legend: blue is
 the lowest and red the highest energy.  The upper row shows eigenstates of a single sample and the lower row pools all  \(100\) realizations. The columns contain the lowest \(1\%\), central \(1\%\),
 and highest \(1\%\) of the spectrum.  The black circle in the first subplot marks the ground state in that sample.  The central column is magnified for clearer presentation. } 
 \label{fig:dd14}
\end{figure}

This geometry also demonstrate the distances of a data point $\widetilde{\mathbf D}$ to the homogeneous saddle $(u,u,u)$ and the inhomogeneous saddle $(u,v,v)$. The Euclidean distance to the
homogeneous line is simply the distance to the origin
\begin{equation}
d_{\rm hom}=R_D\ .
\end{equation}  
Therefore, the farther a state is from the origin, the stronger spontaneous symmetry breaking this state is. The three inhomogeneous saddles are rays shot along $0,\pm2\pi/3$ degrees from the origin. The distance to the nearest saddle is the Euclidean distance to the rays
\begin{equation}
 d_{\rm inh}=R_D\sin\delta=\min_{b<c}
       \frac{|\widetilde D_b-\widetilde D_c|}{\sqrt2}
       ,\qquad
 0\leq\delta\leq\frac\pi6,
 \qquad 0\leq d_{\rm two}\leq\frac12d_{\rm hom},
 \label{eq:ddfold}
\end{equation}
where the inequalities are obvious from the geometry. The angle $\d$ describes the deviation from the nearest SSB saddle.

\begin{figure}
 \centering
 \includegraphics[width=\textwidth]{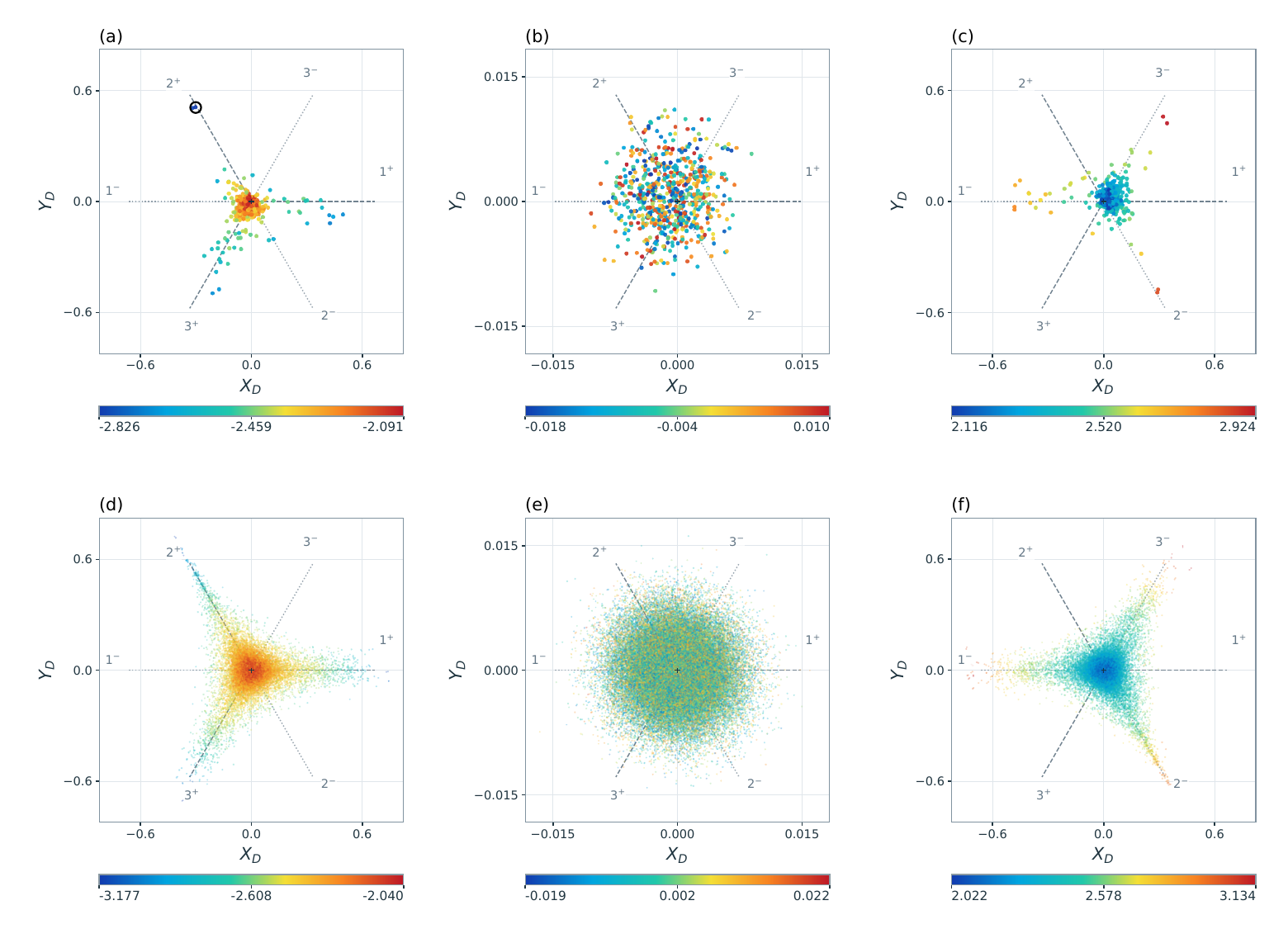}
 \caption{Eigenstates distribution in the microcanonical energy window at \(N=16\), $d=3$, $p=2$, $J=1$. The arrangement of subplots is the same as Figure \ref{fig:dd14}. } 
 \label{fig:dd16}
\end{figure}

With this setup, we examine the expectation values of $\widetilde{\bf D}$ in two ensembles to compare microscopic states with the large-\(N\) saddles.

\subsubsection{Microcanonical ensemble}
We first consider microcanonical ensembles where we consider physical states, with equal probability weights, in an energy window \(\mathcal W_r\) where $r$ can either label different samples or different windows in a given sample. If an energy eigenvalue \(E_i\) in window \(\mathcal W_r\) has \(m_{ri}\) degeneracy, the
total number of states $\Omega_{r,\mathcal W}$ in the window and the normalized weights $\omega_{r i}^{\mathcal W}$ for each energy eigenvalue are respectively
\begin{equation}
 \Omega_{r,\mathcal W}=\sum_{i\in\mathcal W_r}m_{r i},\qquad
 \omega_{r i}^{\mathcal W}
 =\frac{m_{r i}\mathbf1_{\{i\in\mathcal W_r\}}}{\Omega_{r,\mathcal W}},
 \qquad \sum_i\omega_{r i}^{\mathcal W}=1\ .
 \label{eq:ddmcw}
\end{equation}
The flat measure of probability for a collections of windows $\mathcal{W}_R$ is therefore
\begin{equation}
 \mathcal P_{\mathcal W}(X,Y)=\frac1M\sum_{r=1}^M
       \sum_i\omega_{r i}^{\mathcal W}
       \delta(X-X_{D,r i})\delta(Y-Y_{D,r i}).
 \label{eq:ddmcp}
\end{equation}

Figures~\ref{fig:dd14} and \ref{fig:dd16} display its individual
points for each energy eigenstate in different windows, for $N=14$ and $N=16$ respectively, colored by energy: bluer points have lower energies and redder points have higher energies. 
Each column subplots are for a different energy window, i.e. the lowest, central, and highest \(1\%\) in the full spectrum, for each sample.

\subsubsection{Canonical ensemble}

\begin{figure}
 \centering
\includegraphics[width=\textwidth]{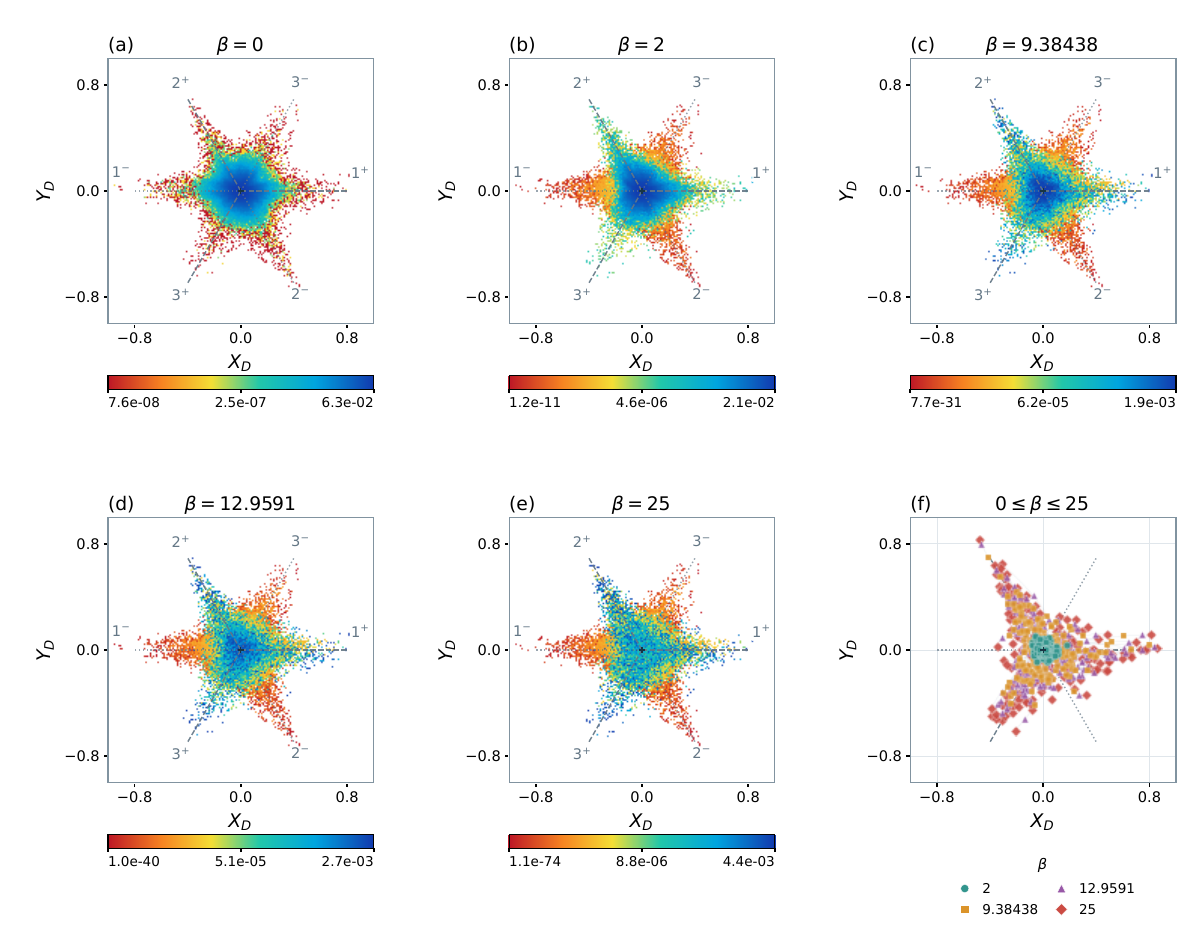}
 \caption{Eigenstates distribution in the canonical ensemble at \(N=16\), $d=3$, $p=2$, $J=1$. Panel (a)-(e) illustrate distribution of states at different temperatures. The data are collected from $M=200$ samples at inverse temperatures
 $\beta=0,~2,~9.38438,~12.9591,~25$, respectively.
 The axes are \(X_D,Y_D\) in~\eqref{eq:ddcoord}.
 Color of each data point labels the Boltzmann factor associated with energy eigenstates $|E\rangle$ at temperature $\beta$, the blue end marks the largest factor and red end marks the smallest factor. Therefore the states near the blue end dominate the partition function.  
 Panel (f) shows
 the canonical mean coordinates \((X_D[\rho_\beta],Y_D[\rho_\beta])\),
 namely the weighted sum of the contributions from all energy eigenstates in each sample. 
 In panel (f) color labels temperature. 
 }
 \label{fig:ddtherm}
\end{figure}

A \emph{canonical ensemble} specifies the inverse
temperature \(\beta\) and uses the entire spectrum on the density matrix
\(\rho_{r,\beta}=e^{-\beta H_r}/Z_r\) where $r$ labels different samples.  The full
canonical partition function and normalized weights for each energy eigenvalues are
\begin{equation}
 Z_r(\beta)=\sum_i m_{r i}e^{-\beta E_{r i}},\qquad
 w_{r i}(\beta)=\frac{m_{r i}e^{-\beta E_{r i}}}{Z_r(\beta)},
 \qquad \sum_iw_{r i}=1.
 \label{eq:ddw}
\end{equation}
The temperature-dependent maps in
Figure~\ref{fig:ddtherm} (a--e) are histograms whose color functions are the weight $w_{r i}(\beta)$ for each energy eigenstate in a canonical ensemble: the bluer are more dominant and the redder are less dominant. In other words, Figure~\ref{fig:ddtherm} (a--e) plot the following distribution
\begin{equation}
 \mathcal P_\beta(X,Y)=\frac1M\sum_{r=1}^M\sum_iw_{r i}(\beta)
       \delta(X-X_{D,r i})\delta(Y-Y_{D,r i}).
 \label{eq:ddband}
\end{equation}
We also compute the expectation value of the coordinates $(X_D,Y_D)=(X_D[\rho_{r,\beta}],Y_D[\rho_{r,\beta}])$ in a thermal state $\rho_{r,\b}$ for each sample in Panel (f) of Figure \ref{fig:ddtherm}, where one dot is for one sample and their colors represent different $\b$.

\subsubsection{Numerical results}
\label{sec:ddres}

The microcanonical and canonical ensembles both give consistent result exhibiting the spontaneous symmetry breaking for low energies and low temperatures. As discussed above, at low temperature low energy states dominate the partition function, which are shown to close to the inhomogeneous saddle. Therefore inhomogeneous saddles dominate the low temperature phase. As temperature increases high energy states becomes more significant and they are closer to the homogeneous saddle. Hence the homogeneous saddle dominates at high temperature.

This analysis, in particular the temperature dependence, becomes especially transparent. As shown in 
Figure~\ref{fig:ddtherm}, the plot contains all eigenstates weighed by Boltzmann factors that forms the canonical ensemble. Upon cooling, the weight of the low energy states becomes larger that are more alignment with the inhomogeneous saddle point solutions.
Panel (f) is a nice illustration for how a fixed sample undergoes a spontaneous symmetry breaking. Since each sample with random couplings cannot be exactly balanced for the three SSB saddles, it must choose one of the three as we decrease the temperature. On the other hand, for a large number of samples, their preferences should be different but the portion for each saddle should be equal because these three saddles have the same free energy. This is what we see from panel (f) that most samples are crowded at the center at a high temperature, and spread out with roughly the same portion to three saddle directions as we lower the temperature.

\begin{figure}
 \centering
\includegraphics[width=0.66\textwidth]{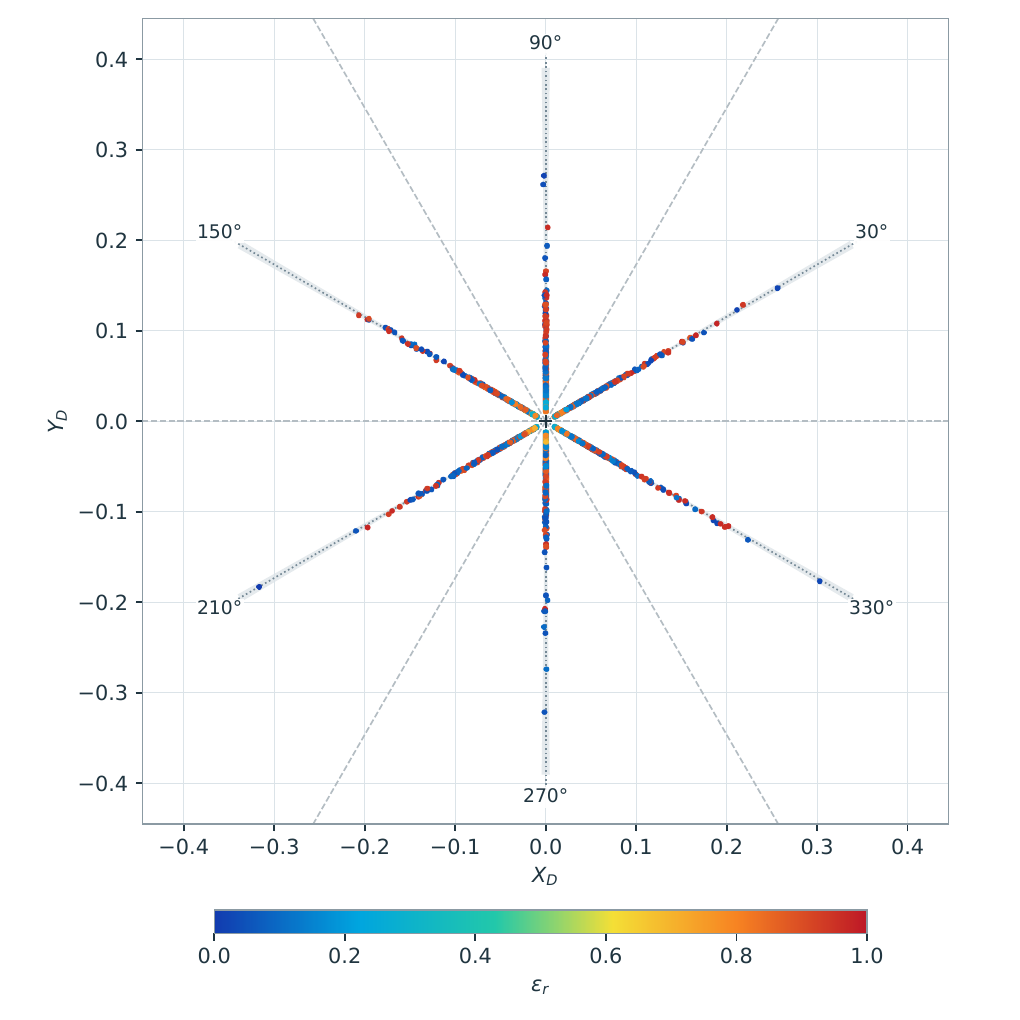}
 \caption{Selected states from all samnear-bisector eigenstates
 from the \(200\) original-Hamiltonian \(N=16\) samples.  States states satisfy
 \(\sin\delta_{ri}\ge0.49\)
 and \(R_{D,ri}\ge r_{0.9}^{(r)}\), where
 \(r_{0.9}^{(r)}\) is the radius's \(90\)th percentile
 over that sample's full spectrum.
 The coloring function used in the plot is \(\epsilon_r=(E_i-E_{\min,r})/
 (E_{\max,r}-E_{\min,r})\), with extrema from the entire
 spectrum of the same sample: blue is \(0\), red is \(1\).
 }
 \label{fig:ddbis}
\end{figure}

In the third column of Figure \ref{fig:dd14} and \ref{fig:dd16} for microcanonical ensembles, we find that the highest $1\%$ energy states tends to accumulate along $1^-$, $2^-$ and $3^-$ rays in Figure \ref{fig:ddorder}. These three directions are also SSB but they will never dominate in a canonical ensemble. Indeed, they correspond to the three sub-dominant saddles, where the one of $J_a$ different from others is smaller than others, rather than larger (see e.g. Figure \ref{fig4}) than others like the SSB saddle. These states will be dominant only in an unphysical canonical ensemble with a negative temperature.

It is natural to ask if there are states in other regions on the plane. In particular, are there states that are far from any of the saddles. A collection of such states is shown in Figure~\ref{fig:ddbis}. For demonstration purpose, we select farthest 10\% of the states from the origin on six rays that lie in the middle of two adjacent rays in Figure \ref{fig:ddorder}. Although there are plenty of them in the plot, their contribution to the full partition function is small as can be seen from the canonical ensemble plot~\eqref{fig:ddtherm}. 

%------
\subsection{Alignment between energy eigenstates and spin eigenstates}\label{sec:align}

\begin{figure}
    \centering
    
\begin{subfigure}{.75\textwidth}
\includegraphics[width=1\linewidth]{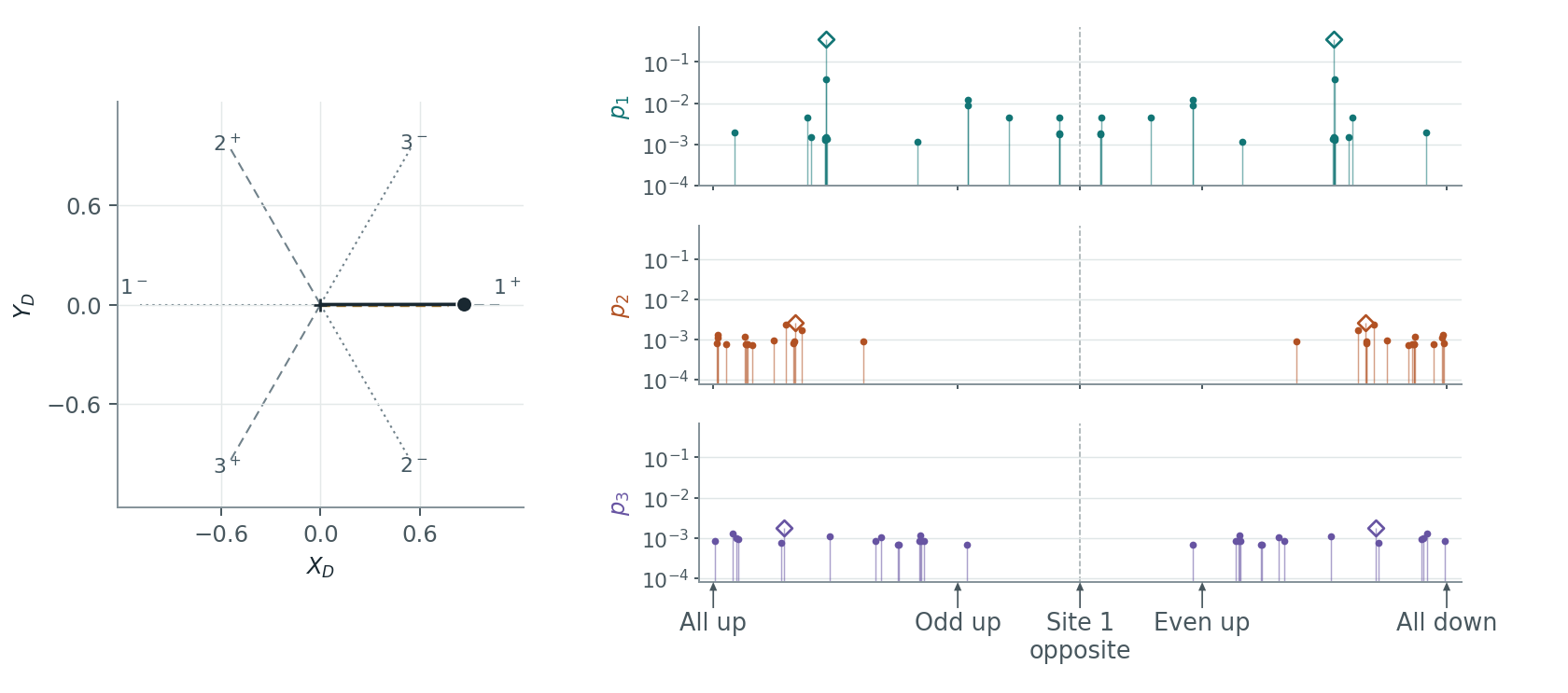}
\caption{Sample 1, ground state is aligned with saddle 1.}
\label{fig:sample1}
\end{subfigure}

\begin{subfigure}{.75\textwidth}
\includegraphics[width=1\linewidth]{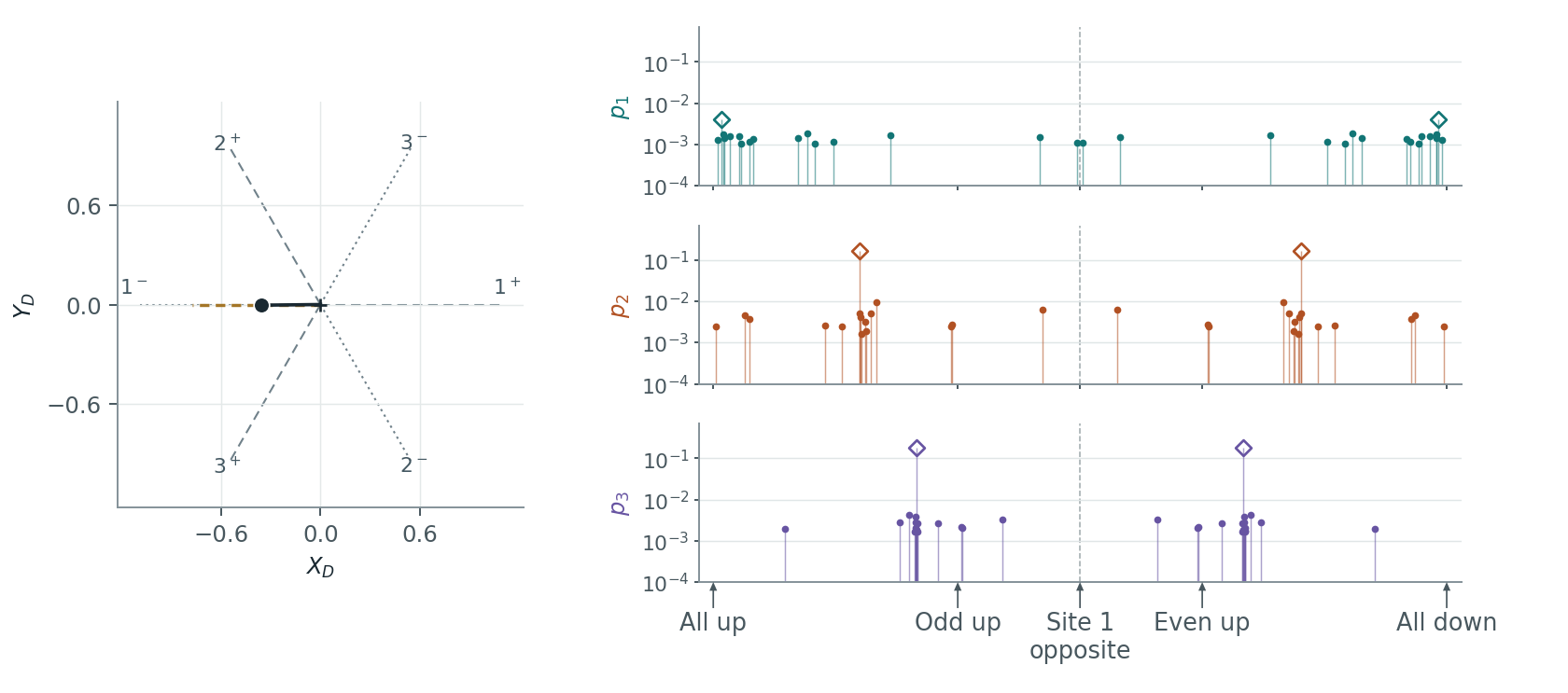}
\caption{Sample 2, ground state is farthest from saddle 1, but roughly at the same distance to saddle 2 and 3. }
\label{fig:sample2}
\end{subfigure}

\begin{subfigure}{.75\textwidth}
\includegraphics[width=1\linewidth]{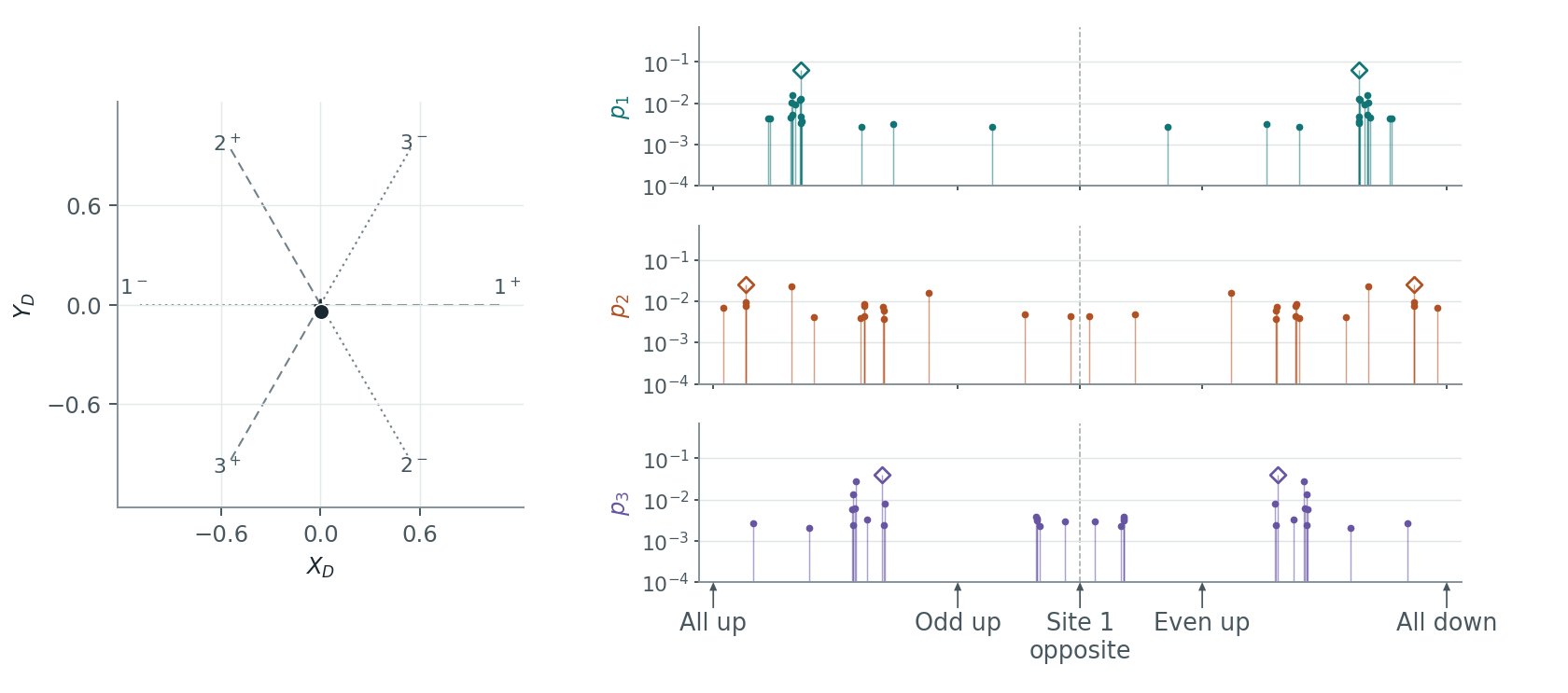}
\caption{Sample 3, ground state is near the origin, aligned with the homogeneous saddle, and is roughly at the same distance to the 3 inhomogeneous saddles. }
\label{fig:sample3}
\end{subfigure}

\caption{Overlaps between ground states and spin eigen bases for $N=16$, $p=2$, $d=3$. The black point mark out the state we consider in the $(X_D,Y_D)$ plane where it is clearly which saddle point the state is nearby. The right of each subfigure shows the 32 largest, actually 16  pairs of reverse ordered bases, squared amplitudes $p_a(x)=|\langle x,a|E_0\rangle|^2$ among $2^{16}=65536$ coefficients. The horizontal axis labels all the 65536 states in the lexicographic order (site 1 first, up before down) and we pointed out a few special states as references.``All up" and ``All down" are the uniform strings with $x_s=+1$ and $-1$, respectively. ``Odd up" and ``Even up" name the sites that are up. ``Site 1 opposite" marks the midpoint between ranks 32,768 (only site 1 up) and 32,769 (only site 1 down). }
    \label{fig:allproj}
\end{figure}

\begin{figure}
    \centering
    \includegraphics[width=.8\linewidth]{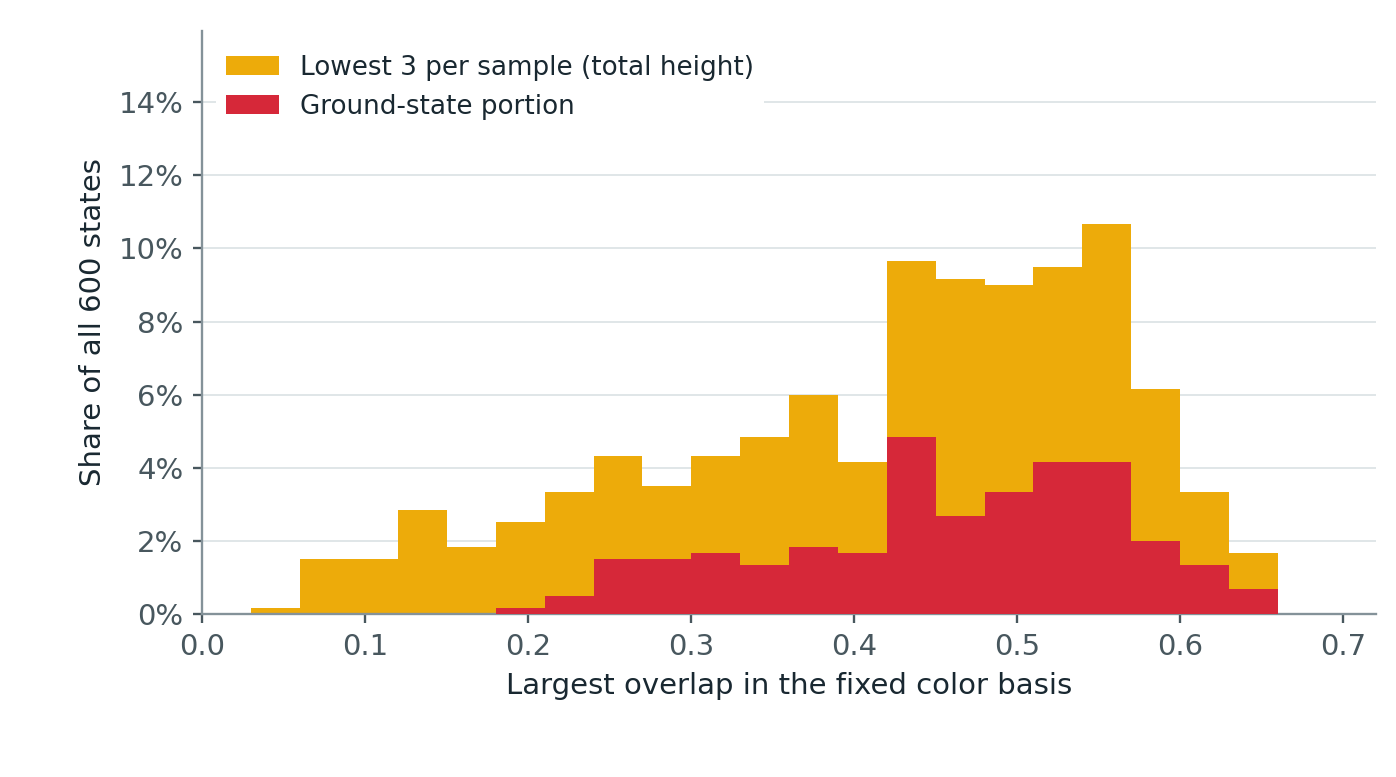}
    \caption{Statistics of the overlap between the lowest 3 eigenstates with the spin bases of the closest saddle. The data is collected from 200 samples of the dcSYK model with $N=16$, $p=2$, $d=3$.}
    \label{fig:overlapstat}
\end{figure}

As we have analyzed above, at low temperature, the  system is dominated by a commuting SYK model in one specific color and hence is in the spontaneous breaking phase of the color permutation. In Section~\eqref{sec:saddle} we verify this through the expectation of the $\widetilde{\bf D}$ operators that directly connects the microstates with the saddle analysis. In this section we directly observe the connection among microstates; we compare the low energy eigenstates with the spin basis in a given color. The idea is once the system is in the color symmetry breaking phase, a commuting SYK factor in one specific color dominate the dynamics, which means
\begin{enumerate}
    \item The low energy eigenstates should be very close to an energy eigenstate of the commuting factor in this color;
    \item Since all the spins are conserved in the dominating commuting SYK factor, its eigenstates are labels by all the spins, i.e. the eigenstates are also spin eigenstates up to some degeneracy. Therefore the low energy eigenstates of the full theory in the symmetry breaking phase should approximated be aligned with the spin eigenstates.  
\end{enumerate}

We tested and confirmed this idea by explicitly compute the overlaps of low energy states in each sample with the set of spin bases. Note that for any color $a$, the spin bases of $\chi^{a,s}$ for all $s=1,\cdots,N$, say $\ket{s^a_1,\cdots ,s_N^a}$ with $s^a_i=\pm1$, form a complete bases for the Hilbert space. Furthermore, by the spin reversion symmetry $Q_S=Q_S^\dag=Q_S^{-1}$ (see Appendix \ref{sec:symmetry})
\be 
Q_S\ket{s^a_1,\cdots ,s_N^a}=\ket{-s^a_1,\cdots ,-s_N^a},\quad [Q_S,H]=0
\ee 
all energy eigenstates can be expanded by either $Q_S$ even or odd bases. For each energy eigenstate, we compute all its squared overlap $p_a$ with the spin bases $\ket{s^a_1,\cdots ,s_N^a}$ for $a=1,2,3$ respectively and check if a pair of $p_a$ are much larger than others. If this is the case, this pair corresponds to a spin state and its $S$-conjugate state, and this energy eigenstate has
\be 
\ket{E}\app O(1)\times (\ket{s^a_1,\cdots ,s_N^a}\pm Q_S\ket{s^a_1,\cdots ,s_N^a}) \label{eq:5.15}
\ee
Note that $S$ is also a symmetry for the classical $p$-spin SK model, and its energy eigenstates are in the form of the RHS of \eqref{eq:5.15}.

For example, as shown in Figure~\ref{fig:sample1} when a state is aligned with a specific SSB saddle ($1^+$), it is in particular close to a $S$-eigen vector \eqref{eq:5.15} with $a=1$ because $p_1$ has two coefficients much larger than others. On the other hand, $p_2$ and $p_3$ do not show such pair of significant coefficients. Altogether, these facts imply that the $1^+$ SSB saddle is aligned with a $p$-spin SK model with $a=1$. In Figure \ref{fig:sample2} and \ref{fig:sample3}, we show that two states not close to a SSB saddle are unable to single out any significant $p_a$, which means they are not like classical spin states.

We can also analyze the statistics of the largest overlaps across all samples. This can be achieved by collecting the lowest 3 energy eigenstates of each of the 200 samples, recording the largest overlap between each state in this sample with the spin bases of the saddle that is closest to the ground state of the saddle. We then demonstrate the distribution of this overlap, which indicates how well do low energy states align with the eigenstates of the dominant commuting SYK or $p$-spin SK Hamiltonian in the preferred color, in the histogram of their probability in Figure~\ref{fig:overlapstat}.

\section{Numerical analysis: replica symmetry breaking at low temperature} \label{sec:RSB-numeric}

As previous computation has established, at low temperatures, the model is dominated by a saddle where the leading contribution is from a commuting SYK model, or the SK model, for a single color. As the SK model acquires a spin-glass phase at low temperature~\cite{Sherrington:1975}, it is naturally expected that the dcSYK model also demonstrates a replica symmetry breaking (RSB) phase transition at low enough temperature. In this section, we provide numerical evidence that such transitions indeed appear in our model at temperatures much lower than the color SSB temperature $T_c=1/\beta_c$.

\subsection{Diagnosis 1: valley overlaps}

In the Parisi/Replica-symmetry-breaking (RSB) description of spin glasses, the spin-glass phase is characterized by a large number of competing free-energy valleys separated by barriers that diverge in the thermodynamic limit~\cite{Mezard1987}. At low temperatures, each state can become dynamically trapped in one of these very deep valleys, giving rise to frozen patterns of local magnetization $m_{\alpha i}$
\be
m_{\alpha i} \equiv \langle \chi_i \rangle_\alpha 
=\Pr_\alpha(\sigma_i=+1)-\Pr_\alpha(\sigma_i=-1)\,,\label{mispin}
\ee
In the thermodynamic limit, the equilibrium valleys are
associated with distinct thermodynamic pure states, labeled
by $\alpha$. A widely used diagnostic of the spin-glass phase
is the probability distribution of means $M_\alpha$ and overlaps between the local magnetization patterns $Q_{\alpha\beta}$ of these pure states. In the familiar example of the Sherrington-Kirkpatrick (SK) model, this overlap is defined as~\cite{Parisi:1983dx}
\be
M_\alpha \equiv \frac{1}{N}\sum_{i=1}^N m_{\alpha i }\,,\qquad Q_{\alpha\beta}\equiv \frac{1}{N}\sum_{i=1}^N m_{\alpha i} m_{\beta i}\ .\label{Mq1}
\ee
In the replica approach (see Appendix~\ref{app:G}), the nontrivial organization of
these equilibrium states is encoded in the hierarchical
structure of the overlap matrix associated with replica
symmetry breaking (RSB)~\cite{PhysRevLett.43.1754,Parisi:1983dx}.

In ordinary replica symmetry unbroken phase, the expectation $m_{\alpha i}$ are likely all zero. Equivalently, this means the energy eigenstates, when expanded in the spin-basis, have roughly uniformly distributed coefficients. Consequently, evenly distributed means the coefficients are all of order $1/N$ and hence the correlator between two states $Q_{\alpha \gamma}$ are also concentrated around zero. On the other hand, RSB phase are characterized that although the mean $M_\alpha$ is still peaked around zero, but each spin has a preferred expectation, namely $m_{\alpha i} \neq 0$. Due to this, the cross product of $m_{\alpha i}$ and $m_{\gamma i}$ can take different values and are unlikely to cancel in the sum of sites in $Q_{\alpha \gamma}$. Therefore we expect a wide spread expectation value of $Q_{\alpha \gamma}$ and each of the possible values have non-vanishing probability.

\begin{figure}
 \centering
\includegraphics[width=1\textwidth]{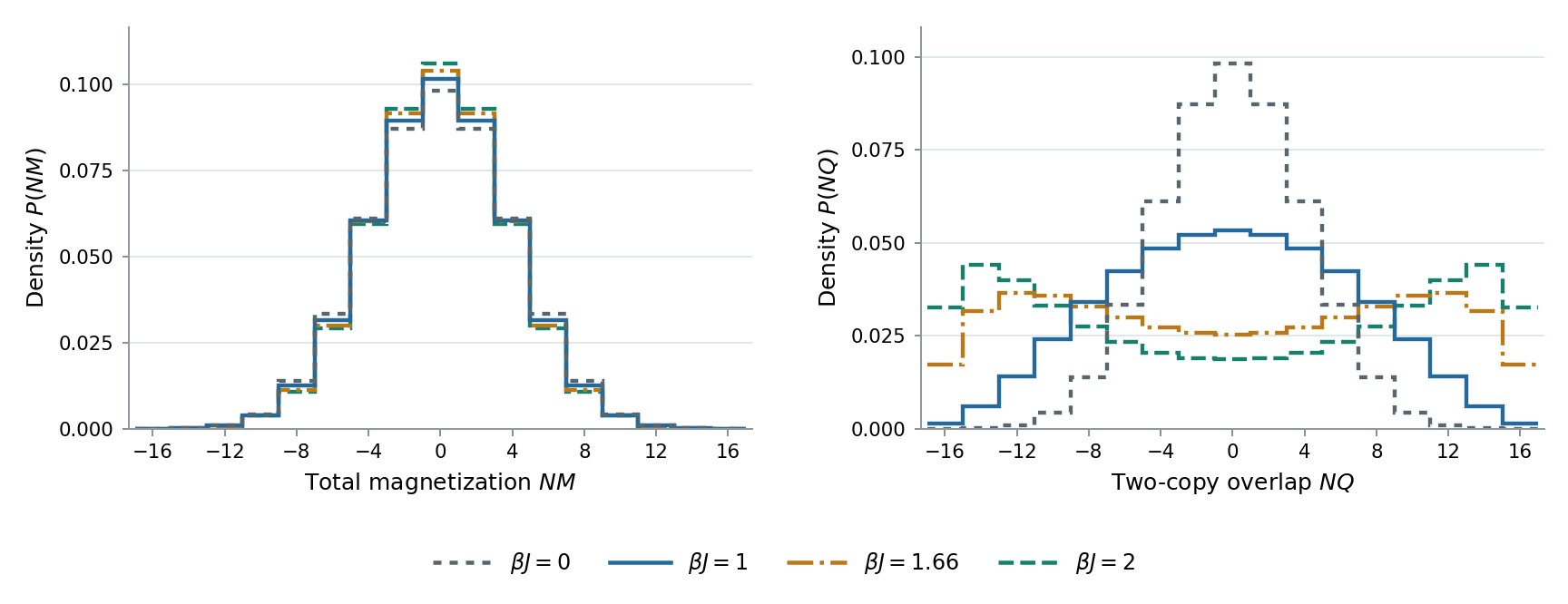}
 \caption{ Plots of $P(NM) $ and $P(NQ)$ in $N=16$ SK model at different temperatures. It is clear that as temperature drops, the mean magnetization remains peak at zero, but the variance $Q$ becomes more spread and approaching to a uniform probability distribution around possible values. The coupling constants in these plots are those defined in the SK model, using the formula in the caption of Figure~\ref{fig:SKbenchmarkcorr} to convert it into our convention if needed.
 }
 \label{fig:SKbmMQ}
\end{figure}

This physical intuition can be carried into canonical ensemble where we study we define fix temperature probability of each possible value of $Q_{\alpha \gamma}$. In practice, we can collect all possible values of $M_{\alpha}$ ($Q_{\alpha \gamma}$) by scanning over states $\alpha$ ($\alpha$ and $\gamma$), choose a binning of values of $M_\alpha$ ($Q_{\alpha \gamma}$), then each  choice $\alpha$ ($\alpha \gamma$) contributes to the bin containing the value $M_\alpha$ ($Q_{\alpha \gamma}$) a probability of Boltzmann factor $p_\alpha(\beta) =e^{-\beta E_\alpha}/Z$ ($p_\alpha(\beta)p_\gamma(\beta)$).
Therefore each sample gives a histogram. We can put together the histogram for each sample to get the histogram of the ensemble averaged quantities, where the vertical axis represents the probability of measuring the bin value of $M_\alpha$ or $Q_{\alpha \gamma}$, namely $P(M)$ and $P(Q)$. 
Then the physics explained in the previous paragraph can be shown in Figure~\ref{fig:SKbmMQ}. We observe that as temperature is lowered, the mean value $M_\a$ remains concentrated around zero, while $Q_{\alpha \gamma}$ expands wider and wider.\footnote{For convenience of latter comparison with the dc-SYK model at $d=3$, we have chosen the notation of SK model as \eqref{eq:3.60}. Hence the RSB transition temperature is shifted to $1/(2\sqrt{6})$ with $\mJ=1$ and \eqref{eq:3.68}.}

\subsection{Valley overlaps of spin configurations in dcSYK model}

We can directly apply the above analysis in the SK model into our dcSYK model. The immediate step to start with is to notice that there are $d$ set of spin basis in our model, so we extend $m_{\alpha i} $ to one for each color $m^a_{\alpha i} $. However, there is a crucial difference, our dcSYK model is fully quantum. Therefore we need to extend the classical treatment so that $m_{\alpha i} $ is the quantum expectation value of some operators. The natural choice of this operator to construct the order parameter is the spin $\chi^a_i$ in our construction. There is a choice of which value of $a$ to use. Let us define

\be
m^a_{\alpha i} \equiv \langle \chi^a_i \rangle_\alpha 
= p_\alpha(\beta)\langle \alpha|\chi_i^a|\alpha \rangle
\,,\label{mispindc}
\ee
where $p_\a(\b)$ is the Boltzman weight, and this is simply the analogue of the classical analysis in~\cite{PhysRevLett.43.1754,Parisi:1983dx}. 
With this definition, we would like to investigate the analogous 
\be
M^a_\alpha \equiv \frac{1}{N}\sum_{s=1}^N m^a_{\alpha i}\,,\qquad Q^a_{\alpha \gamma}\equiv \frac{1}{N}\sum_{s=1}^N m^a_{\alpha i} m^a_{\gamma i}\ .\label{MqdcSYK}
\ee
Next we try to study the probability distribution of these quantities. To achieve the goal, we again consider all possible values of $M^a_\alpha$ and $Q^a_{\alpha \gamma}$ and make histograms of the probability of taking all possible values of them respectively.

\begin{figure}
    \centering
    \includegraphics[width=1\linewidth]{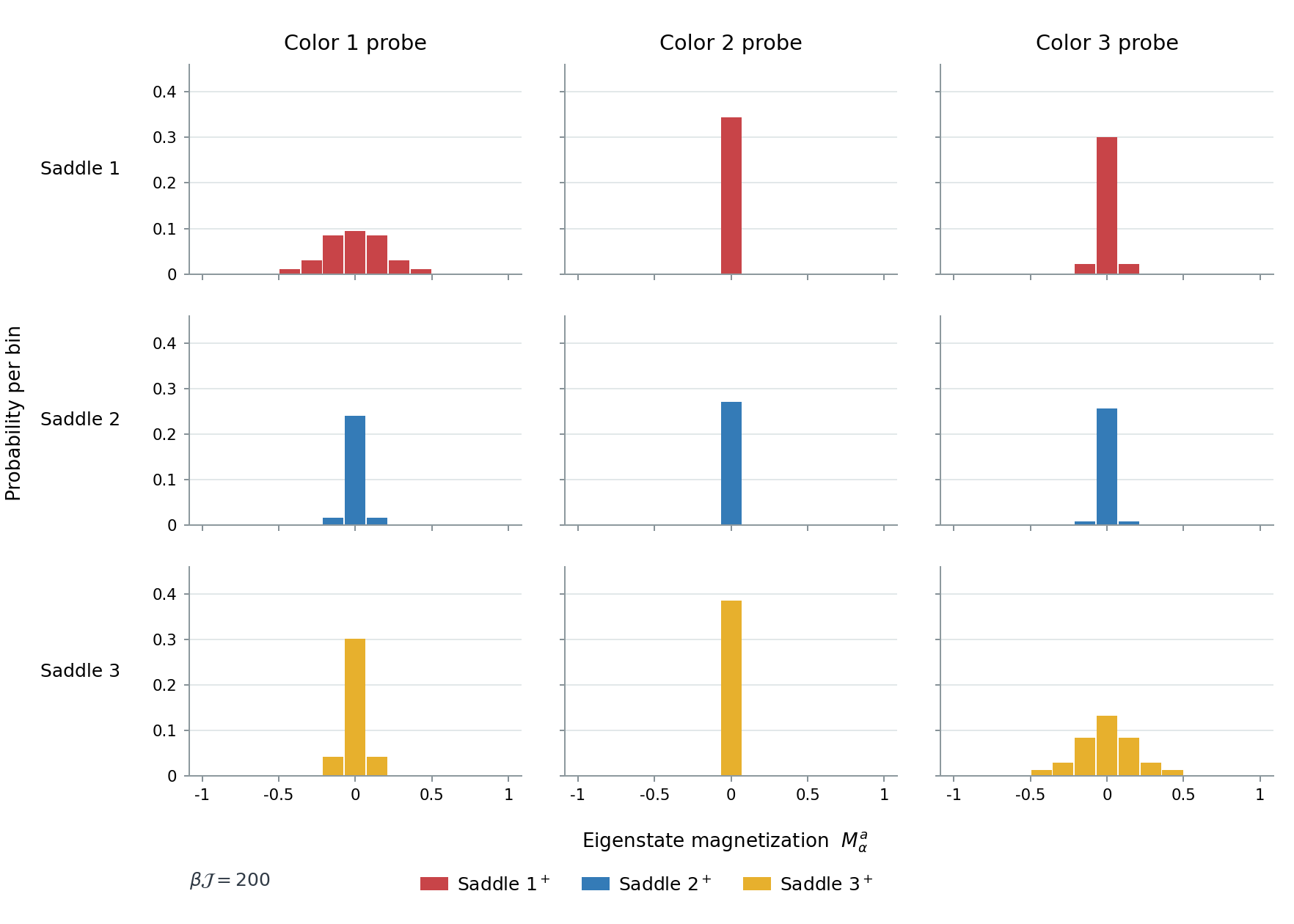}
    \caption{Mean magnetization $M^a_\alpha$ at $N=14$, $p=2$, $\beta\mathcal J=200$. Each column represents measurements using spin operators in a given color $a=1,2,3$. Each row represents contributions from the 3 saddle directions. The staggered parity $T\chi_s^2T^{-1}=-\chi_s^2$ forces every local expectation of spins in color 2, i.e. $m^{a=2}_{\alpha i}$ to vanish in this basis, giving unit probability at exactly zero in the middle column.}
    \label{fig:resolvedrepmean}
\end{figure}

\begin{figure}
    \centering
    \includegraphics[width=1\linewidth]{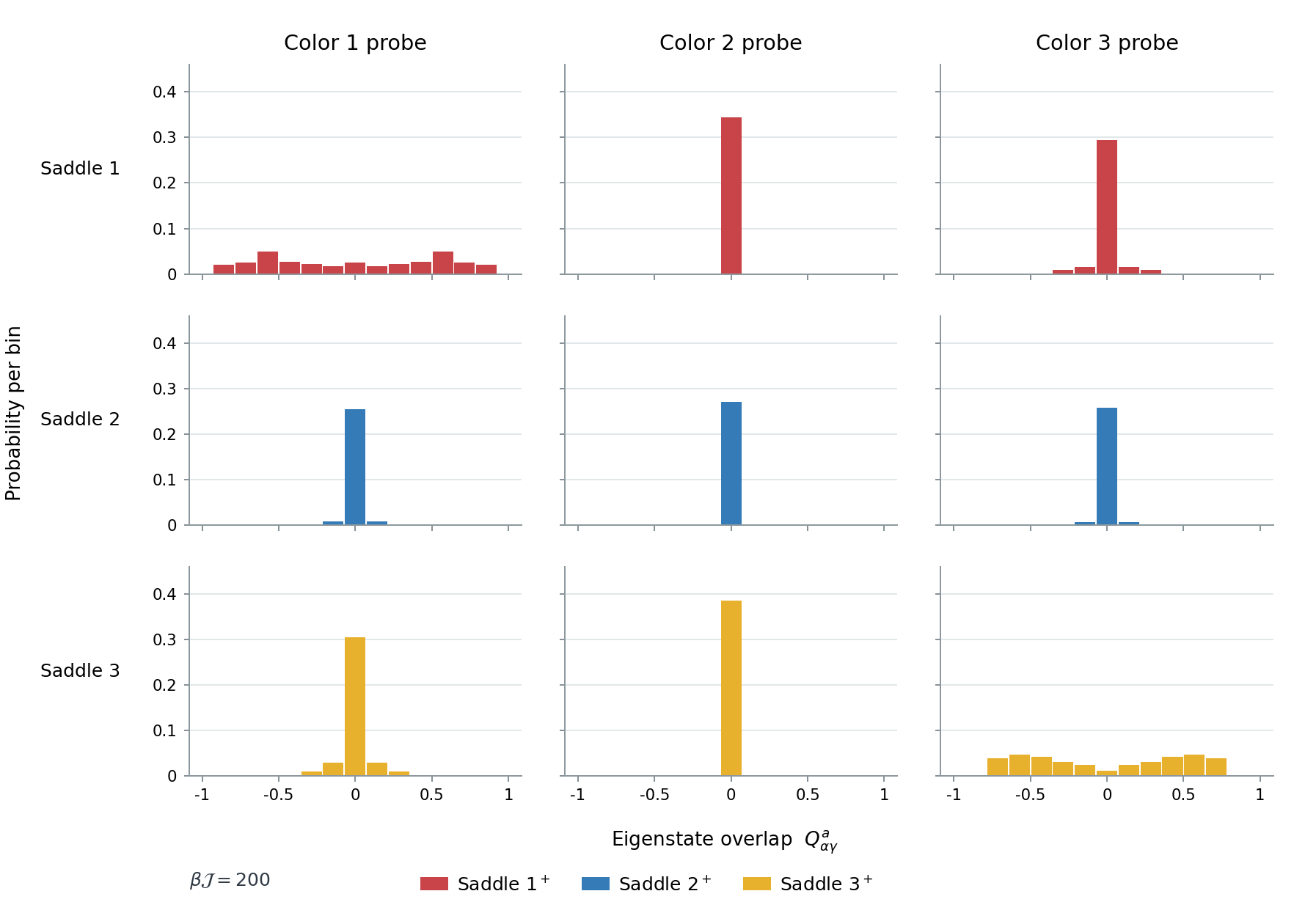}
    \caption{The magnetization overlap order parameter $Q^a_{\alpha\gamma}$. The parameters and the arrangement of subfigures are the same as in Figure~\ref{fig:resolvedrepmean}. It is clear that using appropriate operators explicitly proves the low energy RSB behavior in the corresponding dominant sector.}
    \label{fig:resolvedrepoverlap}
\end{figure}

\subsubsection{Models at \texorpdfstring{$N=4k$}{}  }

As discussed in Appendix~\ref{sec:symmetry}, at $N=4k$, energy eigenstates are labeled by eigenvalues of $P,Q_S,T$, namely $|E,\pi,s,t\rangle $. Since there are no other conserved operators relate the different symmetry sectors, the energy eigenvalues in different sectors are independent and we do not expect any degeneracies unless there are other accidental symmetries. Given this, in any state $|E_i, \pi,s,t\rangle$ the expectation value~\eqref{mispindc} satisfies
\begin{align}
m^a_{\{\alpha,\pi,s,t\} i} &\equiv \langle  \alpha,\pi,s,t |\chi^a_i |\alpha,\pi,s,t \rangle=\langle  \alpha,\pi,s,t | Q_S^\dagger Q_S \chi^a_i Q_S^\dagger Q_S |\alpha,\pi,s,t \rangle \nn\\
& = s^2 \langle  \alpha,\pi,s,t | Q_S \chi^a_i Q_S^\dagger |\alpha,\pi,s,t  \rangle=\langle \alpha,\pi,s,t |  Q_S \chi^a_i Q_S^\dagger |\alpha,\pi,s,t \rangle \nn\\
& =-\langle  \alpha,\pi,s,t |  \chi^a_i |\alpha,\pi,s,t  \rangle_i=-m^a_{\{\alpha,\pi,s,t\} i}\, \label{eq:6.5}
\end{align}
where in the second line $Q_S$ acts on the state, and in the last line $Q_S$ on $\chi_i^a$ by \eqref{eq:sySAB}. This leads to $m^a_{\{\alpha,\pi,s,t\} i}\equiv 0$. Therefore the analogous diagnosis in SK model does not apply to the 
$N=4k$ dcSYK model. We propose a different diagnosis for this case and test it in Section~\ref{sec:diag2} and~\ref{sec:diag2dcsyk}.

\subsubsection{Models at \texorpdfstring{$N=4k+2$}{}  }
On the other hand, at $N=4k+2$, we can choose to label the energy eigenstates as $|E,\pi,t\rangle $, and due to the extra conserved operator $Q_S$ anticommuting with $T$, there is another state with opposite $T$-charge, i.e. $|E,\pi,-t\rangle \equiv Q_S |E,\pi,t\rangle $ with the same energy. Therefore at $N=4k+2$ we expect the spectrum to have an exact 2-fold degeneracy $|E,\pi, \pm t\rangle$.
Since $Q_S |E,\pi, \pm t\rangle =|E,\pi, \mp t\rangle$, a similar computation as above only leads to $m^a_{\{\alpha,\pi,+\} i}=-m^a_{\{\alpha,\pi,-\} i}$, and hence we can use the probability of $M^a_\alpha$ and $Q^a_{\alpha \gamma}$, as shown in Figure~\ref{fig:resolvedrepmean} and Figure~\ref{fig:resolvedrepoverlap} to diagnose valley overlaps as in the SK benchmark in Figure~\ref{fig:SKbmMQ}.\footnote{Here is a subtlety about bases choice. If we choose to label the energy eigenstates as $\ket{E,\pi,s}$, symmetry $T$ will give 2-fold energy degeneracy for $\ket{E,\pi,\pm s}$, which are linear combinations of $\ket{E,\pi,\pm t}$. However, using such bases will lead to $m^a_{\{\a,\pi,s\}i}=-m^a_{\{\a,\pi,s\}i}=0$ following from \eqref{eq:6.5}, and the direct generalization of the SK treatment will fail. Indeed, such valley overlap order parameters for spin glass are highly bases dependent.}

In each of the column, we use $\chi^a_i$ for different $a$ as the operators in the definition of~\eqref{defmq}. In each row, we consider contributions to~\eqref{defmq} from states closer to the different saddles, which are defined to be within the $\pm \frac{\pi}{3}$ angle of the $a^+$ axis in the $(X_D,Y_D)$ plot. 

In Figure~\ref{fig:resolvedrepoverlap} we observe that at low temperatures, there is a clear spreading of the probability distribution of $Q^a$ when probing sector $a$, although there is no comparable spreading of the distribution of $M^a$ as shown in Figure~\ref{fig:resolvedrepmean}. This is a strong hint that at low temperature we can always find a good operator that probe the RSB behavior, although which operator is the best depends on the color symmetry SSB pattern, i.e. which color sector dominant over the ensemble after SSB.  

In particular, notice that the staggered parity $T\chi_s^2T^{-1}=-\chi_s^2$ forces every local expectation of spins in color 2, i.e. $m^{a=2}_{\alpha i}$ to vanish in this basis, this would then lead all quantities, including both $M^2_{\a}$ and $Q^2_{\a\gamma}$, to vanish identically. This is indeed observed in both Figure~\ref{fig:resolvedrepmean} and Figure~\ref{fig:resolvedrepoverlap} where all histograms in the middle column have probability support only in the bin containing zero.

\begin{figure}
    \centering
    \begin{subfigure}{0.49\textwidth}
     \includegraphics[width=0.95\linewidth]{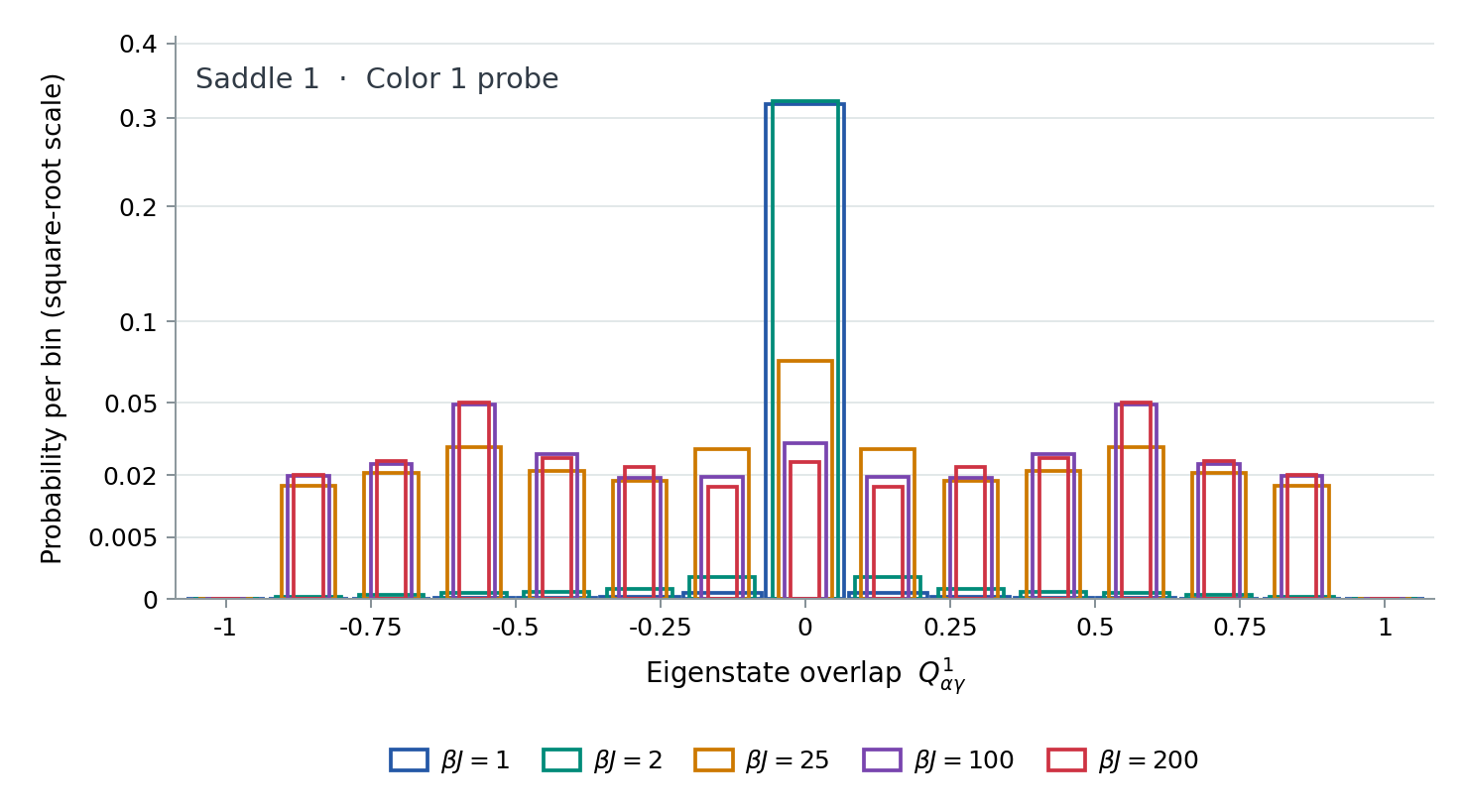}
       \caption{}
    \end{subfigure}
    \hfill 
    \begin{subfigure}{.49\textwidth}
     \includegraphics[width=0.95\linewidth]{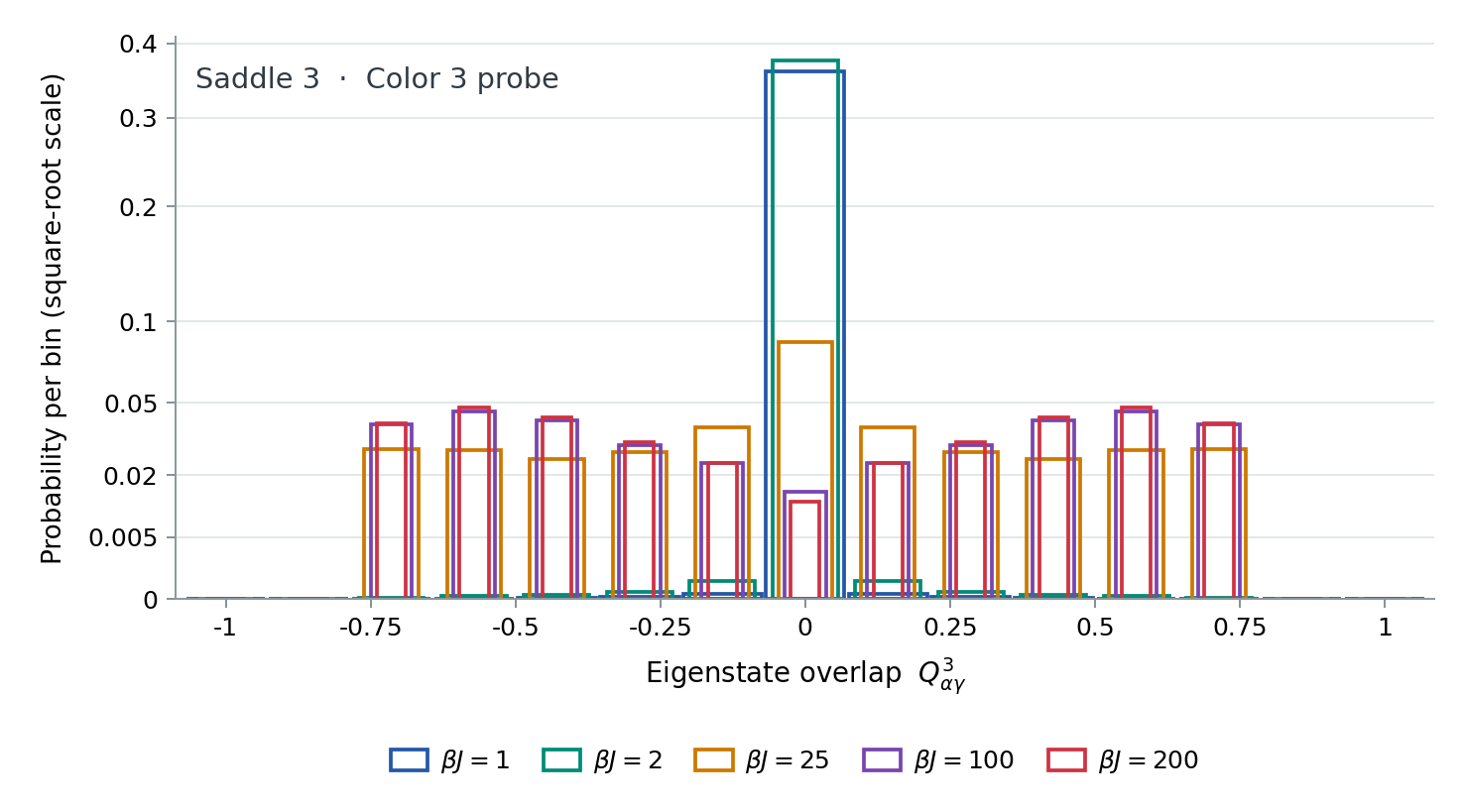}
       \caption{}
    \end{subfigure}
    \caption{(a) Distribution of the magnetization overlap $Q^1_{\a\g}$ from the states close to saddle 1. (b) Distribution of the magnetization overlap  $Q^3_{\a\g}$ from the states close to saddle 3. The parameters except the temperature are the same as in Figure \ref{fig:resolvedrepmean}. Different color bins are for different temperatures, and have different spread ranges. Crossover region of the RSB transition ranges from $\beta_{\text {onset}} J\sim O(1)$ to $\beta_{\text {sat}} J\sim O(100)$.}
    \label{fig:overlaptransition}
\end{figure}

Note that there is a large crossover regime in $\beta J$ starting from where the distribution of magnetization overlap order parameter $Q^a_{\a\g}$ starts to spread out of the central bin at $\beta_{\text {onset}}J\sim O(1)$ to where the distribution becomes more or less flat at $\beta_{\text{sat}}J\sim O(100)$. This is illustrated in Figure~\ref{fig:overlaptransition}. The $\beta_{\text {onset}}J$ is compatible with the theoretical spin glass transition temperature for SK model at $\b \mJ =2\sqrt{6}\app4.9$ (in our notation), and the numeric deviation is due to the finite $N$ effect.\footnote{One thing to know is that at $d=3$, $p=2$, the theoretical SSB critical temperature $\b_c\mJ\app 9.38$ is {\it lower} than the SK spin glass transition temperature. We think this is due to the large $p$ analysis not quite applicable to $p=2$ and a correction is required. It could be either the new SSB transition occurs at a higher temperature than the spin glass transition or a co-exist phase, which is left for a future investigation. }

\subsection{Diagnose 2: spin correlators and their Parasi order parameter}\label{sec:diag2}

In our model, it turns out that due to symmetry argument presented in section~\ref{sec:symmetry}, the most straightforward extension of the magnetization of the SK analysis to the expectation value of some operator fails as such expectation value vanishes by symmetry argument. 

To deal with this issue, we need to consider different order parameters to diagnose the spin glass phase. We will generalize the single site spin $\chi_i^a$ to a two-site spin correlation $\chi_i^a\chi_j^a$ with $i\neq j$ and compute its expectation value in each energy eigenstate to examine the valley overlaps. 

We should expect its behavior is similar to the single-site order parameters in the SK model. In the paramagnetic phase in high temperatures, in a typical state, each site has almost independent choice of up and down of the spin and flipping a spin gives negligible change of the energy. Therefore, both the single-site and two-site expectation values are close to zero. In the spin glass phase in low temperatures, there are many inequivalent valleys labeled by low energy eigenstates $\a$. In this case, the spin at two sites are strongly correlated in each valley, and their correlation strength should highly depend on the choice of the pair of sites $i$ and $j$. This is similar to the single-site case where the the local magnetization at each $i$ is nonzero but varies along $i$. However, for any pair of sites, the correlation of the two spins being aligned (i.e. up-up and down-down) and anti-aligned (i.e. up-down and down-up) should have roughly equal probability. Therefore, averaging over all sites $i\neq j$, we should expect zero mean. This is analogous to the zero mean magnetization over all sites in the single-site order parameter. On the other hand, the fluctuation or variance among different site choices should be nonzero. This is essentially the same physical description for the single-site order parameters.

To be concrete, we define the following order parameters of spin correlation 
\begin{align} 
&m^{(2),a}_{\a,ij}\equiv\avg{\chi^a_i\chi^a_j}_\a=p(\a)\avg{\a|\chi^a_i\chi^a_j|\a} \\
M^{(2),a}_{\a}\equiv &\f{2}{N(N-1)}\sum_{i<j}m^{(2),a}_{\a,ij},\quad Q^{(2),a}_{\a\gamma}\equiv \f{2}{N(N-1)}\sum_{i<j}m^{(2),a}_{\a,ij}m^{(2),a}_{\gamma,ij}\ .
\end{align}
One can directly follow the same treatment as before to check the distribution of $M^{(2),a}_{\a}$ and $Q^{(2),a}_{\a\g}$. For a better visualization as the temperature drops, we will consider a pair of simpler order parameters by summing over all $\a$ and $\g$
\begin{align}
m_a^2=\sum_{\a}M^{(2),a}_{\a}, \quad \bar Q^2_a=\sum_{\a,\g} Q^{(2),a}_{\a\g}=\f{2}{N(N-1)}\sum_{i<j}\left(\sum_\a m^{(2),a}_{\a,ij}\right)^2\,,\label{defmq}
\end{align}
where $\bar Q^2_a$ is the averaged valley overlap analogous to the Parisi's order parameter~\cite{Parisi:1983dx}. We can also consider the total order parameter for all colors
\be 
m^2=\sum_a m_a^2,\quad \bar Q^2 =\sum_a \bar Q^2_a\ .
\ee

\begin{figure}
    \centering
    \includegraphics[width=0.95\linewidth]{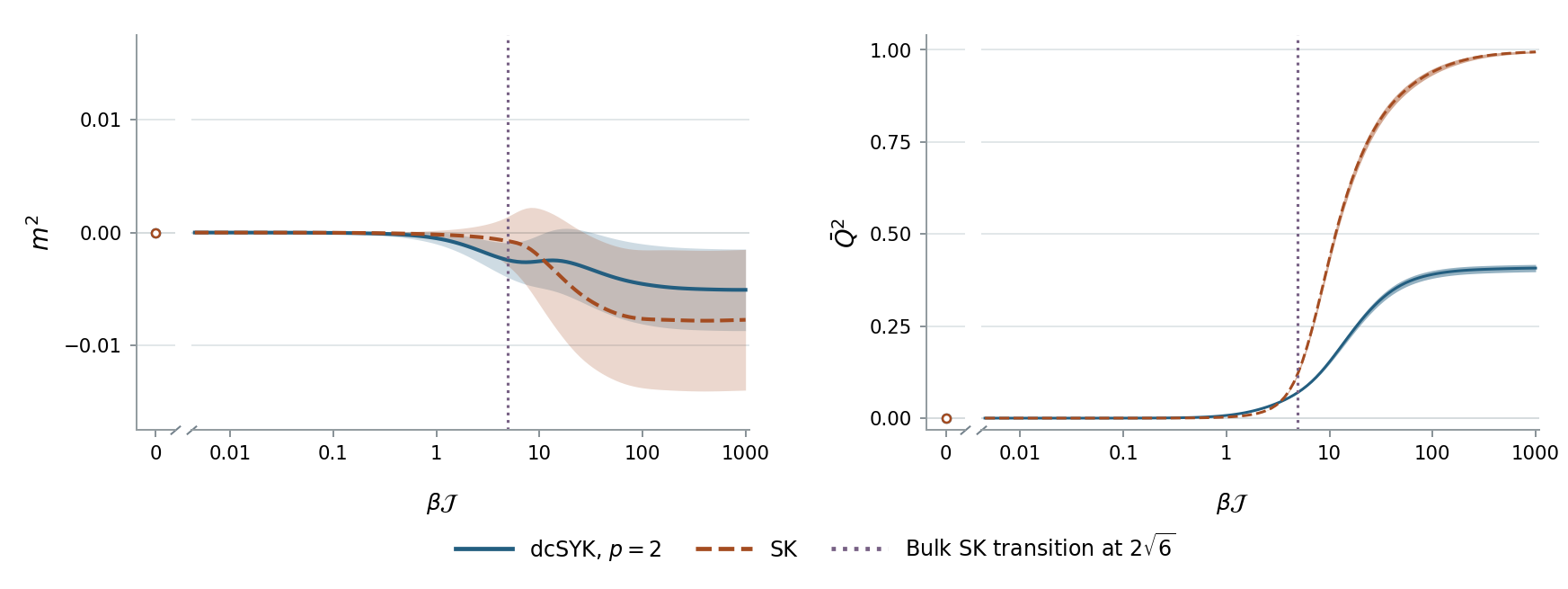}
    \caption{SK benchmark for the spin correlators $m^2$ (left) and the Parisi order parameter $\bar Q^2$ (right). The curves are from averaging over 200 samples for both the dcSYK model at $d=3$, $p=2$, $N=16$ and the SK model at $N=16$ with Hamiltonian \eqref{eq:3.60}. The shaded regions around each curve represents the standard error over the 200 samples (they are almost invisible for $\bar Q^2$). Furthermore, to facilitate comparison, we normalize the SK couplings to have the same variance as those of a single color in the dcSYK Hamiltonian, namely
$\mathbb E[K_{ij}^2]
=\frac{J^2}{d\binom N2}
=\frac{\mathcal J^2}{8d(N-1)}$
, where \(\mathcal J=4J/\sqrt N\). With this convention, the conventional SK inverse temperature is related to the horizontal axis by
$\beta J_{\rm SK}
=\frac{\beta\mathcal J}{2\sqrt6}\sqrt{\frac{N}{N-1}}$.
The vertical dotted line marks the SK spin-glass transition in the thermodynamic limit $N\to \infty$ measured by $\beta\mathcal J$.}
    \label{fig:SKbenchmarkcorr}
\end{figure}

As a benchmark, we plot $m^2$ and $\bar Q^2$ for the SK model in Figure~\ref{fig:SKbenchmarkcorr} at $N=16$, $p=2$ and $d=3$. To directly compare with the later computation for dcSYK model we have used the notation \eqref{eq:3.60} for the SK model. The typical behavior of RSB diagnosed by our order parameters with a nonzero $\bar Q^2$ with a small $m^2$ close to zero below the RSB temperature $T=\mJ/(\sqrt{2d}p)$.

\subsection{Spin correlators and their Parasi order parameter in dcSYK model}\label{sec:diag2dcsyk}

\begin{figure}
    \centering
    \includegraphics[width=0.95\linewidth]{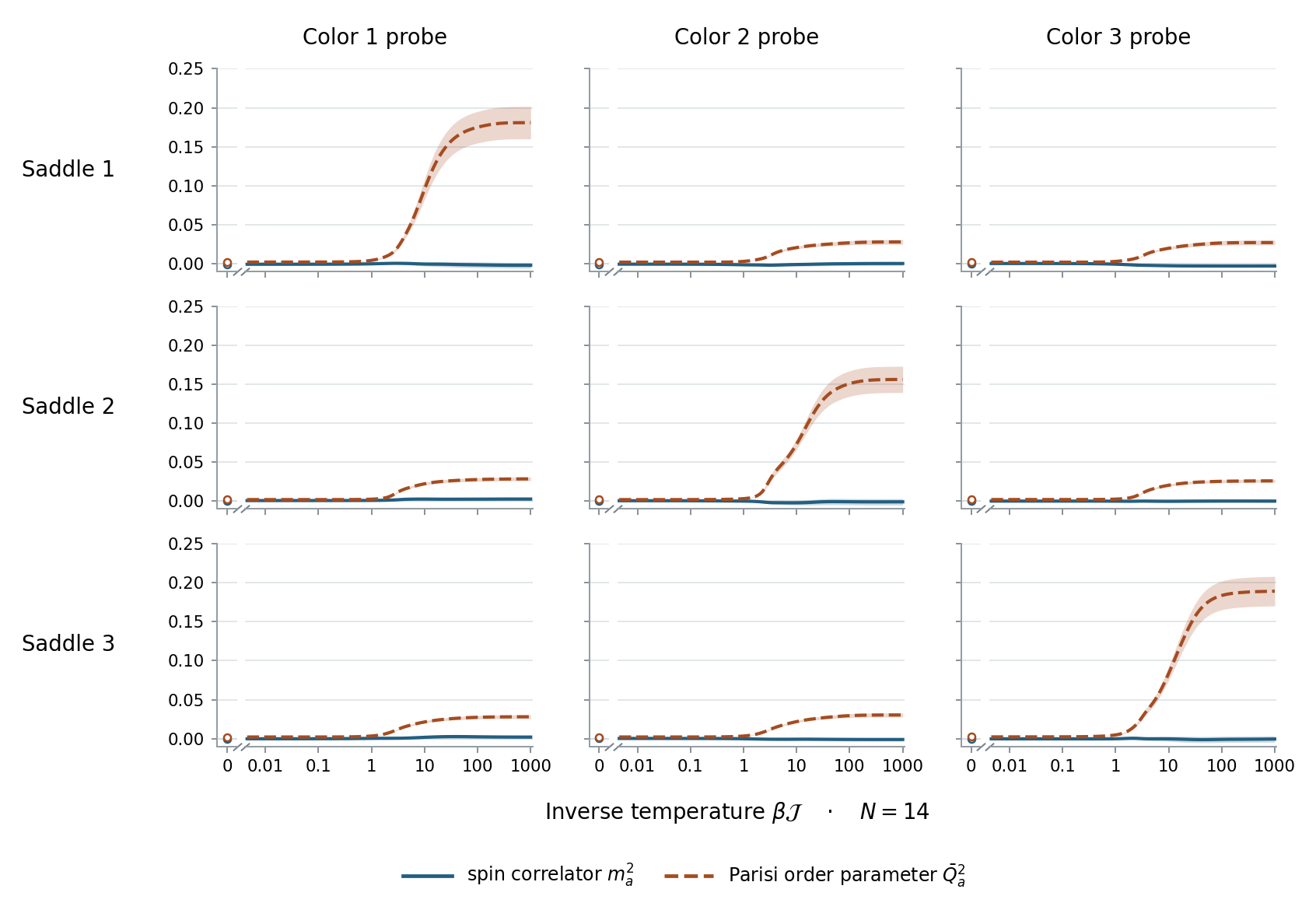}
    \caption{The spin correlators and their Parasi order parameters for different colors and from the states near different saddles for $N=14$, $p=2$, $d=3$. Over 100 samples, the solid or dashed curves are averaged values and the shaded regions marking out the standard error. }
    \label{fig:N_14_spin_corelators}
\end{figure}

We apply the above definition of spin correlations to the $N=14$ theory and get the results presented in Figure~\ref{fig:N_14_spin_corelators}. There is a clear signature of RSB. Comparing this results with the $N=14$ valley overlap statistics in Figure \ref{fig:resolvedrepmean}, \ref{fig:resolvedrepoverlap}, and \ref{fig:overlaptransition}, we see a well consistent result: the spin correlators and their Parasi order parameters for each color can only probe the RSB in the same color sector, which gives a useful benchmark and support our diagnosis. Furthermore, from Figure~\ref{fig:N_14_spin_corelators}, the onset of RSB, where the $\bar Q_a^2$ curve starts to deviate from zero, is around $\beta_{\text{onset}} J \sim O(1)$ and  the $\bar Q_a^2$ curve turns into a plateau at around $\beta_{\text{sat}} J \sim O(100)$. The region between $\beta_{\text{onset}} J$ and $\beta_{\text{sat}} J$ is perfectly consistent with the spread of the statistics in the magnetization overlap as shown in Figure~\ref{fig:overlaptransition}. 
This provides another evidence that the spin correlator could be use to detect the same RSB transition.

\begin{figure}
    \centering
    \includegraphics[width=0.95\linewidth]{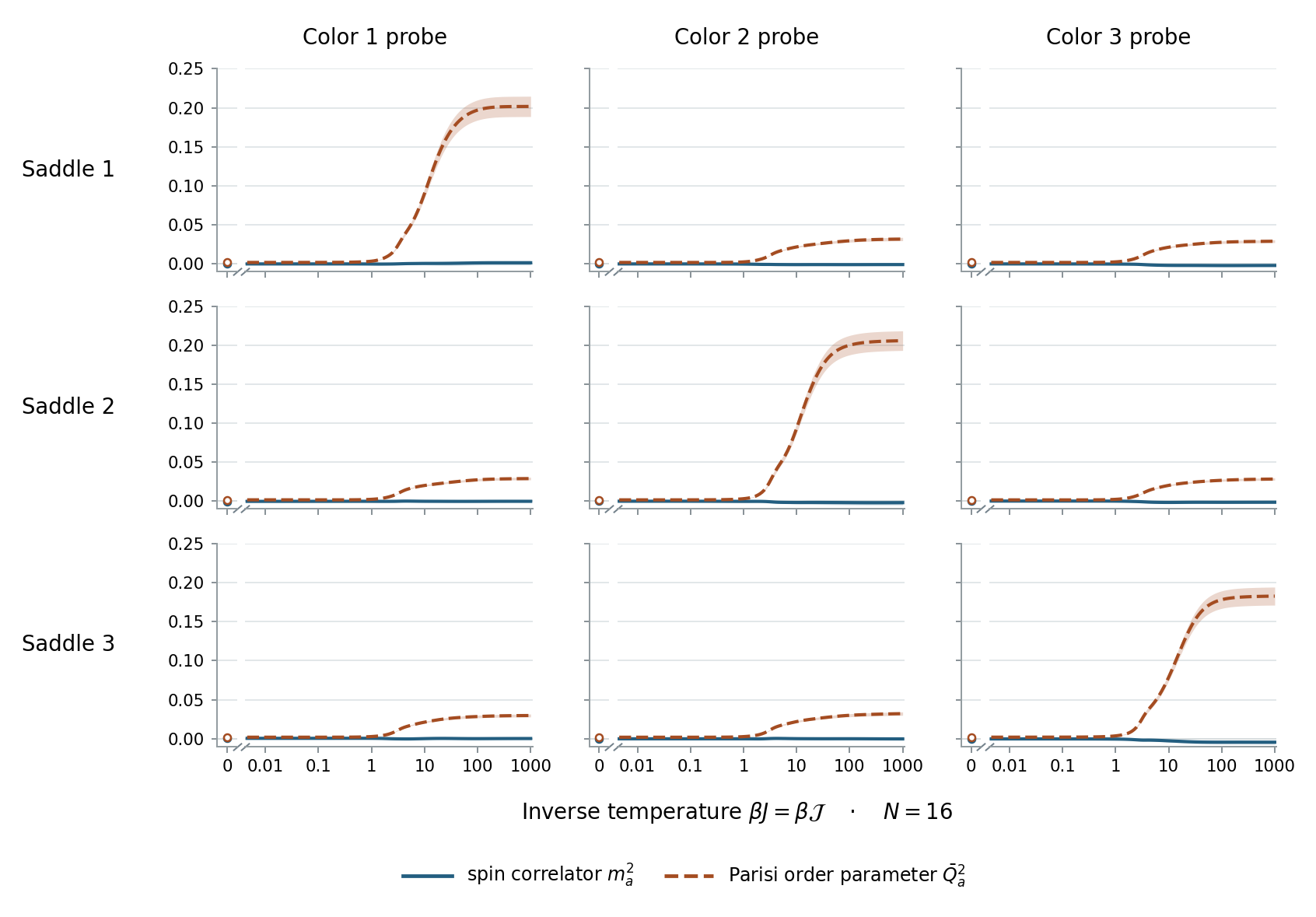}
    \caption{The spin correlators and the variances probed by different color operators and from states around different saddles for $N=16$. }
    \label{fig:N_16_spin_corelators}
\end{figure}

With this result, we proceed to apply this diagnosis to the $N=16$ theory, the results are  presented in Figure~\ref{fig:N_16_spin_corelators} where similar behaviors as in the $N=14$ theory are observed. This then indicates that a similar RSB should also appear in the $N=4k$ theory where the original replica overlap computation is not possible due to symmetry constraints. 

\section{Conclusion and Discussions} \label{sec:conclusion}
In this work we developed a top-down approach to the low-energy description of the $d$-commuting SYK model, starting from its $G$-$\Sigma$ collective-field representation of the annealed disorder average. 
We showed that in the double-scaled limit the fermionic path integral reduces to a Liouville-like theory of $d$ coupled chord fields $J_{a}$ with kinetic kernel $K_{ab}=1-\delta_{ab}$ and potential $\sum_{a}e^{J_{a}}$. 
This places the effective action previously written down from chord-diagram counting on collective-field footing.

Solving the saddle-point equations, we mapped out the phase structure of the model. Besides the homogeneous saddle, the equations admit two inhomogeneous saddles emerging at a branching temperature $\b_0$. By comparing their free energies, we find that one inhomogeneous saddle is always sub-dominant and the other will dominate over the homogeneous saddle at a critical temperature $\b_c\geq \b_0$. Below the critical temperature, the permutation symmetry $S_d$ is spontaneously broken to $S_{d-1}$, and we call the dominant inhomogeneous saddle as SSB saddle. The coset space $S_d/S_{d-1}$ implies that there are $d$ SSB saddles with equal free energy but different preferred spin color. At $d=2$, there is only one inhomogeneous saddle and the phase transition is second-order with $\b_0=\b_c$; for $d\geq 3$, the phase transition is first-order. The critical temperature $\b_c$ depends on $d$, e.g. $\b_c\app5.53$ for $d=2$, $\b_c\app9.38$ for $d=3$, and $\b_c\app29.80$ for $d=9$, and has a large-$d$ asymptotics $\beta_{c}\ra \frac{27}{8}d$. For $3\leq d\leq 8$, at a lower temperature $\b_*$, the sub-dominant saddle will cross the homogeneous saddle and make the latter locally unstable. On the other hand, $\b_*$ does not exist for $d\geq 9$ and the homogeneous saddle is always locally stable. This is consistent with the 1-loop analysis in our previous work \cite{Gao:2024lve}.

We then analyzed quadratic fluctuations around the SSB saddle and argued that it is one-loop stable for $\b>\b_c$. The quadratic fluctuations also lead to nontrivial quantum chaotic dynamics for both the homogeneous saddle and the SSB saddle. We showed that the Lyapunov exponent of the homogeneous saddle is $\lambda_{L}=2\pi v/\beta$ with $v\ra 1$ for large $\b$, which is the same as the large $p$ SYK model, and the Lyapunov exponent of the SSB saddle decays in a Gaussian form as temperature drops. This implies that the homogeneous phase of dcSYK model is holographic, at least as holographic as large $p$ SYK model. The SSB phase is non-holographic in the conventional sense but still quantum chaotic and fast-scrambling. The Lyapunov exponent is indeed an indicator for the phase transition: it is continuous at $\b_c$ for $d=2$ but has finite jump for $d\geq 3$.

We uncovered the microscopic description for the SSB saddle. Using charges $D_a$ whose expectation value $\tilde D_a$ probes SSB, we numerically showed that the low energy eigenstates mostly have one $\tilde D_a$ greater than the other two $\tilde  D_{a'}$ ($a'\neq a$) in $d=3$ for microcanonical ensembles. Scanning over random samples of the Hamiltonian, these low energy eigenstates are evenly distributed along three SSB directions. We also showed consistent distribution for canonical ensembles. With linear combinations \eqref{eq:ddcoord}, we found a two-dimensional order parameter $(X_D,Y_D)$ for SSB. This means that the inhomogeneous correlation function of the SSB saddle well captures the dynamics of each low energy eigenstate up to fluctuations due to the random coupling in the Hamiltonian. Moreover, we showed that each of the lowest few energy-eigenstates is almost aligned with one base vector in the $\chi^{a,i}$ spin basis that have definite $S$-parity for a fixed preferred color $a$. 
This means that they resemble closely the classical spin states up $\Z_2$ superpositions.
Then we concluded that the SSB saddle is well described by an effective Hamiltonian of commuting SYK model, or $p$-spin SK model.

As temperature is reduced to $O(1/p)$, we showed that the SSB phase will undergo a further phase transition to spin glass. We first argued that the anneal free energy of the SSB saddle fails at $\b_{sg}\sim O(p)$. Then we numerically show that the Parisi order parameter of dcSYK model in low temperature is nontrivial and qualitatively the same as a $p$-spin SK model. This phase transition is quite natural as the low temperature limit of the SSB is effectively a $p$-spin SK model. With the SSB ansatz, we further showed that the replica free energy of dcSYK is exactly the same as the $p$-spin SK model and gave a consistent critical temperature $\b_{sg}$ for replica symmetry breaking.

In \cite{Gao:2024lve} and this work, we show that adding more mutually non-commuting copies will enlarge the holography phase by decreasing the critical temperature $\b_c$. Therefore, realizing small $d$ (e.g. $d=2$) dcSYK on a quantum platform will only requires two or three types of couplings of qubit and will put the simulation of holography and traversable wormhole on a practical and solid ground. It would be nice to see the phase transition from holography to spin glass through a spontaneous symmetry breaking in a real experiment soon.

\acknowledgments
We thank Tadashi Takayanagi for interesting discussion. The work of PG is supported by the Fundamental Research Funds for the Central Universities and NSFC NO. 12605133. The work of HL and CP is supported by NSFC
NO. 12675092, 12175237, 12447108, the work of CP are also supported in part by NSFC NO. 
12247103 and the Fundamental Research Funds for the Central Universities.
\appendix

\section{The sub-dominant saddle near \texorpdfstring{$\beta_{*}$}{} for \texorpdfstring{$2\leq d\leq 8$}{}} \label{app:A}
\subsection{\texorpdfstring{$3\leq d\leq 8$}{}}\label{ss:subdom}

\begin{figure} 
    \centering
    \includegraphics[width=0.62\textwidth]{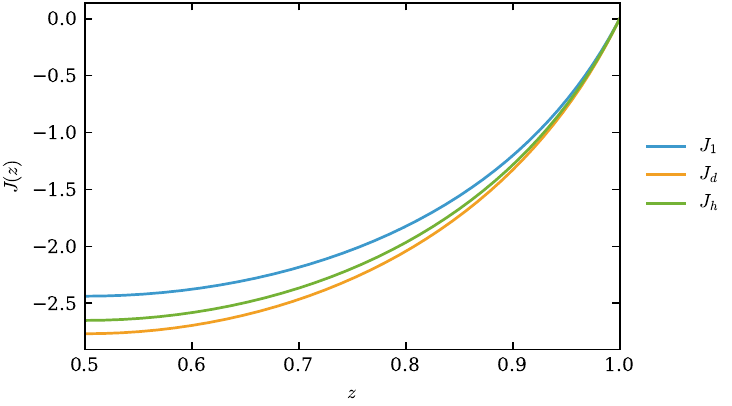}
    \caption{The sub-dominant saddle ($J_{1}$, $J_{d}$) and the homogeneous saddle ($J_{h}$) at $d=3$, $\beta=12$. $J_{h}$ curve plots the analytic homogeneous solution \eqref{eq:Jh}, while $J_{1}$ and $J_{d}$ curves plot the exact numerical solution. }
    \label{fig2}
\end{figure}

Near $\beta=\beta_{*}$, the sub-dominant saddle is close to the homogeneous saddle, as shown in Figure \ref{fig2}. So we may understand it as perturbation around the known homogeneous solution.
It turns out we should expand around $J_{h}|_{\beta=\beta_{*}}\equiv J_{*}$ rather than $J_{h}$ itself. In this way we can have a small parameter $\epsilon$ given by:
\begin{equation}
    \beta^{2}=\beta_{*}^{2}(1+\epsilon)\label{eq:eps}
\end{equation}
Suppose $J_{a}=J_{*}+\epsilon j_{a}$. To the linear order in $\epsilon$, the equation of motion for $J_{a}$ becomes
\begin{equation}
    \partial_{z}^{2}j_{1}=\frac{2(d-1)\beta_{*}^{2}}{d}e^{J_{*}}(1+j_{d})
\end{equation}
\begin{equation}
    \partial_{z}^{2}j_{d}=\frac{2\beta_{*}^{2}}{d}e^{J_{*}}[(d-1)+j_{1}+(d-2)j_{d}]
\end{equation}
With linear superposition, these two equations can be diagonalized into
\begin{equation}
    \partial_{z}^{2}[j_{1}+(d-1)j_{d}]=2(d-1)\beta_{*}^{2}e^{J_{*}}+\frac{2(d-1)\beta_{*}^{2}}{d}e^{J_{*}}[j_{1}+(d-1)j_{d}]
\end{equation}
\begin{equation}
    \partial_{z}^{2}(j_{1}-j_{d})=-\frac{2\beta_{*}^{2}}{d}e^{J_{*}}(j_{1}-j_{d})
\end{equation}
One can identify the first equation as the perturbation of the homogeneous mode $J_{h}$. In fact if we set $J_{h}=J_{*}+\epsilon j_{h}$, it would satisfy $\partial_{\t}^{2}j_{h}=\frac{2(d-1)\beta_{*}^{2}}{d}e^{J_{*}}(1+j_{h})$, so $\frac{1}{d}[j_{1}+(d-1)j_{d}]=j_{h}$.
Another way to see this is to reorganize $J_{a}$ as
\begin{equation}
    J_{1}=J_{*}+\epsilon j_{1}=\l(J_{*}+\frac{\epsilon}{d}[j_{1}+(d-1)j_{d}]\r)+\frac{\epsilon(d-1)}{d}(j_{1}-j_{d})
\end{equation}
\begin{equation}
    J_{d}=J_{*}+\epsilon j_{d}=\l(J_{*}+\frac{\epsilon}{d}[j_{1}+(d-1)j_{d}]\r)-\frac{\epsilon}{d}(j_{1}-j_{d})
\end{equation}
Clearly, the contribution of the $[j_{1}+(d-1)j_{d}]$ mode is homogeneous, and inhomogeneity arises from the $(j_{1}-j_{d})$ mode.
We can fix $j_{h}$ as the derivative of $J_{*}$ with respect to $\beta$
\begin{align}\label{eq:jh}
    j_{h}=\frac{\beta_{*}}{2}\partial_{\beta}J_{h}|_{\beta=\beta_{*}}
\end{align}

Define a new coordinate
\begin{equation}
    x=\frac{\pi}{2}-\frac{\pi v_{*}}{2}(1-2z),\,\, \frac{\pi v_{*}}{\cos\frac{\pi v_{*}}{2}}=\sqrt{\frac{(d-1)\beta_{*}^{2}}{d}}
\label{eq:r-xvar}
\end{equation}
In terms of this variable, the boundary condition is
\begin{equation}
    j_{a}(x_{\pm})=0,\,\,x_{\pm}\equiv \frac{\pi }{2}(1\pm v_{*})
\end{equation}
The equation simplifies since
\begin{equation}
    \partial_{z}^{2}=\pi^{2}v^{2}_{*}\partial_{x}^{2},\,\,\frac{2\beta_{*}^2}{d}e^{J_{*}}=\frac{2}{d-1}\frac{\pi^{2}v^{2}_{*}}{\sin^{2}x}
\end{equation}
This leads to
\begin{equation}
    \partial_{x}^{2}(j_{1}-j_{d})=-\frac{2}{d-1}\frac{1}{\sin^{2}x}(j_{1}-j_{d})
\end{equation}
The general solution is given in terms of Legendre functions
\begin{equation}\label{eq:leg}
    j_{1}-j_{d}=C_{1}\sqrt{\sin x}P^{\frac{\mr{i}}{2}\sqrt{\frac{9-d}{d-1}}}_{-\frac{1}{2}}(\cos x)+C_{2}\sqrt{\sin x}Q^{\frac{\mr{i}}{2}\sqrt{\frac{9-d}{d-1}}}_{-\frac{1}{2}}(\cos x)
\end{equation}
Boundary conditions $(j_{1}-j_{d})(x_{\pm})=0$ lead to
\begin{equation}
    0=\sqrt{\cos\frac{\pi v_{*}}{2}}\Big[C_{1}P^{\frac{\mr{i}}{2}\sqrt{\frac{9-d}{d-1}}}_{-\frac{1}{2}}\Big(\mp\sin\frac{\pi v_{*}}{2}\Big)+C_{2}Q^{\frac{\mr{i}}{2}\sqrt{\frac{9-d}{d-1}}}_{-\frac{1}{2}}\Big(\mp\sin\frac{\pi v_{*}}{2}\Big)\Big]
\end{equation}
To have non-trivial solution we have a rather constraining condition for $\beta_{*}$
\begin{equation}\label{3.27}
    P^{\frac{\mr{i}}{2}\sqrt{\frac{9-d}{d-1}}}_{-\frac{1}{2}}\Big(\sin\frac{\pi v_{*}}{2}\Big)Q^{\frac{\mr{i}}{2}\sqrt{\frac{9-d}{d-1}}}_{-\frac{1}{2}}\Big(-\sin\frac{\pi v_{*}}{2}\Big)-P^{\frac{\mr{i}}{2}\sqrt{\frac{9-d}{d-1}}}_{-\frac{1}{2}}\Big(-\sin\frac{\pi v_{*}}{2}\Big)Q^{\frac{\mr{i}}{2}\sqrt{\frac{9-d}{d-1}}}_{-\frac{1}{2}}\Big(\sin\frac{\pi v_{*}}{2}\Big)=0
\end{equation}
The solution to this equation matches that of $\beta_{c,1-loop}$, the temperature found in \cite{Gao:2024lve} for which $1$-loop determinant around the homogeneous saddle diverges. 
The value of solutions for $2\leq d\leq 9$ is shown in  Table \ref{tab:r-zm}.
\begin{table}[ht]
\centering
\begin{tabular}{ccc}
\hline
$d$  & $v_{*}$ & $\beta_{*}$\\
\hline
2  & 0.6500431 & 5.528\\
3  & 0.8396084 & 12.96\\
4  & 0.9346007 & 33.06\\
5  & 0.9790882 & 104.7\\
6  & 0.9957544 & 513.9\\
7  & 0.9996742 & $6.6\times10^{3}$\\
8  & 0.9999987 & $1.7\times10^{6}$\\
9  &  --- & $\infty$\\
\hline
\end{tabular}
\caption{Bifurcation point at which the sub-dominant saddle merges with the homogeneous one. For each $d\leq8$ the threshold $v_{*}$ is the lowest root of the quantization condition \eqref{3.27}, and $\beta_{*}$ follows from \eqref{eq:r-xvar}. These values match the temperature $\beta_{c,\mr{1-loop}}$ at which the one-loop determinant around the homogeneous saddle diverges \cite{Gao:2024lve}, and for $d=2,3$ the bifurcation points located numerically in Figure~\ref{fig:d2} and \ref{fig1}. At the marginal dimension $d=9$ the threshold is reached only as $v\to1$, i.e. at $\beta=\infty$; for $d\geq9$ no out-of-$J_{h}$ bifurcation occurs at finite $\beta$ (Section~\ref{ss:quasiint}).}
\label{tab:r-zm}
\end{table}

\begin{figure} 
    \centering
    \includegraphics[width=0.95\textwidth]{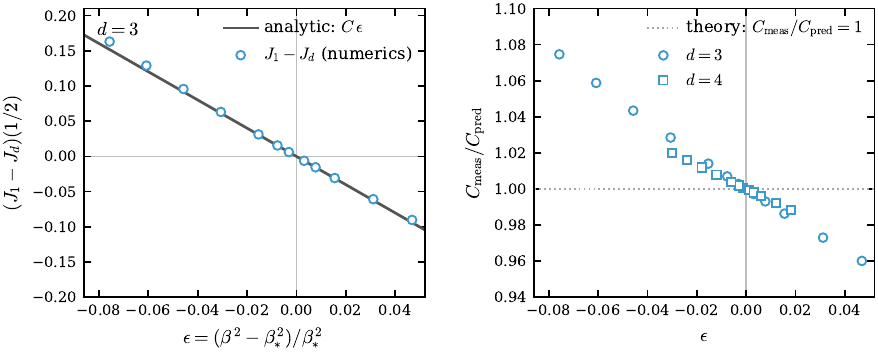}
    \caption{The amplitude of the inhomogeneous mode near the bifurcation. Left: the numerical $(J_{1}-J_{d})(1/2)$ of the sub-dominant saddle at $d=3$ (circles) against the parameter-free prediction $C\epsilon$ (solid line), where $\epsilon\equiv(\beta^{2}-\beta_{*}^{2})/\beta_{*}^{2}$ is the small parameter introduced in \eqref{eq:eps} (negative below $\beta_{*}$) and $C$ is evaluated from \eqref{3.30} with the zero mode normalized to $\xi(1/2)=1$ ($C\simeq-2.005$ at $d=3$ and $C\simeq-0.861$ at $d=4$). Right: the ratio of the measured amplitude to the prediction for $d=3$ (circles) and $d=4$ (squares). It approaches unity as $\epsilon\to0$ in both cases, confirming the second-order prediction with no fitted parameter; the residual at finite $\epsilon$ is the expected smooth correction of relative order $\epsilon$.}
    \label{fig3}
\end{figure}

\begin{figure} 
    \centering
    \includegraphics[width=0.95\textwidth]{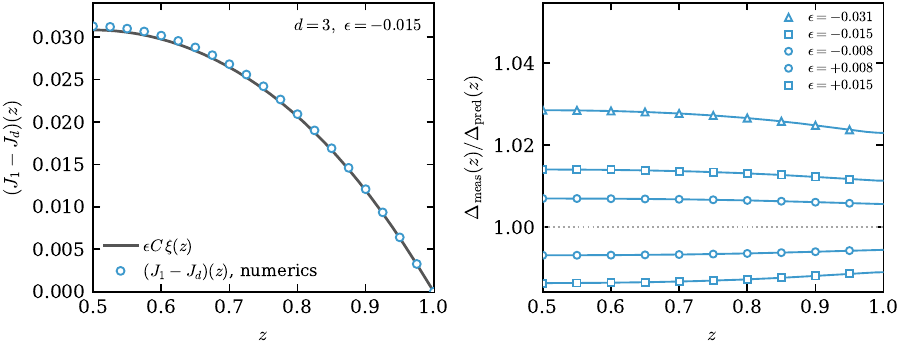}
    \caption{The $z$-profile of the inhomogeneous mode. Left: the numerical $(J_{1}-J_{d})(z)$ of the sub-dominant saddle at $d=3$ and $\epsilon=-0.015$ (circles) against the parameter-free first-order prediction $\epsilon C\xi(z)$ (solid line), where $\xi$ is the zero mode normalized to $\xi(1/2)=1$ and $C$ is evaluated from \eqref{3.30}; the maximal deviation is $1.4\%$. Right: the ratio of the measured profile to the prediction as a function of $z$ for four values of $\epsilon$ between $-0.008$ and $-0.076$. The ratio is nearly flat in $z$ --- the $z$-dependence is carried by $\xi$ and the amplitude by $C$ --- and approaches unity as $\epsilon\to0$, the residual being the uniform correction of relative order $\epsilon$ already identified in Figure~\ref{fig3}.}
    \label{fig:jminus-shape}
\end{figure}

As summary, to the linear order, $j_{1}-j_{d}$ is fixed up to an overall constant: $(j_{1}-j_{d})=C\xi$,
\begin{align}\label{eq:xi}
    \xi=\sqrt{\cos\left[\frac{\pi v_{*}}{2}(1-2z)\right]}\Bigg[P^{\frac{\mr{i}}{2}\sqrt{\frac{9-d}{d-1}}}_{-\frac{1}{2}}\l(\sin\l[\frac{\pi v_{*}}{2}(1-2z)\r]\r)Q^{\frac{\mr{i}}{2}\sqrt{\frac{9-d}{d-1}}}_{-\frac{1}{2}}\Big(\sin\frac{\pi v_{*}}{2}\Big)\nonq
    -Q^{\frac{\mr{i}}{2}\sqrt{\frac{9-d}{d-1}}}_{-\frac{1}{2}}\l(\sin\l[\frac{\pi v_{*}}{2}(1-2z)\r]\r)P^{\frac{\mr{i}}{2}\sqrt{\frac{9-d}{d-1}}}_{-\frac{1}{2}}\Big(\sin\frac{\pi v_{*}}{2}\Big)\Bigg]
\end{align}
Fixing this constant $C$ requires a second order treatment. Define the linear combinations of fields motivated by the linear analysis above
\begin{align}
    J_{+}=\frac{1}{d}[J_{1}+(d-1)J_{d}],\quad J_{-}=J_{1}-J_{d}
\end{align}
The equation of motion for $J_{-}$ is
\begin{align}
    \partial_{z}^{2}J_{-}=-\frac{2\beta^2}{d}e^{J_{+}}\l[e^{(1-1/d)J_{-}}-e^{-J_{-}/d}\r]
\end{align}
Expanding around the critical temperature $\beta_{*}$ to the quadratic order in $\epsilon$
\begin{align}\label{Jpmansatz}
    J_{+}=J_{*}+\epsilon j_{h}+\epsilon^2 j_{+}^{(2)},\quad J_{-}=\epsilon j_{-}+\epsilon^2 j^{(2)}_{-}
\end{align}
The linear parts are just the same as in previous discussions; what is new is the quadratic part. By expanding and matching $\epsilon$ orders, we obtain the equation of motion for $j_{-}^{(2)}$
\begin{align}\label{3.28}
    \l(\partial_{z}^{2}+\frac{2\beta^{2}_{*}}{d}e^{J_{*}}\r)j_{-}^{(2)}=-\frac{2\beta_{*}^{2}}{d}e^{J_{*}}\l[j_{-}(1+j_{h})+\frac{d-2}{2d}j_{-}^{2}\r]\equiv f
\end{align}
This is a linear differential equation with source. Importantly, the linear differential operator $\l(\partial_{z}^{2}+\frac{2\beta^{2}_{c}}{d}e^{J_{*}}\r)$ is shown to have a zero mode $\xi$.
Fredholm alternative theorem states that for such an equation to have solutions, the source $f$ must be orthogonal to the zero mode $\xi$ with respect to integration. The proof for this specific equation is straightforward: given that a solution $j_{-}^{(2)}$ exists, then
\begin{align}\label{eq:A.21}
    \int^{1}_{1/2} dz \,\xi f =\int^{1}_{1/2} dz \,\xi\l(\partial_{z}^{2}+\frac{2\beta^{2}_{*}}{d}e^{J_{*}}\r)j_{-}^{(2)}=\int^{1}_{1/2} dz \,j_{-}^{(2)}\l(\partial_{z}^{2}+\frac{2\beta^{2}_{*}}{d}e^{J_{*}}\r)\xi=0
\end{align}
The second equal sign uses the boundary conditions of $\xi$ and $j^{(2)}_{-}$ to eliminate the boundary terms introduced by integration by parts.
As a result, we can extract the coefficient $C$ as
\begin{align}\label{3.30}
    C=-\frac{2d}{d-2}\frac{\int^{1}_{1/2}dz\, e^{J_{*}}\xi^{2}(1+j_{h})}{\int^{1}_{1/2}dz\, e^{J_{*}}\xi^{3}}
\end{align}
All ingredients in this equation are known. While it does not admit a closed form expression, we can evaluate the integrals numerically.
The amplitude predicted above is checked against the numerical solution of the full saddle-point equations in Figure~\ref{fig3}; the full $z$-profile of the mode is shown in Figure~\ref{fig:jminus-shape}.

\subsection{\texorpdfstring{$d=2$}{}}\label{ss:subdom-d2}

For $d=2$, we can define two modes $J_{\pm}=\frac{1}{2}(J_{1}\pm J_{d})$,
\begin{equation}\label{eq:d2pm}
    \partial_{z}^{2}J_{+}=\beta^{2}e^{J_{+}}\cosh J_{-},\quad \partial_{z}^{2}J_{-}=-\beta^{2}e^{J_{+}}\sinh J_{-}
\end{equation}
and the problem lies in that the Taylor expansion of $\sinh J_{-}$ does not contain a $J_{-}^{2}$ term:
\begin{align}
    \sinh J_{-}\approx J_{-}+\frac{1}{6}J_{-}^{3}+...
\end{align}
So if we follow the ansatz  (\ref{Jpmansatz}), eventually the solvability condition \eqref{eq:A.21} for $j^{(2)}_{-}$ leads to $C=0$ i.e. no linear in $\epsilon$ term.
For $j_{-}^{(2)}$ to match the order of $j_{-}^{3}$, the correct ansatz is
\begin{align}
    J_{+}=J_{c}+\epsilon j_{+}+\epsilon^2 j_{+}^{(2)}, \quad J_{-}=\sqrt{\epsilon}\l(j_{-}+\epsilon j^{(2)}_{-}\r),\quad \epsilon=\frac{\beta^2}{\beta_{c}^2}-1
\end{align}
where one should note that $\b_c=\b_*$.

\begin{figure} 
    \centering
    \includegraphics[width=0.95\textwidth]{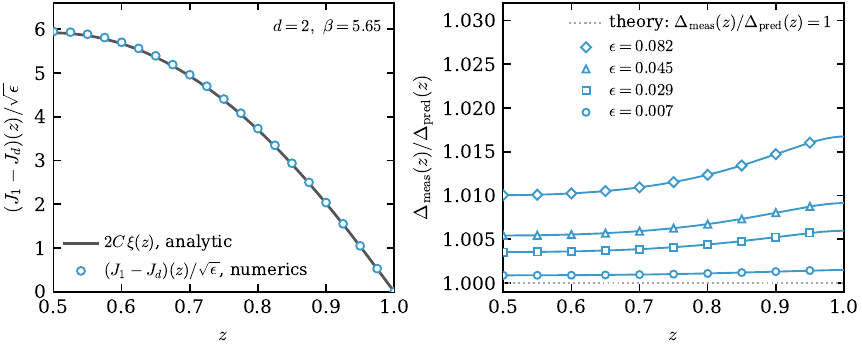}
    \caption{The $z$-profile of the bifurcating mode at $d=2$. Left: the numerical $(J_{1}-J_{d})(z)/\sqrt{\epsilon}$ of the inhomogeneous saddle at $\beta=5.65$ (circles) against the parameter-free prediction $2C\xi(z)$ (solid line), where $\xi$ is the zero mode normalized to $\xi(1/2)=1$ and $C$ is evaluated from \eqref{eq:d2C}; the maximal deviation is $0.9\%$. Right: the ratio of the measured profile to the prediction as a function of $z$ for four values of $\epsilon$ between $0.007$ and $0.082$. The ratio is nearly flat in $z$ and approaches unity as $\epsilon\rightarrow0$, the residual being the uniform correction of relative order $\epsilon$.}
    \label{fig:d2shape}
\end{figure}

Plugging the ansatz into  (\ref{eq:d2pm}), at $\sqrt{\epsilon}$ order we rearrive at the same linearized equation as before
\begin{align}
    \partial_{z}^{2}j_{-}=-\beta_{c}^{2}e^{J_{c}}j_{-}
\end{align}
With boundary conditions $j_{-}(0)=j_{-}(1)=0$, the solution is the Legendre solution (\ref{eq:xi}) with $d=2$: $j_{-}=C\xi$,
\begin{align}
    \xi=\sqrt{\cos\left[\frac{\pi v_{c}}{2}(1-2z)\right]}\Bigg[P^{\frac{\mr{i}}{2}\sqrt{7}}_{-\frac{1}{2}}\l(\sin\l[\frac{\pi v_{c}}{2}(1-2z)\r]\r)Q^{\frac{\mr{i}}{2}\sqrt{7}}_{-\frac{1}{2}}\Big(\sin\frac{\pi v_{c}}{2}\Big)\nonq
    -Q^{\frac{\mr{i}}{2}\sqrt{7}}_{-\frac{1}{2}}\l(\sin\l[\frac{\pi v_{c}}{2}(1-2z)\r]\r)P^{\frac{\mr{i}}{2}\sqrt{7}}_{-\frac{1}{2}}\Big(\sin\frac{\pi v_{c}}{2}\Big)\Bigg]    
\end{align}
Where $v_{c}$ satisfies  (\ref{3.27}) for $d=2$, numerically
\begin{equation}\label{eq:d2bc}
    v_{c}=0.6500,\qquad \beta_{c}=5.5280.
\end{equation}
Furthermore, at $\epsilon^{\frac{3}{2}}$ order:
\begin{align}\label{3.57}
    (\partial_{z}^{2}+\beta_{c}^2 e^{J_{c}})j_{-}^{(2)}=-\beta_{c}^2 e^{J_{c}}\l[j_{-}(1+j_{+})+\frac{1}{6}j_{-}^{3}\r]
\end{align}
It can be understood as the $d=2$ counterpart of  (\ref{3.28}). What is different is that $j_{+}$ is not simply $j_{h}$ of  (\ref{eq:jh}). 
This is because changing $\epsilon$ order of $j_{-}$ makes it enter the equation of motion of $j_{+}$. Now the equation reads:
\begin{align}
    \l(\partial_{z}^{2}-\beta_{c}^{2}e^{J_{c}}\r)j_{+}=\beta^{2}e^{J_{c}}\l(1+\frac{1}{2}j_{-}^{2}\r)
\end{align}
So in addition to $j_{h}$ which satisfies $\l(\partial_{z}^{2}-\beta_{c}^{2}e^{J_{c}}\r)j_{+}=\beta^{2}e^{J_{c}}$, we need another term $\omega$ that satisfies
\begin{align}
    \l(\partial_{z}^{2}-\beta_{c}^{2}e^{J_{c}}\r)\omega =\frac{1}{2}\beta_{c}^{2}e^{J_{c}}\xi^{2}
\end{align}
Then we can express $j_{+}$ as the linear combination of $j_{h}$ and $\omega$:
\begin{align}
    j_{+}=j_{h}+C^{2}\omega
\end{align}
Plugging this into  (\ref{3.57}), with the same argument with Fredholm alternative, we can extract the coefficient $C$ for $j_{-}$ as
\begin{align}\label{eq:d2C}
    C^2=-\frac{\int^{1}_{1/2}dz\,e^{J_{c}}(1+j_{h})\xi^2 }{\int^{1}_{1/2}dz\, e^{J_{c}}\l(\xi^2\omega +\frac{1}{6}\xi^{4}\r)}
\end{align}
The profile of the bifurcating mode is checked against the numerical solution of the exact saddle-point equations in Figure~\ref{fig:d2shape}.

\section{Details of the next-to-leading order calculations for the SSB saddle}\label{app:smalld}
\subsection{Small-\texorpdfstring{$d$}{} expansion to next order}
In this appendix we give the intermediate steps behind the results of Section~\ref{ss:quasiint}, and the derivation of the on-shell action (\ref{47}).
The starting points are the two near-edge equations
\begin{equation}
\begin{aligned}
    \partial_{x}^{2}\delta J_{1}&=\frac{2(d-1)\beta^{2}}{d A^{2}B_{1}}e^{-\frac{1}{2}x(1-x/A)-B_{d}(1-\delta J_{d})},\\
    \partial_{x}^{2}\delta J_{d}&=\frac{2\beta^{2}}{dA^{2}B_{d}}\l(e^{-B_{1}(1-\delta J_{1})}-e^{-B_{1}}+(d-2)e^{-\frac{1}{2}x(1-x/A)-B_{d}(1-\delta J_{d})}\r)
\end{aligned}
\end{equation}
with the boundary conditions $\delta J_{a}|_{x=0}=1$, $\delta J_{a}\rightarrow0$ and $\partial_{x}\delta J_{a}\rightarrow0$ as $x\rightarrow+\infty$. At leading order $B_{a}\ll1$ and the exponentials can be set to unity, which gives $\delta J_{1}=\delta J_{d}=e^{-x/2}$ together with
\begin{equation}
    B_{1}=\frac{d-1}{d-2}B_{d},\qquad B_{1}=\frac{8(d-1)\beta^{2}}{dA^{2}}=\frac{2d(d-1)}{\beta^{2}}e^{2B_{1}} .
\end{equation}

\begin{figure}
    \centering
    \includegraphics[width=0.98\textwidth]{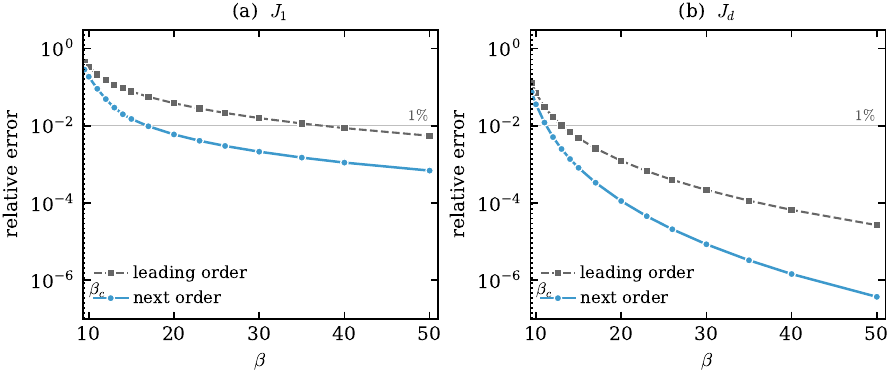}
    \caption{Accuracy of the small-$d$ expansion at $d=3$ as a function of $\beta$. Shown is the relative error of the next-to-leading-order profiles of Section~\ref{app:smalld} (blue) and of the leading-order profiles (gray) with respect to the numerical solution of the exact saddle-point equations, normalized by $\max_{\t}|J_{a}|$. The expansion improves by roughly an order of magnitude at each successive order. The figure only shows the temperature regime after phase transition i.e. $\beta>\beta_c$, for $\beta$ below $\beta_{c}$ the asymptotic expansion deteriorates rapidly.}\label{fig:smallderr}
\end{figure}

At the next order we insert $\delta J_{a}=e^{-x/2}$ inside the exponentials and expand, using $A=\frac{2\beta^{2}}{d}e^{-B_{1}}$:
\begin{equation}
    e^{-\frac{x}{2}(1-x/A)}=e^{-\frac{x}{2}}\l(1+\frac{dx^{2}}{4\beta^{2}}\r)+O\l(\frac{1}{\beta^{2}}\r),\qquad
    e^{-B_{d}(1-\delta J_{d})}=1-B_{d}\l(1-e^{-\frac{x}{2}}\r)+O\l(\frac{1}{\beta^{2}}\r),
\end{equation}
\begin{equation}
    e^{-B_{1}(1-\delta J_{1})}-e^{-B_{1}}=B_{1}e^{-\frac{x}{2}}+O\l(\frac{1}{\beta^{2}}\r)=\frac{2d(d-1)}{\beta^{2}}e^{-\frac{x}{2}}+O\l(\frac{1}{\beta^{2}}\r),
\end{equation}
where the last equality uses the leading-order relation $B_{1}=\frac{2d(d-1)}{\beta^{2}}e^{2B_{1}}$. Using also $B_{d}=\frac{2d(d-2)}{\beta^{2}}+O\l(\frac{1}{\beta^{2}}\r)$ one obtains
\begin{equation}
    \partial^{2}_{x}\delta J_{1}= \frac{2(d-1)\beta^{2}}{dA^{2}B_{1}}e^{-\frac{x}{2}}\l(1+\frac{d x^2}{4\beta^2}-\frac{2d(d-2)}{\beta^{2}}\l(1-e^{-\frac{x}{2}}\r)\r)+O\l(\frac{1}{\beta^4}\r),
\end{equation}
\begin{equation}
\begin{aligned}
    \partial^{2}_{x}\delta J_{d}= \frac{2(d-2)\beta^{2}}{dA^{2}B_{d}}e^{-\frac{x}{2}}\Big(1+\frac{dx^2}{4\beta^2}+\frac{1}{\beta^{2}}\l[-2d(d-2)+\frac{2d(d-1)}{d-2}\r]\\
    +\frac{2d(d-2)}{\beta^{2}}e^{-\frac{x}{2}}\Big)+O\l(\frac{1}{\beta^4}\r).
\end{aligned}
\end{equation}
Integrating twice with the boundary conditions at infinity, $\delta J(x)=\int_{x}^{\infty}dt\,(t-x)\,\partial_{t}^{2}\delta J(t)$, gives
\begin{equation}
    \delta J_{1}=\frac{8(d-1)\beta^2}{d A^2 B_{1}}e^{-\frac{x}{2}}\left[1+\frac{d}{4\beta^{2}}(40-8d+8x+x^2)+\frac{d(d-2)}{2\beta^2}e^{-\frac{x}{2}}\right]+O\l(\frac{1}{\beta^{4}}\r),
\end{equation}
\begin{equation}
    \delta J_{d}=\frac{8(d-2)\beta^2}{d A^2 B_{d}}e^{-\frac{x}{2}}\left[1+\frac{d}{4\beta^{2}}(40-8d+8x+x^2)+\frac{2d(d-1)}{(d-2)\beta^{2}}+\frac{d(d-2)}{2\beta^2}e^{-\frac{x}{2}}\right]+O\l(\frac{1}{\beta^{4}}\r).
\end{equation}
The two prefactors differ, $B_{1}/B_{d}=\frac{d-1}{d-2}+O(\beta^{-2})$, but imposing $\delta J_{a}|_{x=0}=1$ fixes the normalization and yields
\begin{equation}
\begin{aligned}
    B_{1}&=\frac{8(d-1)\beta^{2}}{dA^{2}}\l(1+\frac{3d(6-d)}{2\beta^{2}}\r),\\
    B_{d}&=\frac{8(d-2)\beta^2}{dA^{2}}\l[1+\frac{1}{\beta^{2}}\l(\frac{3d(6-d)}{2}+\frac{2d(d-1)}{d-2}\r)\r],
\end{aligned}
\end{equation}
Combined with (\ref{3.29}), these equations give (\ref{3.41}) in the main text.
The two normalized profiles in fact coincide,
\begin{equation}
    \delta J_{1}=\delta J_{d}=e^{-\frac{x}{2}}\l[1+\frac{d}{4\beta^{2}}x(x+8)-\frac{d(d-2)}{2\beta^2}\l(1-e^{-\frac{x}{2}}\r)\r]+O\l(\frac{1}{\beta^{4}}\r).
\end{equation}
This equality is a useful check of the expansion: the two fields obey different equations and are normalized by different coefficients, yet agree at this order. Figure~\ref{fig:smallderr} shows how this agreement improves both with $\beta$ and with the order of the expansion.
 Inserting the result back into the exact equations of motion, the residual vanishes through $O\l(\frac{1}{\beta^{2}}\r)$ and starts only at $O\l(\frac{1}{\beta^{4}}\r)$, as required by the truncation.

For the on-shell action, on the other hand, the fields are needed to $O\l(\frac{1}{\beta^{4}}\r)$ in order for the action to be accurate to $O\l(\frac{1}{\beta^{2}}\r)$, i.e. one order beyond what is displayed above. Proceeding in the same way — expanding the exponentials to $O\l(\frac{1}{\beta^{4}}\r)$ with the profiles above, solving the resulting equations by the same double integration, and inserting the fields into the edge-zoomed expression for $S_{\mr{SSB}}$ — one arrives at (\ref{47}). The intermediate expressions are far too long to display; we instead verified (\ref{47}) directly, by evaluating the edge-zoomed action functional numerically with the next-to-leading-order profiles and exact derivatives. For $d=3$ this gives
\begin{equation}
    I_{\mr{SSB}}=\;18.5548,\;39.5139,\;68.6825\quad\text{at}\quad\beta=10,\,15,\,20,
\end{equation}
to be compared with $18.8767,\,39.5933,\,68.7192$ from (\ref{47}); the deviation decreases rapidly with $\beta$ (as $\sim\beta^{-3}$ over this range), as expected for a truncated asymptotic expansion, and the residual is not of the same order as the $1/\beta^{2}$ term itself.

\subsection{Large-\texorpdfstring{$d$}{} expansion to the next order}\label{ss:larged}
We can do better by considering the next-to-leading order in $1/d$. In terms of $u,\alpha$ and $Y_{a}$, the zoomed-to-the-edge equations are
\begin{align}\label{3.58}
    &\partial_{x}^{2} Y_1=\frac{u^2}{8}\l(1-\frac{1}{d}\r)e^{Y_d+\frac{ux^2}{4\alpha d}}\nonq
    &\partial_{x}^{2} Y_d=\frac{u^2}{8}\l[\l(1-\frac{2}{d}\r)e^{Y_d+\frac{ux^2}{4\alpha d}}+\frac{1}{d}\l(e^{Y_1}-e^{-B_1}\r)\r]
\end{align}
Denote the $\frac{1}{d}$ corrections to $Y_{a}$ and $B_{a}$ by
\begin{align}
    Y_{1}=y+\frac{x}{2}+\frac{y_1}{d},\quad Y_{d}=y+\frac{y_d}{d},\quad B_{a}=B^{(0)}+\frac{b_a}{d}
\end{align}
Then $y_{a}$ satisfy linearized equations obtained by matching $1/d$ orders in  (\ref{3.58}):
\begin{align}
    &\partial_{x}^2 y_1=\frac{u^2}{8}\l[e^{y}\l(y_d+\frac{ux^2}{4\alpha^{(0)}}-1\r)\r]\nonq
    &\partial_{x}^2 y_d=\frac{u^2}{8}\l[e^{y}\l(y_d+\frac{ux^2}{4\alpha^{(0)}}+e^{\frac{x}{2}}-2\r)-e^{-B^{(0)}}\r]
\end{align}
Where $\alpha^{(0)}$ is the function  (\ref{3.52}). And the boundary conditions are:
\begin{align}
    y_{a}(\infty)=-b_{a},\quad y_{a}'(\infty)=0,\quad y_a(0)=0
\end{align}

To solve the equations, we start from the second one. It is a linear equation so the solution is easy to construct.
Using $y''=\frac{u^2}{8}e^{y}$, one can easily see that two independent solutions to the homogeneous equation $\chi''=y'' \chi$ is:
\begin{align}
    \chi_{1}(x)=y'=-\frac{1}{2}\coth\l(\frac{x}{4}+c\r),\quad \chi_{2}(x)=xy'+2=2-\frac{x}{2}\coth\l(\frac{x}{4}+c\r)
\end{align}
Where $c=\mr{arcsinh}\frac{1}{u}$. The Wronski determinant is
\begin{align}
    W=\chi_1\chi_{2}'-\chi_{2}\chi_{1}'=\frac{1}{4}
\end{align}
Using these two solutions to the homogeneous equation, it's well-known that we can construct the general solution to the inhomogeneous equation as
\begin{align}
    y_{d}(x)=C_{1}\chi_{1}(x)+C_{2}\chi_{2}(x)-\chi_{1}(x)\int^{x}_{\infty}\frac{ds}{W}\chi_2(s)f_{d}(s)+\chi_{2}(x)\int^{x}_{\infty}\frac{ds}{W}\chi_1(s)f_{d}(s)
\end{align}
Where $f_{d}(x)=\frac{u^2}{8}\l[e^{y}\l(\frac{ux^2}{4\alpha^{(0)}}+e^{\frac{x}{2}}-2\r)-e^{-B^{(0)}}\r]$ is the source for $y_{d}$. Boundary condition $y_{d}'(\infty)=0$ yields
\begin{align}
    C_{1}\chi_{1}'(\infty)+C_{2}\chi_{2}'(\infty)=0\Rightarrow C_{1}=C\chi_{2}'(\infty),\quad C_{2}=-C\chi_{1}'(\infty)
\end{align}
Plugging this into $y_{d}$, boundary condition $y_{d}(0)=0$ yields
\begin{align}
    C=\frac{1}{\chi_{1}'(\infty)\chi_{2}(0)-\chi_{2}'(\infty)\chi_{1}(0)}\l(\chi_{1}(0)\int^{\infty}_{0} \frac{ds}{W}\chi_{2}(s)f_{d}(s)-\chi_{2}(0)\int^{\infty}_{0} \frac{ds}{W}\chi_{1}(s)f_{d}(s)\r)
\end{align}
The correction $b_{d}=-y_{d}(\infty)=-WC$
\begin{align}
    b_{d}&=\frac{1}{\chi_{2}'(\infty)\chi_{1}(0)-\chi_{1}'(\infty)\chi_{2}(0)}\l(\chi_{1}(0)\int^{\infty}_{0} ds\chi_{2}(s)f_{d}(s)-\chi_{2}(0)\int^{\infty}_{0} ds\chi_{1}(s)f_{d}(s)\r)\nonq
         &=-2\int^{\infty}_{0}ds f_{d}(s)(sy'+2+4y'\tanh c)
\end{align}

Furthermore, to obtain $b_{1}$, we subtract the two equations
\begin{align}
    \partial_{x}^2(y_{d}-y_{1})=\frac{u^2}{8}\l[e^{y}\l(e^{\frac{x}{2}}-1\r)-e^{-B^{(0)}}\r]\equiv f_{1}(x)
\end{align}
A useful trick is to multiply both sides by $x$ and integrate from $0$ to $\infty$. The left-handed-side gives
\begin{align}
    \int^{\infty}_{0} dx \,x\partial_{x}^2(y_{d}-y_{1})=x\partial_{x}(y_{d}-y_{1})\Big|^{\infty}_{0}-\int^{\infty}_{0} dx \,\partial_{x}(y_{d}-y_{1})=b_{d}-b_{1}
\end{align}
Which matches the right-handed-side, $\int^{\infty}_{0}dx\,xf_{1}(x)$.
Therefore both $b_{d}$ and $b_{d}-b_{1}$ is known, and $b_{1}$ is given by
\begin{align}
    b_{1}=\int^{\infty}_{0} dx\l[-2f_{d}(x)(xy'+2+4y'\tanh c) -xf_{1}(x)\r]
\end{align}

Both expressions for $b_{1}$ and $b_{d}$ are very complicated for general $u$. However for the purpose of obtaining $1/d$ corrections to $\beta_0$, we don't actually need the full $u$ dependence.
Write the consistency curve  (\ref{3.52}) with its $1/d$ correction as
\begin{equation}
    \alpha(u,d)=\alpha^{(0)}(u)\l(1+\frac{b_1(u)}{d}\r)+O\l(\frac{1}{d^2}\r)\,,\qquad \alpha^{(0)}(u)=\frac{\l(\sqrt{1+u^2}+1\r)^2}{u}
\end{equation}
where the $O(1/d^2)$ error collects both the neglected two-loop term and the $O(1/d^2)$ piece of $B_1-B^{(0)}$. The function $\alpha^{(0)}(u)$ has a unique minimum on $u>0$, at
\begin{equation}
    \alpha^{(0)}{}'(u)=0\iff u=\sqrt3\,,\qquad \alpha^{(0)}\l(\sqrt3\r)=3\sqrt3\,,\qquad \alpha^{(0)}{}''\l(\sqrt3\r)=\frac{3\sqrt3}{4}\,.
\end{equation}
At fixed $d$ the minimum of $\alpha(u,d)$ sits at $u_*(d)=\sqrt3+\delta u$ with $\delta u=O(1/d)$; expand to quadratic order in $\delta u$,
\begin{align}
    \alpha(u_*)&=\alpha^{(0)}\l(\sqrt3\r)+\frac{\alpha^{(0)}{}''(\sqrt3)}{2}\delta u^2+\frac{b_1(\sqrt3)}{d}\alpha^{(0)}\l(\sqrt3\r)+O\l(\frac{1}{d^2}\r)\nonq
    &=3\sqrt3+\frac{3\sqrt3}{8}\delta u^2+\frac{3\sqrt3}{d}\Big[b_1(\sqrt3)+b_1'(\sqrt3)\,\delta u\Big]+O\l(\frac{1}{d^2}\r).
\end{align}
Minimizing in $\delta u$ gives $\delta u=-4b_1'(\sqrt3)/d+O(1/d^2)$, and the induced shift $\frac{3\sqrt3}{8}\delta u^2=O(1/d^2)$ is of the same order as the terms already dropped. Hence
\begin{equation}
    \alpha_c=3\sqrt3\l(1+\frac{b_1(\sqrt3)}{d}\r)+O\l(\frac{1}{d^2}\r)\,,\qquad
    \beta_0=\frac{3\sqrt3}{2}\l(d+b_1(\sqrt3)\r)+O\l(\frac1d\r)\,,
\end{equation}
The only needed $b_{1}(u)$ is the value at $u=\sqrt{3}$, i.e. $b_{1}(\sqrt{3})$.
One can show that $b_1(\sqrt3)=2\log\frac32-\frac{1}{6}$, which leads to  ~\eqref{eq:beta0nlo}. 

\section{Derivation of spin two-point function with SSB effective Hamiltonian}\label{app:C}
The derivation of \eqref{eq:3.62a} is very similar to that in \cite{Gao:2023gta}, with minor modifications. Define a string of spins with length $p$ by
\begin{align}
    X_S^{a}=\chi^a_{s_1}...\chi^{a}_{s_{p}},\quad S=\{s_1,...,s_p\}
\end{align}
Using the fact that $(X^{a}_{S})^2=1$, we have:
\begin{align}
    e^{\t H_{\mr{eff}}}=\prod_{S}e^{\t \kappa_{0}J^{1}_{S}X^{1}_{S}}=\prod_{S}\l[\cosh(\t \kappa_{0}J^{1}_{S})+X^{1}_{S}\sinh(\t \kappa_{0}J^{1}_{S})\r]
\end{align}
For later purposes we define a function that conditionally takes product over a smaller set of $S$ indices
\begin{align}
    F_{\mr{condition}}(\t)=\prod_{\mr{condition}}\l[\cosh(\t \kappa_{0}J^{1}_{S})+X^{1}_{S}\sinh(\t \kappa_{0}J^{1}_{S})\r]
\end{align}
with "condition" here may be, for example, $s\notin S$. Some useful identities are
\begin{align}\label{eq:C.4}
    F_c(\t_1)F_c(\t_2)=F_c(\t_1+\t_2),\quad F_{c_1}(\t)F_{c_2}(\t)=F_{c_{1}\cup c_{2}}(\t)
\end{align}

A fixed $s$ term in spin two-point function \eqref{eq:3.62a} can be written as
\begin{align}
    \l\langle \chi^{a,s}(\t)\chi^{a,s}(0)\r\rangle_{\mr{eff}}=\frac{\mathbb{E}[\mr{Tr}F(\t-\beta)\chi^{a,s}F(-\t)\chi^{a,s}]}{\mathbb{E}[\mr{Tr}\,F(-\beta)]}
\end{align}
It's easy to see that 
\begin{align}
    F(-\t)\chi^{a,s}=\chi^{a,s}F_{S\in \mc{S}^{a,s}_{+}}(\t)F_{S\in \mc{S}^{a,s}_{-}}(-\t)
\end{align}
where the sets $\mc{S}^{a,s}_{\pm}$ are defined according to the number of overlapping fermions with $\chi^{a,s}$. More concretely, we first define two sets:
\begin{align}
    \mc{S}_{L}^{a,s}=\{S|\exists s'\in S,\, L^{1}(s')=L^{a}(s)\},\quad \mc{S}_{R}^{a,s}=\{S|\exists s'\in S,\, R^{1}(s')=R^{a}(s)\}
\end{align}
Then the sets $\mc{S}^{a,s}_{\pm}$ are given by  
\begin{align}
    \mc{S}^{a,s}_{+}=\l(\mc{S}_{L}^{a,s}\cup \mc{S}_{R}^{a,s}\r)\setminus \l(\mc{S}_{L}^{a,s}\cap  \mc{S}_{R}^{a,s}\r), \quad \mc{S}^{a,s}_{-}=\l\{S\r\}\setminus \mc{S}^{a,s}_{+}
\end{align}
Using identities \eqref{eq:C.4} we arrive at
\begin{align}\label{eq:C.9}
    \l\langle \chi^{a,s}(\t)\chi^{a,s}(0)\r\rangle_{\mr{eff}}=\frac{1}{{\mathbb{E}[\mr{Tr}\,F(-\beta)]}}{\mathbb{E}[\mr{Tr}\,F_{S\in \mc{S}^{a,s}_{+}}(2\t-\beta)F_{S\in \mc{S}^{a,s}_{-}}(-\beta)]}
\end{align}

Since the random couplings are drawn from a Gaussian ensemble \eqref{2.2}, $J^{1}_{S}$ with different labels $S$ are averaged over separately. For the one factor labeled by $S_0$ we have
\begin{align}
    \mathbb{E}[F_{S=S_0}(\t)]&=\int \frac{dJ_{S_{0}}}{\sqrt{2\pi\mathbb{E} [(J^{1}_{S_0})^2]}}e^{-\frac{(J_{S_0}^1)^2}{2\mathbb{E}[(J_{S_0}^1)^2]}}\l[\cosh(\t \kappa_{0}J^{1}_{S_0})+X^{1}_{S_0}\sinh(\t \kappa_{0}J^{1}_{S})\r]\nonq
    &=\exp\l(\frac{1}{2}\t^2 \kappa_{0}^2\mathbb{E}[(J_{S_0}^1)^2] \r)\equiv F_0(\t)
\end{align}
Given \eqref{2.2}, the variance $\mathbb{E}[(J_{S_0}^1)^2]=\frac{1}{\lambda \binom{N}{p}}$ (recall that $\mJ^2=\lambda J^2$ is set to 1), independent of $S_0$. Therefore $\mathbb{E}(F_{\mr{condition}})$ is essentially determined by the number of combinations that satisfy the given condition, which we denote by $c_{\mr{condition}}$. With 
\begin{align}
    \mathbb{E}[F_{\mr{condition}}(\t)]=[F_0(\t)]^{c_{\mr{condition}}}=\exp\l[\frac{1}{2}\t^2 \kappa_{0}^2\frac{c_{\mr{condition}}}{\lambda \binom{N}{p}} \r]
\end{align}
For \eqref{eq:C.9}, we need:
\begin{align}
    c_{S\in\mc{S}^{a,s}_{+}}=2\binom{N}{p-1}-\binom{N}{p-2}\approx \binom{N}{p}\frac{\lambda}{2p},\quad c_{S\in\mc{S}^{a,s}_{-}}=\binom{N}{p}-c_{S\in\mc{S}^{a,s}_{+}}
\end{align}
which leads to
\begin{align}
    \l\langle \chi^{a,s}(\t)\chi^{a,s}(0)\r\rangle_{\mr{eff}}=\l(\frac{F_{0}(2\t-\beta)}{F_{0}(-\beta)}\r)^{\frac{\lambda}{2p}\binom{N}{p}}=\exp\l(-\frac{\kappa_0^2}{p}\t(\beta-\t)\r)
\end{align}
This is independent of $s$, so the average over $s$ gives the same result.

\section{Details of the eigenvalues from quadratic expansion}\label{app:eigquad}
\subsection{Order estimation}
In this appendix we show that the use of perturbative treatment is self-consistent: the perturbation in eigenvalues $\frac{\delta\tl{\eta}^{\pm}_{k,m}}{\tl{\eta}^{\pm}_{k,m}}$ are of order $o\l(\frac{4d}{A}\r)\ll1$. Starting from $\frac{\delta\tl{\eta}^{+}_{k,m}}{\tl{\eta}^{+}_{k,m}}$:
\begin{align}
    \frac{\delta\tl{\eta}^{+}_{k,m}}{\tl{\eta}^{+}_{k,m}}=&-\frac{(d-1)\delta \eta_{m}}{\sqrt{[d\eta_{k,m}+(d-1)(d-2)\frac{A}{4d}]^{2}+\frac{(d-1)^{3}A^{2}}{4d^{2}}}}\frac{\tl{\eta}_{k,m}^{-}}{ \tl{\eta}_{k,m}^{+}}\nonq
                                                         <&\frac{\delta \eta_{m}}{\frac{A\sqrt{d-1}}{2d}}\frac{\sqrt{\l(x_{k}+1\r)^{2}+\frac{4(d-1)}{(d-2)^{2}}x_{k}^{2}}-\l(x_{k}+1\r)}{\sqrt{\l(x_{k}+1\r)^{2}+\frac{4(d-1)}{(d-2)^{2}}x_{k}^{2}}+\l(x_{k}+1\r)},\,\,x_{k}\equiv \frac{4(d-2)\eta_{k,m}}{(d-1)A}
\end{align}
The function $\frac{\sqrt{(x+1)^{2}+\frac{4(d-1)}{(d-2)^{2}}x^{2}}-(x+1)}{\sqrt{(x+1)^{2}+\frac{4(d-1)}{(d-2)^{2}}x^{2}}+(x+1)}\in [0,d-1)$ for real $x$. Thus $0<\frac{\delta\tl{\eta}^{+}_{k,m}}{\tl{\eta}^{+}_{k,m}}<\frac{2d\sqrt{d-1}\delta \eta_{m}}{A}<\frac{2d\sqrt{d-1}}{A}{e^{B_{1}}}\sim O(1/A)\ll 1$.

As for $\frac{\delta\tl{\eta}^{-}_{k,m}}{\tl{\eta}^{-}_{k,m}}$ which is always negative, we consider its absolute value
\begin{align}
    \left|\frac{\delta\tl{\eta}^{-}_{k,m}}{\tl{\eta}^{-}_{k,m}}\right|=&-\frac{(d-1)\delta \eta_{m}}{\sqrt{[(d-2)\eta_{k,m}+\frac{(d-1)A}{4}]^{2}+4(d-1)\eta^{2}_{k,m}}}\frac{\tl{\eta}_{k,m}^{+}}{ \tl{\eta}_{k,m}^{-}}\nonq
                                                         =&\frac{(d-1)\delta \eta_{m}}{\sqrt{[(d-2)\eta_{k,m}+\frac{(d-1)A}{4}]^{2}+4(d-1)\eta^{2}_{k,m}}}\frac{\sqrt{\l(x_{k}+1\r)^{2}+\frac{4(d-1)}{(d-2)^{2}}x_{k}^{2}}+\l(x_{k}+1\r)}{\sqrt{\l(x_{k}+1\r)^{2}+\frac{4(d-1)}{(d-2)^{2}}x_{k}^{2}}-\l(x_{k}+1\r)}
\end{align}
The potentially problematic function $\frac{\sqrt{(x+1)^{2}+\frac{4(d-1)}{(d-2)^{2}}x^{2}}+(x+1)}{\sqrt{(x+1)^{2}+\frac{4(d-1)}{(d-2)^{2}}x^{2}}-(x+1)}$ remains positive and is singular at $x=0$. 
Away from the singularity, the function is always finite; when $d=2$, the function is simply $1$. For both cases an analysis similar to $\frac{\delta\tl{\eta}^{+}_{k,m}}{\tl{\eta}^{+}_{k,m}}$ still applies, and we should concentrate on the cases with small $\frac{4d\,\eta_{k,m}}{A}$ i.e. near the singularity.

The specific asymptotic behavior of the singularity is
\begin{equation}
    \frac{\sqrt{(x+1)^{2}+\frac{4(d-1)}{(d-2)^{2}}x^{2}}+(x+1)}{\sqrt{(x+1)^{2}+\frac{4(d-1)}{(d-2)^{2}}x^{2}}-(x+1)}\sim \frac{2}{(1+x)\l[\sqrt{1+\frac{4(d-1)}{(d-2)^{2}}\frac{x^{2}}{(1+x)^2}}-1\r]}\sim \frac{(d-2)^{2}}{(d-1)x^{2}}
\end{equation}
Since $k$ and $m$ have opposite parity, $\eta_{k,m}$ can never reach zero. For a given $m>0$, the $k$ that gives the lowest $|\eta_{k,m}|$ is $m\pm1$ and $\eta_{m\pm1,m}=\frac{\pi^{2}}{4}(1\pm 2m)$. Given that $\delta \eta_{m}$ is also proportional to $m^{2}$, these factors of $m^{2}$ can cancel each other and give a finite result.
More concretely we have:
\begin{align}
    \delta \eta_{m}=\frac{2\beta^{2}}{dA}\frac{\pi^{2}m^{2}}{\pi^{2}m^{2}+\frac{A^{2}}{16}}=\frac{2\beta^{2}}{dA}\frac{\frac{16\pi^{2}m^{2}}{A^{2}}}{\frac{16\pi^{2}m^{2}}{A^{2}}+1}\approx\frac{2\beta^{2}}{dA}\frac{x_{m\pm 1}^{2}}{x_{m\pm 1}^{2}+\l(\frac{\pi(d-2)}{2(d-1)}\r)^{2}},\,\,x_{m\pm 1}\equiv \frac{4(d-2)\eta_{m\pm1,m}}{(d-1)A}
\end{align}
The choice of $\pm$ depends on which one gives the largest denominator, but is actually unimportant:
\begin{align}
    \l|\frac{\delta\tl{\eta}^{-}_{k,m}}{\tl{\eta}^{-}_{k,m}}\r|\leq& \frac{4}{A}\frac{\sqrt{\l(x_{k}+1\r)^{2}+\frac{4(d-1)}{(d-2)^{2}}x_{k}^{2}}+\l(x_{k}+1\r)}{\sqrt{\l(x_{k}+1\r)^{2}+\frac{4(d-1)}{(d-2)^{2}}x_{k}^{2}}}\frac{\delta \eta_{m}}{\sqrt{\l(x_{m\pm1}+1\r)^{2}+\frac{4(d-1)}{(d-2)^{2}}x_{m\pm1}^{2}}-\l(x_{m\pm1}+1\r)}\nonq
                                                               =& \frac{4}{A}\frac{2\beta^{2}}{dA} \l[1+\frac{x_{k}+1}{\sqrt{\l(x_{k}+1\r)^{2}+\frac{4(d-1)}{(d-2)^{2}}x_{k}^{2}}}\r]\frac{\frac{x_{m\pm 1}^{2}}{x_{m\pm 1}^{2}+\l(\frac{\pi(d-2)}{2(d-1)}\r)^{2}}}{\sqrt{\l(x_{m\pm1}+1\r)^{2}+\frac{4(d-1)}{(d-2)^{2}}x_{m\pm1}^{2}}-\l(x_{m\pm1}+1\r)}\nonq
                                                               <& \frac{4}{A}\frac{2\beta^{2}}{dA} \cdot 2\l(1-\frac{1}{d}\r)\cdot \frac{(d-2)^{2}}{4(d-1)}\frac{\sqrt{\l(x_{m\pm1}+1\r)^{2}+\frac{4(d-1)}{(d-2)^{2}}x_{m\pm1}^{2}}+\l(x_{m\pm1}+1\r)}{x_{m\pm 1}^{2}+\l(\frac{\pi(d-2)}{2(d-1)}\r)^{2}}
\end{align}
The function $1+\frac{x+1}{\sqrt{\l(x+1\r)^{2}+\frac{4(d-1)}{(d-2)^{2}}x^{2}}}\in\l(\frac{2}{d},2\l(1-\frac{1}{d}\r)\r)$, while the remaining part is bounded by an $d$-dependent number $C(d)$ of order $O(1)$ (approximately $4.13$ for $d=3$, decreasing slowly with $d$). 
We can conclude that $\l|\frac{\delta\tl{\eta}^{-}_{k,m}}{\tl{\eta}^{-}_{k,m}}\r|<\frac{4d C(d)}{A}$. While for large $d$, $\frac{d}{A}$ is not always parametrically small, with fixed $d$ and large $\beta\gg d$ we do have $\frac{d}{A}\rightarrow 0$.
These calculations justify the use of perturbation theory, at least for the regime where $\beta\ll d$, $d\geq 3$.
\subsection{The sums}
The sums used in the main text are
\begin{align}\label{B.6}
    &\sum_{k,m}\frac{\delta \eta_{m}}{\eta_{k,m}}=\sum_{m\in \mathbb{Z}^{>0}_{+}}\frac{4\delta \eta_{m}}{\pi^{2}}\sum_{k\in \mathbb{Z}_{-}}\frac{1}{k^{2}-m^{2}}+\sum_{m\in \mathbb{Z}^{>0}_{-}}\frac{4\delta \eta_{m}}{\pi^{2}}\sum_{k\in \mathbb{Z}_{+}}\frac{1}{k^{2}-m^{2}}\nonq
    =&\sum_{m\in \mathbb{Z}^{>0}_{+}}\frac{2\delta \eta_{m}}{m\pi}\tan\frac{m\pi}{2}-\sum_{m\in \mathbb{Z}^{>0}_{-}}\frac{2\delta \eta_{m}}{m\pi}\cot\frac{m\pi}{2}=0
\end{align}
\begin{align}\label{B.7}
    &-\frac{1}{2}\sum_{k,m}\frac{\delta \eta_{m}^{2}}{\eta_{k,m}^{2}}=-\frac{8}{\pi^{4}}\sum_{m\in \mathbb{Z}^{>0}_{+}}\delta \eta_{m}^2\sum_{k\in \mathbb{Z}_{-}}\frac{1}{(k^{2}-m^{2})^{2}}-\frac{8}{\pi^{4}}\sum_{m\in \mathbb{Z}^{>0}_{-}}\delta \eta_{m}^2 \sum_{k\in \mathbb{Z}_{+}}\frac{1}{(k^{2}-m^{2})^{2}}\nonq
    =&-\frac{1}{\pi^{2}}\l(\sum_{m\in \mathbb{Z}^{>0}_{+}}\frac{\delta \eta_{m}^2}{m^{2}}+\sum_{m\in \mathbb{Z}^{>0}_{-}}\frac{\delta \eta_{m}^2}{m^{2}}\r)=-\l(\frac{2\beta^{2}}{dA}\r)^{2}\sum_{m=1}^{\infty}\frac{\pi^2 m^2}{(\pi^2 m^2+\frac{A^2}{16})^2}\nonq
    =&-\l(\frac{2\beta^{2}}{dA}\r)^{2}\frac{1}{A}\l(\coth \frac{A}{4}-\frac{A}{4}\,\mr{csch}^2 \,\frac{A}{4}\r)\approx -\frac{1}{A}\l(\frac{2\beta^{2}}{dA}\r)^{2}
\end{align}
\begin{align}\label{B.8}
    &-\sum_{k,m}\frac{\delta \eta_{m}}{\eta_{k,m}^{2}}[(d-2)\eta_{k,m}+\frac{(d-1)A}{4}]=-\frac{(d-1)A}{2\pi^{2}}\sum_{m=1}^{\infty}\frac{\delta \eta_{m}}{m^{2}}\nonq
    =&-\frac{(d-1)A}{4}\cdot\frac{4\beta^{2}}{dA}\sum_{m=1}^{\infty}\frac{1}{\pi^{2}m^{2}+\frac{A^{2}}{16}}=-\frac{(d-1)A}{4}\cdot\frac{2\beta^{2}}{dA}\frac{16}{A^{2}}\l(\frac{A}{4} \coth \frac{A}{4}-1\r)\nonq
    \approx& \frac{2\beta^{2}}{dA}\left(-(d-1)+\frac{4(d-1)}{A}\right)
\end{align}

\section{Discrete symmetries of dcSYK model}\label{sec:symmetry}

At even $N$, the theory has 3 different conserved $\mathbb{Z}_2$ symmetries. 
\subsection{Fermion parity}
The physical fermion parity is
\begin{equation}
 P=(-1)^N\prod_{i=1}^N\chi_i^1 .
 \label{eq:syP}
\end{equation}
It is Hermitian, satisfies \(P^2=1\), and changes the sign of every
Majorana. Its action on each spin is therefore
\begin{equation}
 P\chi_i^aP^{-1}=\chi_i^a.
 \qquad [P,H]=0 .
 \label{eq:syPchi}
\end{equation}
We use \(\pi=\pm1\) for its eigenvalue, to avoid confusing it with the
interaction order $p$. 

\subsection{Spin reversion}

\begin{equation}
 S=\psi^1 \psi^3\cdots \psi^{2N-1} .
 \label{eq:syS}
\end{equation}
This is unitary because it is a product of unitary Majorana operators.
It is easy to check
\begin{align}
 S\psi^{2i-1}S^{-1}=(-1)^{N-1}\psi^{2i-1},\qquad
 S\psi^{2i}S^{-1}=(-1)^N\psi^{2i}\,,\qquad  S\chi_i^aS^{-1}=-\chi_i^a.
 \label{eq:sySAB}
\end{align}

Every interaction contains $p$ spins of the same color, so
\begin{align}
 S(\chi_{i_1}^a\ldots \chi_{i_p}^a)S^{-1}
 &=(S\chi_{i_1}^a S^{-1})\ldots (S\chi_{i_p}^aS^{-1})=(-1)^p (\chi_{i_1}^a\ldots \chi_{i_p}^a)\ .
 \label{eq:sySH}
\end{align}
Thus \([S,H]=0\) term by term for even $p$.

Due to reversing the order of the factors which takes \(N(N-1)/2\) interchanges, the $S$ satisfies
\begin{equation}
 S^2=\epsilon_N,\qquad S^\dagger=\epsilon_N S,\qquad
 \epsilon_N=(-1)^{N(N-1)/2}
 =\begin{cases}
 +1,&N\bmod4\in\{0,1\},\\
 -1,&N\bmod4\in\{2,3\}.
 \end{cases}
 \label{eq:sysq}
\end{equation}
We use the Hermitian spin-reversal operator
\begin{equation}
 Q_S=\begin{cases}
       S,&\epsilon_N=+1,\\
       iS,&\epsilon_N=-1 ,
     \end{cases}
 \qquad Q_S^\dagger=Q_S,\qquad Q_S^2=1 .
 \label{eq:syQ}
\end{equation}
In the following we denote the quantum number
\(s=\pm1\) as the eigenvalue of \(Q_S\).

\subsection{Staggered parity}
For even \(N\), there is a staggered parity
\begin{equation}
 T=\prod_{\substack{i=1\\i\ {\rm even}}}^{N}\chi_i^1\,, \qquad T^\dagger=T \,, \qquad T^2=1\ .
 \label{eq:syT}
\end{equation}
Conjugation of the spins by $T$ satisfies
\begin{equation}
 T\psi^{2i-1}T^{-1}=\eta_i \psi^{2i-1},\qquad
 T\psi^{2i}T^{-1}=\eta_i \psi^{2i},\qquad \eta_i=(-1)^{i+1}.
 \label{eq:syTAB}
\end{equation}
On an even ring the sign alternates periodically, giving
\begin{align}
 T\chi_i^aT^{-1}
 =i\eta_i\eta_{i+a-1}\psi^{2i-1}\psi^{2i+2a-2}=(-1)^{(i+1)+(i+a)}\chi_i^a
   =(-1)^{a-1}\chi_i^a .
 \label{eq:syTchi}
\end{align}
Colors \(1\) and \(3\) are \(T\)-even and color \(2\) is \(T\)-odd.
Every interaction has $p$ factors of the same sign, so
\begin{equation}
 T (\chi_{i_1}^a\ldots \chi_{i_p}^a) T^{-1}
 =(-1)^{p(a-1)}\chi_{i_1}^a\ldots \chi_{i_p}^a\ .
 \end{equation}
Since the Hamiltonian contains all different integer values of $a$, only when $p$ is even the staggered parity is a symmetry of the theory
 \begin{equation}
 T (\chi_{i_1}^a\ldots \chi_{i_p}^a) T^{-1} =\chi_{i_1}^a\ldots \chi_{i_p}^a\,,\qquad [T,H]=0\ .
 \label{eq:syTH}
\end{equation}

\subsection{Commutators among the different parities}

As shown above, both $P,S$ are conserved as they commute with the Hamiltonian. For even \(N\), $T$ exists and we can add it into the set of conserved charges. The commutators among them can be easily computed
\begin{equation}
  PSP^{-1}=(-1)^N S\,, PTP^{-1}= T .
 \label{eq:syPSPT}
\end{equation}
Using \eqref{eq:sySAB} on the \(N/2\) factors in \(T\) gives
\begin{align}
 STS^{-1}
 =\prod_{i\ {\rm even}}(S\chi_i^1S^{-1})
   =\prod_{i\ {\rm even}}(-\chi_i^1)
   =(-1)^{N/2}T\,, \quad \Leftrightarrow \quad 
 ST=(-1)^{N/2}TS\ .
 \label{eq:syST}
\end{align}
Thus \(S,T\) (or equivalently $Q_S, T$) commute at \(N=4k\), but anticommute at \(N=4k+2\).

Therefore at $N=4k$, we can label a state by eigenvalues of $P,S,T$. But at $N=4k+2$ we can at most label a state by $P$ and one of $S,T$, For example, if we label a state by $|\pi,t\rangle$ so that
\be
P |\pi,t\rangle = \pi |\pi,t\rangle\,, \quad T |\pi,t\rangle= t |\pi,t\rangle\,,
\ee
then
\be
T Q_S |\pi,t\rangle = - Q_S T  |\pi,t\rangle=-t Q_S  |\pi,t\rangle\ .
\ee
In particular, this means $Q_S  |\pi,t\rangle$ has opposite $T$ charge with $  |\pi,t\rangle$, therefore  $Q_S  |\pi,t\rangle$ and $  |\pi,t\rangle $ are different states, although they share the same energy since $Q_S$ commutes with $H$.

\section{Replicated partition function of dcSYK reproduces $p$-spin SK spin glass}\label{app:G}
In the low temperature $\beta\gg \beta_{c}$ limit, the dcSYK model after the SSB phase transition is effectively described  by a single copy of commuting SYK/$p$-spin SK Hamiltonian \eqref{eq:3.60}.
It's natural to expect that they have the same replica symmetry breaking pattern after localized to one of $d$ SSB saddles. In this section we show that the full $G$-$\Sigma$ replicated partition function of dcSYK model reduces to that of $p$-spin SK model under suitable ansatz.

The replicated partition function $\mathbb{E}(Z^{n})$ is obtained by introducing $n$ replicas of the theory, which are labeled by $\alpha=1,...,n$.
\begin{equation}
    Z^{n}=\int \mc{D}\psi\exp\Bigg[\sum_{\alpha=1}^{n}\int^{\beta}_{0} d\tau \left(-\frac{1}{4}\sum_{i}\psi^{i}_{\alpha}\partial_{\tau}\psi^{i}_{\alpha}+\frac{1}{\sqrt{d}}\sum_{a}\sum_{1\leq s_{1}<...<s_{p}\leq N}J^{a}_{s_{1},...,s_{p}}\chi^{a,s_{1}}_{\alpha}...\chi^{a,s_{p}}_{\alpha}\right)\Bigg]
\end{equation}
After ensemble averaging over the random couplings, we arrive at the following generalization of \eqref{2.7}
\begin{align}
    \mathbb{E}(Z^{n})=\int \mc{D}\psi \, e^{-\frac{1}{4}\sum_{i,\alpha}\int d\tau \psi^{i}_{\alpha}\partial_{\tau}\psi^{i}_{\alpha}}\exp\left[\frac{J^{2}}{2d}\sum_{\alpha,\beta}\int d\tau_{1} d\tau_{2}\sum_{a} \left(\frac{1}{N}\sum_{s=1}^{N}\chi^{a,s}_{\alpha}(\tau_{1})\chi^{a,s}_{\beta}(\tau_{2})\right)^{p}\right]
\end{align}
Similar to (\ref{2.7}), we define collective field $G^{a}_{\alpha\beta}(\t,\t')=\frac{1}{N}\sum_{s=1}^{N}\chi^{a,s}_{\alpha}(\t)\chi^{a,s}_{\beta}(\t')$ and implement this redefinition by Lagrange multiplier $\Sigma_{a}^{\alpha\beta}$, arriving at a $G$-$\Sigma$ action
\begin{align}
    &\mathbb{E}(Z^{n})=\int \mathcal{D}G\mathcal{D}\Sigma  \exp\left[-\frac{N}{2} \sum_{\alpha,\beta,a} \int d\tau d\tau' \left(\Sigma^{\alpha\beta}_{a}G^{a}_{\alpha\beta} -\frac{J^{2}}{ Nd}(G^{a}_{\alpha\beta})^{p}\right)\right]\nonq
    &\times\int \mathcal{D}\psi\exp\left[-\frac{1}{4}\sum_{\alpha,i}\int d\tau \psi^{i}_{\alpha}\partial_{\tau}\psi^{i}_{\alpha}+\frac{1}{2}\sum_{\alpha,\beta,a,s}\int d\tau d\tau'\Sigma^{\alpha\beta}_{a}(\tau,\tau')\chi^{a,s}_{\alpha}(\tau)\chi^{a,s}_{\beta}(\tau')\right]\label{A.4}
\end{align}
Again we expect the second line to take the form of $e^{O(N)}$, so the path integral is dominated by saddles. 

Now we specify the ``suitable ansatz" mentioned earlier. 
First, since $G^{a}_{\alpha\beta}(\t_{1},\t_{2})=\frac{1}{N}\sum_{s=1}^{N}\chi^{a,s}_{\alpha}(\t_{1})\chi^{a,s}_{\beta}(\t_{2})$ and we expect time translation symmetry within individual replicas, the off-diagonal components of $G^{a}_{\alpha\beta}$ should be constant. 
This is an ansatz commonly taken in spin glass literature \cite{Gross:1984da,Mezard:1987}. Second, after SSB, when $\tau\sim\beta \sim \beta_{sg}\sim O(p)$, we can see the SSB two-point functions \eqref{eq:3.58} for $a=2,...,d$ are exponentially suppressed to $0$. We expect that they remain trivial even after transition into spin glass phase.    
Finally, the equation of motion from variation of $G^{a}_{\alpha\beta}$ is
\begin{equation}
    \Sigma^{\alpha\beta}_{a}=\frac{p\beta^{2}J^{2}}{Nd}(G^{a}_{\alpha\beta})^{p-1}
\end{equation}
This equation relates $\Sigma^{\alpha\beta}_{a}$ to $G^{a}_{\alpha\beta}$, so they share similar structure of ansatz.
Therefore we have the following ansatz
\begin{equation}
    G^{a}_{\alpha\beta}(\t_{1},\t_{2})=[Q_{\alpha\beta}+\delta_{\alpha\beta}\hat{G}_{\alpha}(\t_{1},\t_{2})]\delta^{a,1}
\end{equation}
\begin{equation}\label{A.7}
     \Sigma_{a}^{\alpha\beta}(\t_{1},\t_{2})=[\bar{\Sigma}^{\alpha\beta}+\delta^{\alpha\beta}\hat{\Sigma}^{\alpha}(\t_{1},\t_{2})]\delta^{a,1}\equiv \Sigma^{\alpha\beta}(\t_1,\t_2)\delta^{a,1}
\end{equation}
We define matrices $Q$ and $\bar{\Sigma}$ to be purely off-diagonal i.e. $Q_{\alpha\alpha}=\bar{\Sigma}^{\alpha\alpha}=0$.
\eqref{eq:3.58} actually also gives that $G^{1}\sim (constant)$, we will show that this follows from our ansatz.

Let us first explore the consequences of $\Sigma_a \propto \delta_{a,1}$. 
After plugging the ansatz (\ref{A.7}) into the fermion path integral on the second line of (\ref{A.4}), the spin quadratic term now only involves a sum over $\chi^{1,s}_{\alpha}$. Define Dirac fermions
\begin{align}
    \Psi_{\alpha}^{s}=\frac{1}{\sqrt{2}}\big(\psi^{L^{1}(s)}_{\alpha}+\i \psi^{R^1 (s)}_{\alpha}\big),\quad \bar{\Psi}_{\alpha}^{s}=\frac{1}{\sqrt{2}}\big(\psi^{L^{1}(s)}_{\alpha}-\i \psi^{R^1 (s)}_{\alpha}\big)
\end{align}
It is straightforward to show that
\begin{align}
    \chi^{1,s}_{\alpha}=\bar{\Psi}_{\alpha}^{s}\Psi_{\alpha}^{s},\quad \frac{1}{2}\sum_{i}\psi^{i}_{\alpha}\del_{\t}\psi^{i}_{\alpha}=\sum_{s}\bar{\Psi}^{s}_{\alpha}\del_{\t}\Psi^{s}_{\alpha}
\end{align}
and the fermion path integral on the second line of \eqref{A.4} becomes
\begin{align}
    \int \mc{D}\Psi \mc{D}\bar{\Psi} \exp\l[-\frac{1}{2}\sum_{\alpha,s}\int d\t \bar{\Psi}^{s}_{\alpha}\del_{\t}\Psi^{s}_{\alpha}+\frac{1}{2}\sum_{\alpha,\beta,s}\int d\t d\t' \Sigma^{\alpha\beta}(\t,\t')\bar{\Psi}^{s}_{\alpha}(\t)\Psi^{s}_{\alpha}(\t)\bar{\Psi}^{s}_{\b}(\t')\Psi^{s}_{\b}(\t')\r]
\end{align}
This expression is actually one path integral replicated $N$ times, with copies labeled by $s$. It suffices to consider only one copy of them, so we can remove the label $s$ and raise the final answer to the $N$-th power.
With a Hubbard-Stratonovich transformation, we have
\begin{align}\label{eq:G.9}
    &\int \mc{D}\Psi \mc{D}\bar{\Psi} \exp\l[-\frac{1}{2}\sum_{\alpha}\int d\t \bar{\Psi}_{\alpha}\del_{\t}\Psi_{\alpha}+\frac{1}{2}\sum_{\alpha,\beta}\int d\t d\t' \Sigma^{\alpha\beta}(\t,\t')\bar{\Psi}_{\alpha}(\t)\Psi_{\alpha}(\t)\bar{\Psi}_{\b}(\t')\Psi_{\b}(\t')\r]\nonq
    =&\int \frac{\mc{D}\rho^{\alpha}}{\mr{Det}^{1/2}\Sigma}\exp\l[-\frac{1}{2}\sum_{\alpha,\beta}\int d\t d\t'\Sigma^{-1}_{\alpha\beta}\rho^{\alpha}\rho^{\b}\r] \int \mc{D}\Psi \mc{D}\bar{\Psi} \exp\l[-\frac{1}{2}\sum_{\alpha}\int d\t \bar{\Psi}_{\alpha}(\del_{\t}-2\rho^{\alpha})\Psi_{\alpha}\r]\nonq
    =&\int \frac{\mc{D}\rho^{\alpha}}{\mr{Det}^{1/2}\Sigma}\prod_{\alpha}\mr{Det}(\del_{\t}-2\rho^{\alpha})\exp\l[-\frac{1}{2}\sum_{\alpha,\beta}\int d\t d\t'\Sigma^{-1}_{\alpha\beta}(\t,\t')\rho^{\alpha}(\t)\rho^{\b}(\t')\r]
\end{align}

The functional determinant of first order derivative operator $\mr{Det}(\del_{\t}-2\rho^{\alpha})$ is simple enough. We can work it out exactly even with time-dependent source.
\begin{align}\label{eq:G.10}
    \mr{Det}(\del_{\t}-2\rho^{\alpha})=2\cosh\l(\int^{\beta}_{0}d\t \rho^{\alpha}(\t)\r)
\end{align}
To see this, consider the eigenvalue problem of operator $[\del_\t-2\rho^{\alpha}(\t)]$, defined on the space of anti-periodic functions.
\begin{align}
    (\del_\t-2\rho^{\alpha}(\t))\Phi(\t)=\omega \Phi(\t),\quad \Phi(\beta)=-\Phi(0)
\end{align}
The general solution to the ODE is
\begin{align}
    \Phi(\t)=\Phi(0)\exp\l(\omega\t+2\int^{\t}_{0}d\t \rho^{\alpha}(\t)\r)
\end{align}
Anti-periodicity then gives
\begin{align}
    \omega_{n}=\frac{2\pi \i}{\beta}\l(n+\frac{1}{2}\r)-\frac{2}{\beta}\int^{\beta}_{0}d\t \,\rho^\alpha (\t),\quad n\in \mathbb{Z}
\end{align}
So the functional determinant is given by
\begin{align}
    \mr{Det}(\del_\t-2\rho)=\mr{Det}(\del_{\t})\prod_{n=-\infty}^{\infty}\l(1-\frac{\int^{\beta}_{0}d\t \rho^{\alpha}(\t)}{\pi \i (n+1/2)}\r)=\mr{Det}(\del_{\t})\cosh\l(\int^{\beta}_{0}d\t \rho^{\alpha}(\t)\r)
\end{align}
The free determinant $\mr{Det}(\del_{\t})=\prod_{n\in \mathbb{Z}}\frac{2\pi \i}{\beta}(n+1/2)$ is regularized to the dimension of fermion Hilbert space i.e. $2$. This completes the proof of \eqref{eq:G.10}.

Since the $\cosh$ function contains two terms with different signs on the exponent, we can introduce a $\pm1$-valued quantity $\s_{\alpha}$ to turn this function into a sum of exponentials. This quantity can be identified with the \emph{actual} spin used in the SK model.
\begin{align}
    2\cosh\l(\int^{\b}_{0}d\t \rho^{\alpha}\r)=\sum_{\s_{\alpha}=\pm 1}\exp\l(\sigma_{\alpha}\int^{\b}_{0}d\t \rho^{\alpha}\r)
\end{align}
With this, the integral over $\rho$ can be performed exactly. \eqref{eq:G.9} becomes the following sum over SK spins $\s_{\alpha}$
\begin{align}\label{eq:G.17}
    &\int \frac{\mc{D}\rho^{\alpha}}{\mr{Det}^{1/2}\Sigma}\sum_{\s_{\alpha}=\pm 1}\exp\l[\sum_{\alpha}\sigma_{\alpha}\int^{\b}_{0}d\t \rho^{\alpha}(\t)-\frac{1}{2}\sum_{\alpha,\beta}\int d\t d\t'\Sigma^{-1}_{\alpha\beta}(\t,\t')\rho^{\alpha}(\t)\rho^{\b}(\t')\r]\nonq
    =&\sum_{\{\sigma_{\alpha}\}}\exp\l(\frac{1}{2}\sum_{\alpha,\b}\s_{\alpha}\s_{\b}\int d\t d\t' \Sigma^{\alpha\beta}(\t,\t')\r)
\end{align}
Now we use the other part of the ansatz: off-diagonal components are time-independent. Using \eqref{A.7} and $(\s_{\alpha})^2=1$, the $N$-th power of \eqref{eq:G.17} factorizes into 
\begin{align}
    \l[ \sum_{\{\sigma_{\alpha}\}}\exp\l(\frac{1}{2}\beta^2 \sum_{\alpha\neq\beta}\s_{\alpha}\s_{\b}\bar{\Sigma}^{\alpha\beta}\r)\r]^{N} \exp\l(\frac{N}{2}\sum_{\alpha}\int d\t d\t' \hat{\Sigma}^{\alpha}(\t,\t')\r)
\end{align}
Plugging this into \eqref{A.4}, we arrive at
\begin{align}
    &\int d\bar{\Sigma}d\bar{G}\exp\l[N\ln \Bigg(\sum_{\{\sigma_{\alpha}\}}\exp\Big(\frac{\beta^2}{2} \sum_{\alpha\neq\beta}\s_{\alpha}\s_{\b}\bar{\Sigma}^{\alpha\beta}\Big)\Bigg)-\frac{N\beta^2}{2}\sum_{\alpha\neq\beta}\Big(\bar{\Sigma}^{\alpha\beta}Q_{\alpha\beta}-\frac{J^2}{Nd}(Q_{\alpha\beta})^p\Big)\r]\nonq
    \times& \int \mc{D}\hat{\Sigma}\mc{D}\hat{G}\exp\l[\frac{N}{2}\sum_{\alpha}\int d\t d\t' \l(\hat{\Sigma}^{\alpha}(\hat{G}_{\alpha}-1)+\frac{J^2}{Nd}(\hat{G}_{\alpha})^{p}\r)\r]
\end{align}
The second line sets $\hat{G}_{\alpha}=1$ after we integrate out $\hat{\Sigma}^{\alpha}$, as promised.
The first line is exactly the replicated partition function of $p$-spin SK model \cite{Gross:1984da}, with the following identification
\begin{align}
    \beta^2 \bar{\Sigma}^{\alpha\beta}\leftrightarrow \lambda^{GM}_{\alpha\beta},\quad \frac{2J^2}{Nd}\leftrightarrow J_{GM}^2
\end{align}
First equality is a normalization, and the second equality is the earlier match \eqref{eq:3.68}. The analysis of subsequent replica symmetry breaking follows exactly the same. This justifies that the effective Hamiltonian \eqref{eq:3.60} holds all the way to the spin glass phase. 

\bibliographystyle{JHEP} 
\bibliography{draft.bib}

\end{document}